\documentclass[11pt]{article}

\usepackage{scalerel}
\usepackage{graphicx}
\usepackage{amsmath}
\usepackage{amsfonts}
\usepackage{amssymb}
\usepackage{dsfont}
\usepackage[scr=rsfs]{mathalpha}
\usepackage{braket}
\usepackage{microtype}
\usepackage{bbold}
\usepackage{bm}
\usepackage{pifont}
\usepackage{mathtools}
\usepackage{cite}
\usepackage{cancel}
\usepackage{xcolor}
\usepackage{mdframed}
\usepackage{xpatch}
\usepackage{etoolbox}
\usepackage[normalem]{ulem}
\usepackage[colorlinks=true, linkcolor=blue, filecolor=blue, urlcolor=blue, citecolor=blue]{hyperref}
\usepackage[font=footnotesize,labelfont=bf,width=.9\textwidth]{caption}
\usepackage{slashed}
\usepackage{enumitem}
\usepackage{orcidlink}
\usepackage{multirow}
\usepackage{float}
\usepackage{tensor}
\usepackage{comment}

\usepackage{tikz}
\usepackage{tikz-feynman}
\tikzfeynmanset{compat=1.1.0}
\tikzset{graviton/.style={decorate, decoration={snake, amplitude=.4mm, segment length=1.5mm, pre length=.5mm, post length=.5mm}, double}}
\usetikzlibrary{positioning,decorations.pathmorphing,shapes.misc,decorations.markings, decorations.pathreplacing}

\tikzset{
    scalarline/.style={thick},
    gravitonline/.style={thick,decorate,decoration={snake,amplitude=1.1pt,segment length=5pt}},
    ghostline/.style={thick,dashed},
    vertexdot/.style={circle,fill=black,inner sep=1.4pt},
    diagramlabel/.style={font=\footnotesize}
}
\tikzset{cross/.style={cross out, draw, 
         minimum size=2*(#1-\pgflinewidth), 
         inner sep=0pt, outer sep=0pt}}
\tikzset{
    midarrow/.style={
        midarrow position/.initial=0.5,
        midarrow length/.initial=3mm,
        midarrow width/.initial=2mm,
        #1,
        postaction={
            decorate,
            decoration={
                markings,
                mark=at position \pgfkeysvalueof{/tikz/midarrow position}
                with {
                    \arrow[
                        xshift=0.5*\pgfkeysvalueof{/tikz/midarrow length}
                    ]{Stealth[
                        length=\pgfkeysvalueof{/tikz/midarrow length},
                        width=\pgfkeysvalueof{/tikz/midarrow width}
                    ]}
                }
            }
        }
    },
    midarrow/.default={},
    segmentarrows/.style={
        postaction={
            decorate,
            decoration={
                show path construction,
                lineto code={
                    \path[midarrow={midarrow position=0.5}]
                    (\tikzinputsegmentfirst) --
                    (\tikzinputsegmentlast);
                },
                curveto code={
                    \path[midarrow={midarrow position=0.5}]
                    (\tikzinputsegmentfirst)
                    .. controls (\tikzinputsegmentsupporta)
                    and (\tikzinputsegmentsupportb) ..
                    (\tikzinputsegmentlast);
                }
            }
        }
    }
}

\allowdisplaybreaks
\numberwithin{equation}{section}
\newcommand{\eq}[1]{\begin{align}#1\end{align}}

\newcommand{\beq}{\begin{equation}}
\newcommand{\eeq}{\end{equation}}

\newcommand{\nn}{\nonumber}

\newcommand{\Tr}{\text{Tr}}
\newcommand{\bbR}{\mathbb{R}}
\newcommand{\pa}{\partial}
\newcommand{\mc}[1]{\mathcal{#1}}
\newcommand{\dr}{{\rm DR}}

\NewDocumentCommand{\hypgeo}{o g g g g}{
    \IfNoValueTF{#1}{\ensuremath{\,{}_2F_1\left( #2, #3; #4; #5 \right)}}{\ensuremath{\,{}^{\vphantom{#1}}_2F_1^{#1}\left( #2, #3; #4; #5 \right)}}}

\NewDocumentCommand{\hypgeopq}{o g g g g g}{
    \IfNoValueTF{#1}{\ensuremath{\,{}_{#2}F_{#3}\left( \left\{#4\right\}; \left\{#5\right\}; #6 \right)}}{\ensuremath{\,{}^{\vphantom{#1}}_{#2}F_{#3}^{#1}\left(\left\{#4\right\}; \left\{#5\right\}; #6 \right)}}}

\NewDocumentCommand{\KdeF}{g g g g g g g g g}{\ensuremath{
    F^{#1}_{#2}\left( \begin{array}{lll}
    \left\{ #3 \right\} &; \left\{ #4 \right\} &; \left\{ #5 \right\} \\
    \left\{ #6 \right\} &; \left\{ #7 \right\} &; \left\{ #8 \right\}
    \end{array} ; #9 \right)
}}

\NewDocumentCommand{\dd}{o g}{
    \IfNoValueTF{#1}{
        \IfNoValueTF{#2}{\mathrm{d}}{\mathrm{d}#2\,}}
        {\mathrm{d}^{#1}#2\,}}

\renewcommand{\title}[1]{\vbox{\center\LARGE{#1}}\vspace{5mm}}
\renewcommand{\author}[1]{\vbox{\center#1}\vspace{5mm}}
\newcommand{\address}[1]{\vbox{\center\footnotesize\em#1}}
\newcommand{\email}[1]{\vbox{\center\footnotesize\tt#1}\vspace{5mm}}

\def\bigfigeight{\vcenter{\hbox{%
\begin{tikzpicture}[scale = 0.5, rotate = 90]
\draw[very thick] (0,1) circle (1cm);
\draw[very thick, style={decorate, decoration={snake, amplitude = 0.25mm, segment length = 3mm}}] (0,-1.18) circle (1cm);
\end{tikzpicture}}}}

\def\bigtheta{\vcenter{\hbox{%
\begin{tikzpicture}[scale = 0.5]
\draw[very thick] (0,0) circle (1cm);
\draw[very thick, style={decorate, decoration={snake, amplitude = 0.4mm, segment length = 3mm}}] (-1,0) -- (1,0);
\end{tikzpicture}}}}

\def\bigdumbscalar{\vcenter{\hbox{%
\begin{tikzpicture}[scale = 0.5]
\draw[very thick] (-1.5,0) circle (1cm);
\draw[very thick] (1.5,0) circle (1cm);
\draw[very thick, style={decorate, decoration={snake, amplitude = 0.4mm, segment length = 3mm}}] (-0.5,0) -- (0.5,0);
\end{tikzpicture}}}}

\def\bigdumbghost{\vcenter{\hbox{%
\begin{tikzpicture}[scale = 0.5]
\draw[very thick] (-1.5,0) circle (1cm);
\draw[very thick, dashed, midarrow={midarrow position = 0}] (1.5,0) circle (1cm);
\draw[very thick, style={decorate, decoration={snake, amplitude = 0.4mm, segment length = 3mm}}] (-0.5,0) -- (0.5,0);
\end{tikzpicture}}}}

\def\bigdumbgrav{\vcenter{\hbox{%
\begin{tikzpicture}[scale = 0.5]
\draw[very thick] (-1.5,0) circle (1cm);
\draw[very thick, style={decorate, decoration={snake, amplitude = 0.25mm, segment length = 3mm}}] (1.5,-0.1) circle (1cm);
\draw[very thick, style={decorate, decoration={snake, amplitude = 0.4mm, segment length = 3mm}}] (-0.5,0) -- (0.5,0);
\end{tikzpicture}}}}

\def\smallfigeight{\vcenter{\hbox{%
\begin{tikzpicture}[scale = 0.2, rotate = 90]
\draw[thick] (0,1) circle (1cm);
\draw[thick, style={decorate, decoration={snake, amplitude = 0.1mm, segment length = 1.2mm}}] (0,-1.1) circle (1cm);
\end{tikzpicture}}}}

\def\smalltheta{\vcenter{\hbox{%
\begin{tikzpicture}[scale = 0.2]
\draw[thick] (0,0) circle (1cm);
\draw[thick, style={decorate, decoration={snake, amplitude = 0.1mm, segment length = 1.2mm}}] (-1,0) -- (1,0);
\end{tikzpicture}}}}

\def\smalldumbscalar{\vcenter{\hbox{%
\begin{tikzpicture}[scale = 0.2]
\draw[thick] (-1.5,0) circle (1cm);
\draw[thick] (1.5,0) circle (1cm);
\draw[thick, style={decorate, decoration={snake, amplitude = 0.1mm, segment length = 1.2mm}}] (-0.5,0) -- (0.5,0);
\end{tikzpicture}}}}

\def\smalldumbghost{\vcenter{\hbox{%
\begin{tikzpicture}[scale = 0.2]
\draw[thick] (-1.5,0) circle (1cm);
\draw[thick, dash pattern=on 2pt off 2pt, midarrow={midarrow position = 0, midarrow length = 1.8mm, midarrow width = 1.5mm}] (1.5,0) circle (1cm);
\draw[thick, style={decorate, decoration={snake, amplitude = 0.1mm, segment length = 1.2mm}}] (-0.5,0) -- (0.5,0);
\end{tikzpicture}}}}

\def\smalldumbgrav{\vcenter{\hbox{%
\begin{tikzpicture}[scale = 0.2]
\draw[thick] (-1.5,0) circle (1cm);
\draw[thick, style={decorate, decoration={snake, amplitude = 0.1mm, segment length = 1.2mm}}] (1.5,-0.1) circle (1cm);
\draw[thick, style={decorate, decoration={snake, amplitude = 0.1mm, segment length = 1.2mm}}] (-0.5,0) -- (0.5,0);
\end{tikzpicture}}}}

\def\tinyfigeight{\vcenter{\hbox{\scalebox{0.1}{%
\tikz[x=1cm,y=1cm, rotate = 90]{
\draw[line width=6pt] (0,1) circle (1cm);
\draw[line width=6pt, style={decorate, decoration={snake, amplitude = 0.5mm, segment length = 6mm}}] (0,-1.1) circle (1cm);
}}}}}

\def\tinytheta{\vcenter{\hbox{\scalebox{0.1}{%
\begin{tikzpicture}[x=1cm,y=1cm]
\draw[line width=6pt] (0,0) circle (1cm);
\draw[line width=6pt, style={decorate, decoration={snake, amplitude = 0.5mm, segment length = 6mm}}] (-1,0) -- (1,0);
\end{tikzpicture}}}}}

\def\tinydumbscalar{\vcenter{\hbox{\scalebox{0.1}{%
\tikz[x=1cm,y=1cm]{
\draw[line width=6pt] (-1.5,0) circle (1cm);
\draw[line width=6pt] (1.5,0) circle (1cm);
\draw[line width=6pt, style={decorate, decoration={snake, amplitude = 0.5mm, segment length = 6mm}}] (-0.5,0) -- (0.5,0);
}}}}}

\def\tinydumbghost{\vcenter{\hbox{\scalebox{0.1}{%
\begin{tikzpicture}[x=1cm,y=1cm]
\draw[line width=6pt] (-1.5,0) circle (1cm);
\draw[line width=6pt, dash pattern=on 10pt off 10pt] (1.5,0) circle (1cm);
\draw[line width=6pt, style={decorate, decoration={snake, amplitude = 0.5mm, segment length = 6mm}}] (-0.5,0) -- (0.5,0);
\end{tikzpicture}}}}}

\def\Vssg{\vcenter{\hbox{
\begin{tikzpicture}
\draw[very thick] (-1,-1) -- (0,0) -- (-1,1);
\draw[very thick, style={decorate, decoration={snake, amplitude = 0.4mm, segment length = 3mm}}] (0,0) -- (1,0);
\end{tikzpicture}
}}}

\def\Vssgg{\vcenter{\hbox{
\begin{tikzpicture}
\draw[very thick] (-1,-1) -- (0,0) -- (-1,1);
\draw[very thick, style={decorate, decoration={snake, amplitude = 0.4mm, segment length = 3mm}}] (1,-1) -- (0,0);
\draw[very thick, style={decorate, decoration={snake, amplitude = 0.4mm, segment length = 3mm}}] (1,1) -- (0,0);
\end{tikzpicture}
}}}

\def\Vghghg{\vcenter{\hbox{
\begin{tikzpicture}
\draw[very thick, dashed, segmentarrows] (-1,-1) -- (0,0) -- (-1,1);
\draw[very thick, style={decorate, decoration={snake, amplitude = 0.4mm, segment length = 3mm}}] (0,0) -- (1,0);
\end{tikzpicture}
}}}

\def\Vggg{\vcenter{\hbox{
\begin{tikzpicture}
\draw[very thick, style={decorate, decoration={snake, amplitude = 0.4mm, segment length = 3mm}}] (-1,-1) -- (0,0);
\draw[very thick, style={decorate, decoration={snake, amplitude = 0.4mm, segment length = 3mm}}] (-1,1) -- (0,0);
\draw[very thick, style={decorate, decoration={snake, amplitude = 0.4mm, segment length = 3mm}}] (0,0) -- (1,0);
\end{tikzpicture}
}}}

\def\KGct{\vcenter{\hbox{
\begin{tikzpicture}
\draw[very thick] (-1,0) -- (1,0);
\draw (0,0) node[very thick, cross=5pt]{};
\end{tikzpicture}
}}}

\def\bigkiss{\vcenter{\hbox{%
\begin{tikzpicture}[scale = 0.5, rotate = 0]
\draw[very thick] (-1.5,0) -- (1.5,0);
\draw[very thick, style={decorate, decoration={snake, amplitude = 0.25mm, segment length = 3mm}}] (0,1) circle (1.1cm);
\end{tikzpicture}}}}

\def\bigsunset{\vcenter{\hbox{%
\begin{tikzpicture}[scale = 0.5]
\draw[very thick] (-2,0) -- (2,0);
\draw[very thick, style={decorate, decoration={snake, amplitude = 0.4mm, segment length = 3mm}}] (-1,0) arc (180:0:1);
\end{tikzpicture}}}}

\def\KGctbubble{\vcenter{\hbox{
\begin{tikzpicture}
\draw[very thick] (0,0) circle (1);
\draw (0,1) node[very thick, cross=5pt]{};
\end{tikzpicture}
}}}

\renewcommand{\Tr}{\operatorname{Tr}}

\begin{document}

\begin{titlepage}

\begin{center}

\hfill \\
\hfill \\
\vskip 1cm

\title{
Quantum Gravity on the Sphere:\\ Graviton-scalar interactions at two loops
}

\author{Robert Bourne\,\orcidlink{0009-0001-3375-5835}$^{\tinytheta}$,
Alejandra Castro\,\orcidlink{0000-0003-1485-8393}$^{\tinytheta}$,
Jackson R. Fliss\,\orcidlink{0000-0001-6150-7639}$^{\tinyfigeight}$,\\
Bob Knighton\,\orcidlink{0000-0001-9592-7113}$^{\tinydumbscalar}$,
Y.T. Albert Law\,\orcidlink{0000-0001-7603-8265}$^{\tinydumbghost}$}

\address{$^{\tinytheta}$Department of Applied Mathematics and Theoretical Physics, University of Cambridge,\\
Cambridge CB3 0WA, UK}
\address{$^{\tinyfigeight}$Physique Th\'eorique et Math\'ematique, Universit\'e Libre de Bruxelles,\\
1050 Bruxelles, Belgium}
\address{$^{\tinydumbscalar}$Department of Theoretical Physics, CERN,\\1211 Meyrin, Switzerland}
\address{$^{\tinydumbghost}$Leinweber Institute for Theoretical Physics at Stanford,\\382 Via Pueblo, Stanford, CA 94305, USA}

\email{rjb260@cam.ac.uk, ac2553@cam.ac.uk, jackson.fliss@ulb.be, \\ robert.ivan.knighton@cern.ch, ytalaw@stanford.edu}
\end{center}

\begin{abstract}
We quantify the imprint of quantum gravity on quantum matter by evaluating two-loop diagrams that modify the free energy of a massive scalar field on the round sphere through graviton and ghost exchange. These contributions are evaluated by adapting standard methods in quantum field theory on flat space to a curved manifold; in particular, we implement dimensional regularisation and a point-splitting procedure on the sphere. The results are compared against a flat-space computation, which provides a clear contrast to effects of the curved manifold at the quantum level. We also discuss how the perturbative methods compare against exact methods in three-dimensional gravity.    
\end{abstract}

\end{titlepage}

\tableofcontents
\newpage

\section{Introduction}

One aspect of quantum gravity that has been overlooked is the imprint that perturbative gravitons have on quantum matter. Beyond the technical challenge, it was expected to reveal little about the true nature of quantum gravity. In recent years, two advances have changed that expectation. First, one-loop effects contain already surprising information on the nature of quantum gravity; on non-trivial backgrounds, the coarse-grained answers of semi-classical gravity are modified due to loop effects. Second, exact techniques in low-dimensional quantum gravity provide an all-loop answer to this imprint; testing whether these results match the expectations of perturbation theory is valuable.   

These two advances have been quantified recently in the context of de Sitter quantum gravity. Inspired by the seminal work on the gravitational path integral  \cite{GibbonsHawking:1977PartitionFunctions,Hartle:1983ai}, a recent analysis of one-loop contributions to the path integral on the sphere \cite{Anninos:2020hfj,Law:2020cpj,Maldacena:2024spf,Law:2025ktz,Law:2026tuk} has revealed features of the microscopic nature of de Sitter in the static patch, pointing to the possibility of interpreting the path integral on the sphere as a partition function. Exact techniques developed in three-dimensional quantum gravity, triggered by its relation to Chern-Simons theory \cite{Achucarro:1987vz,Witten:1988hc}, have also been applied recently to low-dimensional models of de Sitter gravity; see \cite{Muhlmann:2026oeh} for a recent review. This provides a concrete target to refine our understanding of quantum cosmology.   

Motivated by these developments, we will consider the path integral of Einstein gravity with a positive cosmological constant and a minimally coupled massive scalar field, around the round $D$-dimensional sphere, $S^D$. Our object of study is  
\begin{equation}\label{eq:intro-ratio-of-partition-functions}
\frac{Z_{\text{grav+matter}}[M]}{Z_{\text{grav}}[M]Z_{\text{matter}}[M,g]}\,,
\end{equation}
where $Z_{\text{grav+matter}}[M]$, $Z_{\text{grav}}[M]$, and $Z_{\text{matter}}[M,g]$ are the path integrals of the scalar field coupled to gravity on a fixed topology $M$, the gravitational path integral on $M$, and the Gaussian path integral for the scalar field on a fixed background $(M,g)$, respectively.   
Alternatively, in terms of the free energy, $F=-\log Z$, we will consider
\begin{equation}\label{eq:intro-gravitational-binding-energy}
\Delta F=F_{\text{grav+matter}}-F_{\text{grav}}-F_{\text{matter}}\,.
\end{equation}
Our main result is an explicit expression for the two-loop correction $\Delta F$ as a function of the dimension and the scalar mass in units of the sphere radius. There are five diagrams at two loops: 
\begin{equation*}
\bigtheta~,\quad\bigfigeight~,\quad\bigdumbscalar~,\quad\bigdumbgrav~,\quad\bigdumbghost~.
\end{equation*}
That is, a theta diagram, a figure-eight diagram, and three dumbbell diagrams. In the diagrams above, a straight line corresponds to the scalar field, a wavy line to the graviton and a dashed line to the ghost field.

The perturbative treatment of gravity has a long history \cite{Utiyama:1962sn,Feynman:1963ax,DeWitt:1967ub,DeWitt:1967uc,tHooft:1974toh}, and computations beyond one loop have been essential to understanding its ultraviolet structure in flat space \cite{Goroff:1985th,Goroff:1985sz,Bern:2015xsa,Goya:2025bls,Leston:2023ugd}. On a curved background, even evaluating individual diagrams introduces additional complications. Propagators depend non-trivially on the curvature scale, derivative interactions require careful treatment at coincident points, and the momentum-space representation is significantly different from that in flat space. Altogether, this makes familiar computational methods in flat space less direct. In a nutshell, evaluating \eqref{eq:intro-gravitational-binding-energy} involves several non-trivial ingredients and more than one nuisance. 

A first ingredient is a useful choice of gauge. Although the final quantity of interest is formulated in terms of gravitational path integrals, the complexity of the intermediate expressions depends strongly on the gauge used to define perturbation theory. In our companion paper \cite{Bourne:TBC2}, we construct graviton and ghost propagators on $S^D$ in a covariant gauge for which their components are controlled by simple hypergeometric functions, with no additional contact terms in the propagators themselves. These expressions can be analytically continued in the dimension $D$, making them particularly suitable for dimensional regularisation. In the present work, we use these propagators to carry out the two-loop calculation.

A second ingredient is a consistent prescription for the singular quantities that appear in the diagrams. We implement dimensional regularisation directly in position space, using point splitting to define coincident propagators and their derivatives. The procedure assigns these quantities finite values in suitable domains of complex $D$, followed by analytic continuation to the physical dimension. The outcome is a dimensionally regulated expression for $\Delta F$ which is finite for odd dimensions $D\geq 3$, and exhibits ultraviolet divergences for even dimensions $D\geq4$. %
We briefly discuss how these answers could be interpreted in terms of renormalisation of various couplings. Our approach agrees with the analysis of the quantum stress tensor on de Sitter space \cite{Dowker:1975tf}, which implements a similar approach.   

To place this calculation in a more familiar setting, we also evaluate the corresponding diagrams in flat space. This will provide a few important points that complement the analysis of $\Delta F$ on the sphere. First, in flat space, we will be able to illustrate that the position-space methods (used on the sphere) are compatible with standard momentum-space techniques. Second, the flat-space answers for $\Delta F$ will highlight the distinct contributions that arise from being on a curved manifold. Finally, the finite volume of the sphere provides an IR regulator, giving a window into how to regulate IR divergences in flat space. 

Three-dimensional gravity provides a further motivation for this analysis. The Wilson spool proposal uses the Chern-Simons formulation of three-dimensional gravity to incorporate a massive field and its coupling to quantum metric fluctuations \cite{Castro:2023dxp,Castro:2023PRL,Bourne:2024ded}, providing an exact answer for $\langle \log Z_{\text{matter}}[M] \rangle$ on $M=S^3$, where the brackets indicate a result to all orders in $G_N$. This offers an opportunity to compare our perturbative calculation in the metric formulation with exact topological methods. We discuss how to relate  $\langle \log Z_{\text{matter}}[M] \rangle$ to $\Delta F$, and how differences might arise due to a difference in implicit renormalisation schemes.

This paper is organised as follows. In Sec.\,\ref{sec:QGasEFT}, we review the perturbative formulation of gravity coupled to a massive scalar, identify the diagrams contributing to the free energy, and collect the propagators needed for their evaluation.  Sec.\,\ref{sec:dim-reg}  develops dimensional regularisation in position space on the sphere, describing the point-splitting procedure.  In Sec.\,\ref{sec:2-loop} we evaluate the two-loop diagrams, combine their contributions, and discuss the correction to the free energy. Sec.\,\ref{sec:discussion} contains a discussion of the results, where we discuss mass and radius renormalisation, and future directions. 
App.\,\ref{app:conventions} collects our conventions. App.\,\ref{App:flat_space} presents the flat-space counterpart of our analysis and complementary material on dimensional regularisation.

\section{Quantum gravity as an effective field theory}\label{sec:QGasEFT}

In this section, we review the general construction of the gravitational path integral on a given topology as an effective field theory. Specifically, we carefully review the problem of formulating the gravitational path integral as a perturbative theory around some fixed background metric. We pay special attention to gauge-fixing. Although we have as our goal the computation of gravity-matter interaction on the $D$-dimensional round sphere ($S^D$), the formalism of this section is valid for any compact Euclidean spacetime. This section is intended to serve as a pedagogical review of the perturbative quantisation of gravity on compact Euclidean spacetimes, as well as to collect results and conventions scattered throughout the literature; see, for example, \cite{Utiyama:1962sn,Feynman:1963ax,DeWitt:1967ub,DeWitt:1967uc,tHooft:1974toh} for an incomplete list of earlier work. In the last portion, we will summarise our results in \cite{Bourne:TBC2}.

\subsection{Perturbation theory in pure gravity}\label{sec:grav-eft}

To begin, we consider the case of pure gravity, and will return to the problem of coupling gravity to matter in the next subsection. Given a $D$-dimensional compact manifold $M$, we want to study the path integral
\begin{equation}\label{eq:gpi-pure-gravity}
Z_{\text{grav}}[M]=\int\frac{\mathcal{D}\bar{g}}{|\text{Diff}(M)|}e^{-S_{\text{EH}}[\bar{g}]}
\end{equation}
perturbatively. The integral over metrics $\bar{g}$ is weighted by the Einstein-Hilbert action, which in our conventions takes the form
\begin{equation}
S_{\text{EH}}[\bar{g}]=-\frac{2}{\kappa^2}\int\mathrm{d}^Dx\sqrt{\bar{g}}(R(\bar{g})-2\Lambda)\,,
\end{equation}
where $\Lambda$ is the cosmological constant and $\kappa^2=32\pi G_N$ is the gravitational coupling. Working in perturbation theory means that we will evaluate \eqref{eq:gpi-pure-gravity} by expanding around a classical solution $g_{\mu\nu}$ to the Einstein equations, which we will assume to be unique. We expand the dynamical metric as
\begin{equation}\label{eq:metricexpand}
\bar{g}_{\mu\nu}=g+\kappa h_{\mu\nu}\,,
\end{equation}
so that the path integral is now taken over the symmetric tensor deformation $h_{\mu\nu}$. After expanding, we raise and lower indices and define covariant derivatives using the background metric $g_{\mu\nu}$.

Next, since diffeomorphisms are gauged in the path integral, we need to fix a gauge in order to formulate perturbation theory. We will be schematic here, spelling out the details in the companion paper \cite{Bourne:TBC2}. To start, we choose the gauge-fixing functional
\begin{equation}\label{eq:gauge-fixing-functional}
F_{\mu}[h;g]=\nabla^{\nu}h_{\mu\nu}-\frac{1}{\varepsilon}\nabla_{\mu}h\,,
\end{equation}
where $\varepsilon$ is a generic parameter specifying the gauge and $h=h_{\mu\nu}g^{\mu\nu}$. Following the Faddeev-Popov procedure, we introduce anticommuting diffeomorphism ghosts $(b_{\mu},c_{\mu})$, in terms of which we can write the path integral as
\begin{equation}\label{eq:Z-grav-def}
Z_{\text{grav}}[M]=\int\mathcal{D}h\mathcal{D}'(b,c)\exp\left(-S_{\text{grav}}[h;g]-S_{\text{gh}}[b,c,h;g]\right)\,,
\end{equation}
where
\begin{equation}\label{eq:gf-grav-ghost-action}
\begin{split}
S_{\text{grav}}[h;g]&=S_{\text{EH}}[g+\kappa h]+\frac{1}{\xi}\int\mathrm{d}^Dx\sqrt{g}g^{\mu\nu}\left(\nabla^{\rho}h_{\mu\rho}-\frac{1}{\varepsilon}\nabla_{\mu}h\right)\left(\nabla^{\sigma}h_{\nu\sigma}-\frac{1}{\varepsilon}\nabla_{\nu}h\right)\,,\\
S_{\text{gh}}[b,c,h;g]&=\int\mathrm{d}^Dx\sqrt{g}\,b^{\mu}\left(\nabla^{\nu}(\mathcal{L}_cg+\kappa\mathcal{L}_ch)_{\mu\nu}-\frac{1}{\varepsilon}g^{\alpha\beta}\nabla_{\mu}(\mathcal{L}_cg+\kappa\mathcal{L}_ch)_{\alpha\beta}\right)\,.
\end{split}
\end{equation}
The prime on the measure indicates that we exclude ghost zero modes from this integration. The parameter $\xi$ is also in principle arbitrary, but later both $\xi$ and $\varepsilon$ will be taken to specific values for convenience. The Lie derivative $\mathcal{L}_c$ acts on the background and metric perturbations as
\begin{equation}
\mathcal{L}_{c}g_{\mu\nu}=\nabla_{\mu}c_{\nu}+\nabla_{\nu}c_{\mu}\,,\quad\mathcal{L}_{c}h_{\mu\nu}=c^{\rho}\nabla_{\rho}h_{\mu\nu}+h_{\mu\rho}\nabla^{\nu}c^{\rho}+h_{\nu\rho}\nabla_{\mu}c^{\rho}\,.
\end{equation}

\paragraph{Expanding the action:} To quantify interactions in this theory, we expand the gauge-fixed graviton and ghost actions as series in $\kappa$, that is, 
\begin{equation}\label{eq:action-coupling-power-expansion}
S_{\text{grav}}[h;g]=\sum_{n=-2}^{\infty}\kappa^{n}S^{(n)}_{\text{grav}}[h;g]\,.
\end{equation}
The term $S^{(-2)}_{\text{grav}}$ is simply the on-shell action, proportional to the volume of $M$ measured by the background metric $g$, and $S^{(-1)}_{\text{grav}}$ vanishes identically.
Since the ghost action is linear in $\kappa$, we write 
\begin{equation}\label{eq:action-coupling-power-expansion-ghost}
 S_{\text{gh}}[b,c,h;g]=S^{(0)}_{\text{gh}}[b,c,h;g]+\kappa S^{(1)}_{\text{gh}}[b,c,h;g]\,,
\end{equation}
 The $\kappa^0$ terms in \eqref{eq:action-coupling-power-expansion} and \eqref{eq:action-coupling-power-expansion-ghost} give the kinetic terms
\begin{equation}
S^{(0)}_{\text{grav}}=\frac{1}{2}\int_{x}h^{\mu\nu}D_{\mu\nu\rho\sigma}h^{\rho\sigma}\,,
\quad S^{(0)}_{\text{gh}}=-\int_{x}b^{\mu}D_{\mu\nu}^{\text{gh}}c^{\nu}\,,
\end{equation}
where $\int_{x}=\int\mathrm{d}^Dx\sqrt{g}$; see App.\,\ref{app:conventions} for further conventions. The kinetic operators introduced here are read off from \eqref{eq:gf-grav-ghost-action}, and they are
\begin{equation}\label{eq:graviton-ghost-diff-ops}
\begin{split}
D_{\mu\nu\rho\sigma} &= 2 R_{\mu(\rho\sigma)\nu} -g_{\mu(\rho}g_{\sigma)\nu} \nabla^2 + g_{\mu\nu}g_{\rho\sigma} \left(\frac{2\Lambda}{D-2} + \left( 1-\frac{2}{\varepsilon^2\xi}\right) \nabla^2  \right) \\
&\hspace{0.5cm}+\left( 1-\frac{1}{\xi} \right) \left( g_{\rho(\mu}\nabla_{\nu)}\nabla_{\sigma} + g_{\sigma(\mu}\nabla_{\nu)}\nabla_{\rho} \right) - \left( 1 - \frac{2}{\varepsilon\xi} \right) \left( g_{\mu\nu}\nabla_{(\rho} \nabla_{\sigma)} + g_{\rho\sigma}\nabla_{(\mu}\nabla_{\nu)} \right) \,,\\
D^{\text{gh}}_{\mu\nu} &= -g_{\mu\nu}\nabla^2 -\left(1-\frac{2}{\varepsilon}\right)\nabla_{\mu}\nabla_{\nu} -\frac{2\Lambda}{D-2}g_{\mu\nu} \,.
\end{split}
\end{equation}
In simplifying the above expressions, we have used the fact that the background metric satisfies the equation of motion.

\paragraph{Interaction terms:} The graviton and ghost interaction terms are read off from the higher-order terms in the actions \eqref{eq:action-coupling-power-expansion} and \eqref{eq:action-coupling-power-expansion-ghost}. The ghost action terminates at order $O(\kappa)$, and so it only gives a cubic interaction of the form
\begin{equation}\label{eq:ghost-int}
S^{(1)}_{\text{gh}}=\int_x b^{\mu}\bigg[\nabla^{\nu}\left(\nabla_{\rho}h_{\mu\nu}c^{\rho}+2h_{\rho(\mu}\nabla_{\nu)}c^{\rho}\right)-\frac{1}{\varepsilon}\nabla_{\mu}\left(\nabla_{\rho}h\,c^{\rho}+2h^{\alpha\beta}\nabla_{\alpha}c_{\beta}\right)\bigg]\,.
\end{equation}
An alternative form, which we will find convenient later, is found by integrating by parts, giving
\begin{equation}\label{eq:S1-ghost}
S^{(1)}_{\text{gh}}=-\frac{1}{2}\int_{x}h_{\mu\nu}T^{\mu\nu}_{\text{gh}}\,,
\end{equation}
where the ghost stress tensor is given by
\begin{align}\label{eq:ghoststresstensor}
T_{\text{gh}}^{{\mu\nu}}={}&-\frac{2}{\sqrt{\bar{g}}}\frac{\delta S_{\text{gh}}^{(1)}}{\delta h_{\mu\nu}}\\
={}&{2}\nabla^\rho b^{(\mu}\nabla_\rho c^{\nu)}-2\nabla_\rho{\nabla^{(\nu}b^{\mu)}}c^{\rho} +{2(\nabla^{(\mu}b^\rho)(\nabla_\rho c^{\nu)})-2(\nabla^{(\mu}b^{\nu)})(\nabla_\rho c^\rho)}\nn\\
&+\frac{2}{\varepsilon}\Bigl[g^{\mu\nu}\nabla_\rho\nabla_\sigma b^{\sigma}c^{\rho}{-2}(\nabla_\rho b^\rho){\nabla^{(\mu}c^{\nu)}}
+{g^{\mu\nu}(\nabla_\rho b^\rho)(\nabla_\sigma c^\sigma)}\Bigr]\,.
\end{align}
To get the interaction terms of the graviton, we need to introduce some notation. We define
\begin{equation}
C\indices{^\rho_\mu_\nu}:=\nabla_{(\mu}h\indices{_{\nu)}^\rho}-\frac{1}{2}\nabla^{\rho}h_{\mu\nu}\,,
\end{equation}
which is the first-order variation in the Christoffel symbol $\Gamma\indices{^\rho_\mu_\nu}$. Up to a total derivative, the cubic term in the graviton action takes the form
\begin{equation}\label{eq:grav-int}
\begin{split}
S^{(1)}_{\text{grav}}=&\frac{2\Lambda}{D-2}\int_x\left(\frac{1}{6}h^3-hh_{\mu\nu}h^{\mu\nu}+\frac{4}{3}h\indices{_\mu^\nu}h\indices{_\nu^\rho}h\indices{_\rho^\mu}\right)\\
&+\int_x\left(2h^{\mu\nu}-hg^{\mu\nu}\right)\left(C\indices{^\alpha_\mu_\beta}C\indices{^\beta_\nu_\alpha}-C\indices{^\alpha_\mu_\nu}C\indices{^\beta_\alpha_\beta}\right)\\
&+2\int_xg^{\mu\nu}\left(h\indices{^\alpha_\gamma}C\indices{^\gamma_\mu_\beta}C\indices{^\beta_\nu_\alpha}+h\indices{^\beta_\gamma}C\indices{^\alpha_\mu_\beta}C\indices{^\gamma_\nu_\alpha}-h\indices{^\alpha_\gamma}C\indices{^\gamma_\mu_\nu}C\indices{^\beta_\alpha_\beta}-h\indices{^\beta_\gamma}C\indices{^\alpha_\mu_\nu}C\indices{^\gamma_\alpha_\beta}\right)\,.
\end{split}
\end{equation}
Analogous to \eqref{eq:S1-ghost}-\eqref{eq:ghoststresstensor}, we can identify from \eqref{eq:grav-int} a ``graviton stress tensor,'' which reads
\begin{equation}\label{eq:graviton-stress-tensor}
T^{\mu\nu}_h(x)=-\frac{2}{\sqrt{g}}\frac{\delta S_{\text{grav}}^{(1)}}{\delta h_{\mu\nu}(x)}\,.
\end{equation}
This quantity will be useful when manipulating the cubic graviton interaction in diagrams.
\begin{figure}
\centering
\begin{tikzpicture}
\begin{scope}
\draw[very thick, dashed, segmentarrows] (-1,-1) -- (0,0) -- (-1,1);
\draw[very thick, style={decorate, decoration={snake, amplitude = 0.4mm, segment length = 3mm}}] (0,0) -- (1,0);
\end{scope}
\begin{scope}[xshift = 4cm]
\draw[very thick, style={decorate, decoration={snake, amplitude = 0.4mm, segment length = 3mm}}] (-1,-1) -- (0,0);
\draw[very thick, style={decorate, decoration={snake, amplitude = 0.4mm, segment length = 3mm}}] (-1,1) -- (0,0);
\draw[very thick, style={decorate, decoration={snake, amplitude = 0.4mm, segment length = 3mm}}] (0,0) -- (1,0);
\end{scope}
\begin{scope}[xshift = 8cm]
\draw[very thick, style={decorate, decoration={snake, amplitude = 0.4mm, segment length = 3mm}}] (-1,-1) -- (0,0);
\draw[very thick, style={decorate, decoration={snake, amplitude = 0.4mm, segment length = 3mm}}] (1,1) -- (0,0);
\draw[very thick, style={decorate, decoration={snake, amplitude = 0.4mm, segment length = 3mm}}] (1,-1) -- (0,0);
\draw[very thick, style={decorate, decoration={snake, amplitude = 0.4mm, segment length = 3mm}}] (-1,1) -- (0,0);
\end{scope}
\end{tikzpicture}
\caption{The three- and four-point vertices extracted from $S^{(1)}_{\text{gh}}$, $S^{(1)}_{\text{grav}}$, and $S^{(2)}_{\text{grav}}$, respectively. A dashed line corresponds to a ghost field, and a wavy line corresponds to a graviton. }\label{fig:3-point-vertices}
\end{figure}
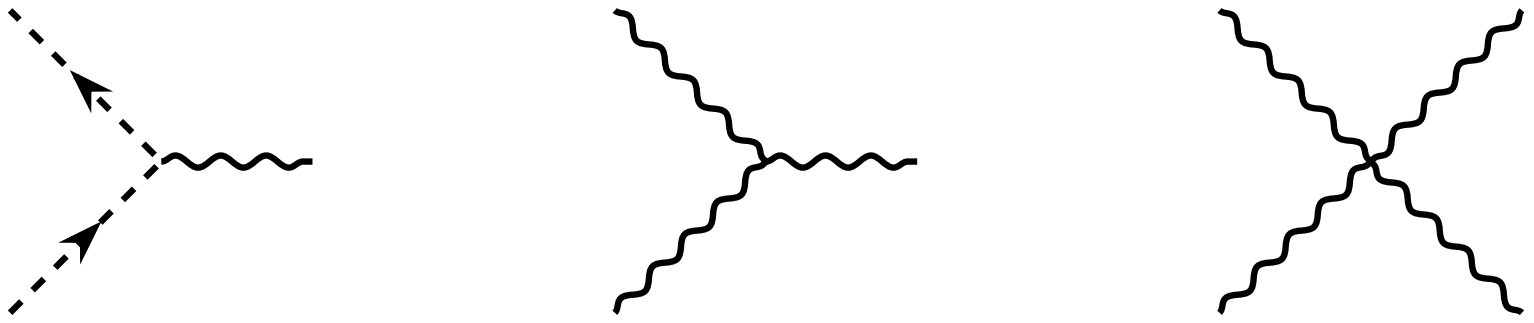

Summarising, from $S^{(1)}_{\text{gh}}$ and $S^{(1)}_{\text{grav}}$ we obtain the three-point vertices of this theory, involving gravitons and ghost fields, which are the first two diagrams depicted in Fig.\,\ref{fig:3-point-vertices}. If we continue the expansion in $\kappa$,  $S^{(2)}_{\text{grav}}$ contains a four-point vertex for the graviton, which corresponds to the third diagram in Fig.\,\ref{fig:3-point-vertices}.

\subsection{Coupling in matter}

Going one step beyond the study of pure gravity, we now consider the path integral
\begin{equation}\label{eq:Zgravmatter}
Z_{\text{grav}+\text{matter}}[M]=\int\frac{\mathcal{D}\bar{g}\mathcal{D}\phi}{|\text{Diff}(M)|}e^{-S_{\text{EH}}[\bar{g}]-S_{\text{KG}}[\phi;\bar{g}]}\,,
\end{equation}
where the integral is now over metrics $\bar{g}$ and real scalar fields $\phi$ on $M$. The integral over scalar fields is weighted by the usual Klein-Gordon action
\begin{equation}
S_{\text{KG}}[\phi;\bar{g}]=\frac{1}{2}\int\mathrm{d}^Dx\sqrt{\bar{g}}\left(\bar{g}^{\mu\nu}\partial_{\mu}\phi\partial_{\nu}\phi+m^2\phi^2\right)\,,
\end{equation}
with $m$ the classical (bare) mass of $\phi$. As in the case of pure gravity, we treat the gravitational path integral perturbatively around a solution $(g,\varphi)$ to the equations of motion
\begin{equation} \label{eq:eom-scalar-metric}
R_{\mu\nu}-\frac{1}{2}g_{\mu\nu}R+\Lambda g_{\mu\nu}=\frac{\kappa^2}{4}T^\text{cl}_{\mu\nu}\,,\qquad (\nabla^2-m^2)\varphi=0\,,
\end{equation}
with classical stress tensor
\begin{equation}\label{eq:stresstensor}
T_{\mu\nu}^\text{cl}=\frac{2}{\sqrt{\bar{g}}}\frac{\delta S_{\text{KG}}}{\delta\bar{g}^{\mu\nu}}\bigg|_{\substack{\bar{g}=g\\\phi=\varphi}}=\partial_{\mu}\varphi\partial_{\nu}\varphi-\frac{1}{2}g_{\mu\nu}(g^{\rho\sigma}\partial_{\rho}\varphi\partial_{\sigma}\varphi+m^2\varphi^2)\,.
\end{equation}
Since $M$ is compact and $g$ has Euclidean signature, the spectrum of the Laplacian is non-positive, and so the background scalar must vanish, $\varphi=0$, if we assume $m^2>0$. In this case, the classical stress tensor vanishes, $T^\text{cl}_{\mu\nu}=0$, and the background metric $g$ is a solution to the  Einstein equations (with cosmological constant $\Lambda$).

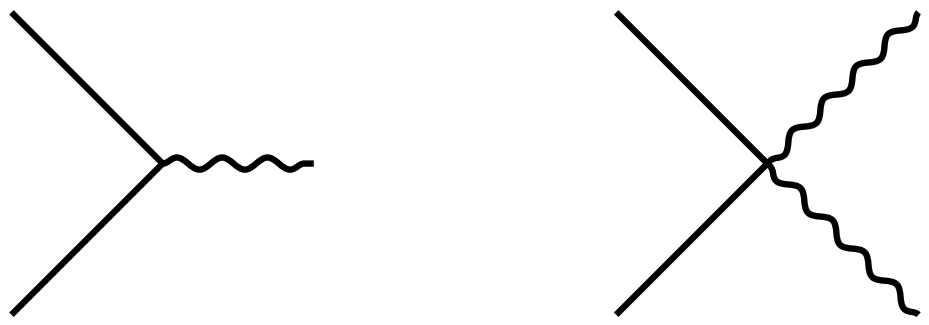
\begin{figure}
\centering
\begin{tikzpicture}
\begin{scope}
\draw[very thick] (-1,-1) -- (0,0) -- (-1,1);
\draw[very thick, style={decorate, decoration={snake, amplitude = 0.4mm, segment length = 3mm}}] (0,0) -- (1,0);
\end{scope}
\begin{scope}[xshift = 4cm]
\draw[very thick] (-1,-1) -- (0,0) -- (-1,1);
\draw[very thick, style={decorate, decoration={snake, amplitude = 0.4mm, segment length = 3mm}}] (1,-1) -- (0,0);
\draw[very thick, style={decorate, decoration={snake, amplitude = 0.4mm, segment length = 3mm}}] (1,1) -- (0,0);
\end{scope}
\end{tikzpicture}
\caption{Three- and four-point vertices extracted from $S^{(1)}_{\text{KG}}$ and $S^{(2)}_{\text{KG}}$. A straight line corresponds to a scalar field, while a wavy line is a graviton.} \label{fig:scalar-graviton-vertices}
\end{figure}

The quantisation of the theory now follows the same steps as in Sec.\,\ref{sec:grav-eft}. Specifically, we expand $\bar{g}_{\mu\nu}=g_{\mu\nu}+\kappa h_{\mu\nu}$ and treat $h$ and $\phi$ as perturbative fields. We gauge fix the diffeomorphism symmetry of the theory using the functional \eqref{eq:gauge-fixing-functional}. The resulting path integral takes the form 
\begin{equation}\label{eq:Z-grav-matter-def}
Z_{\text{grav+matter}}[M]=\int\mathcal{D}h\, \mathcal{D}\phi\,\mathcal{D}'(b,c)\exp\left(-S_{\text{grav}}[h;g]-S_{\text{gh}}[b,c,h;g]-S_{\text{KG}}[\phi,h;g]\right)\,,
\end{equation}
where the graviton and ghost actions are the same as in Sec.\,\ref{sec:grav-eft}. The only difference now is the scalar action $S_{\text{KG}}[\phi,h;g]$. Expanding the scalar action in the same fashion as in \eqref{eq:action-coupling-power-expansion}, the first few terms are 
\begin{equation}\label{eq:kg-interactions}
\begin{split}
S^{(0)}_{\text{KG}}[\phi;g]&=\frac{1}{2}\int_x\left(g^{\mu\nu}\partial_{\mu}\phi\partial_{\nu}\phi+m^2\phi^2\right)\,,\\
S^{(1)}_{\text{KG}}[\phi,h;g]&=-\frac{1}{2}\int_xh_{\mu\nu}T_\phi^{\mu\nu}\,,\\
S^{(2)}_{\text{KG}}[\phi,h;g]&=\frac{1}{2}\int_x\bigg(\left(\frac{1}{8}h^2-\frac{1}{4}h_{\mu\nu}h^{\mu\nu}\right)(g^{\rho\sigma}\partial_{\rho}\phi\partial_{\sigma}\phi+m^2\phi^2)\\
&\hspace{3.5cm}+\left(h\indices{^\mu_\rho}h^{\rho\nu}-\frac{1}{2}hh^{\mu\nu}\right)\partial_{\mu}\phi\partial_{\nu}\phi\bigg)\,.
\end{split}
\end{equation}
$S^{(0)}_{\text{KG}}[\phi;g]$ describes the Gaussian contribution, which corresponds to the one-loop determinant of the scalar field on a fixed background. The graviton-scalar interaction vertices can be read off from $S^{(1)}_{\text{KG}}[\phi,h;g]$ and $S^{(2)}_{\text{KG}}[\phi,h;g]$: these give rise to a three-point interaction at order $\kappa$ and a four-point vertex at order $\kappa^2$. Both of these vertices are depicted in Fig.\,\ref{fig:scalar-graviton-vertices}. Above $T^{\mu\nu}_\phi$ is the quantum stress tensor, evaluated on the background $g$, taking the same expression as \eqref{eq:stresstensor} with $\varphi\rightarrow\phi$. An alternative rewriting of this is
\eq{
    T^{\mu\nu}_\phi(x)=-\frac{2}{\sqrt{g}}\frac{\delta S^{(1)}_\text{KG}}{\delta h_{\mu\nu}(x)}~,
}
mirroring \eqref{eq:S1-ghost} and \eqref{eq:graviton-stress-tensor}.

\subsection{Organising perturbation theory}\label{sec:organizing-pert-theory}

In Sec.\,\ref{sec:2-loop}, we will concern ourselves with computing specific two-loop corrections to the gravitational partition function coupled to matter on $M$. The specific physical quantity we will consider is the ratio 
\begin{equation}\label{eq:ratio-of-partition-functions}
\frac{Z_{\text{grav+matter}}[M]}{Z_{\text{grav}}[M]Z_{\text{matter}}[M,g]}\,,
\end{equation}
where $Z_{\text{grav}}$ and $Z_{\text{grav+matter}}$ are defined in \eqref{eq:Z-grav-def} and \eqref{eq:Z-grav-matter-def}, respectively. The matter path integral is the Gaussian contribution arising from quantising a scalar field on a fixed background metric $g$:
\begin{equation}\label{eq:Z-matter-def}
Z_{\text{matter}}[M,g]=\int\mathcal{D}\phi\,e^{-S_{\text{KG}}[\phi;g]}\,.
\end{equation}
This ratio of path integrals can be computed in perturbation theory around the background metric $g$. The physical meaning of \eqref{eq:ratio-of-partition-functions} is as follows. On a Euclidean manifold $M$, the path integral of a quantum field theory is associated, by analogy to partition functions in statistical physics, to a free energy $F=-\log{Z}$. Thus, the negative logarithm of \eqref{eq:ratio-of-partition-functions} computes the difference
\begin{equation}\label{eq:gravitational-binding-energy}
\Delta F=F_{\text{grav+matter}}-F_{\text{grav}}-F_{\text{matter}}\,.
\end{equation}
One can interpret $\Delta F$ as the gravitational binding energy associated with the interaction between the graviton and the scalar field.

Our objective is to evaluate \eqref{eq:ratio-of-partition-functions} perturbatively in the gravitational coupling, $\kappa$. This will lead to a diagrammatic expression for $\Delta F$. The two gravitational path integrals in \eqref{eq:ratio-of-partition-functions} admit expansions of the form
\begin{equation}
\begin{split}\label{eq:expansion-Z-grav-matter}
Z_{\text{grav}}[M]&=e^{-S_{\text{EH}}[g]}\sqrt{\frac{\Delta_{\text{gh}}}{\Delta_{\text{grav}}}}\left(1+\sum_{\ell=2}^{\infty}\kappa^{2\ell-2}(\ell\text{-loop graviton + ghost diagrams})\right)\,,\\
Z_{\text{grav+matter}}[M]&=e^{-S_{\text{EH}}[g]}\sqrt{\frac{\Delta_{\text{gh}}}{\Delta_{\text{grav}}\Delta_{\phi}}}\left(1+\sum_{\ell=2}^{\infty}\kappa^{2\ell-2}(\ell\text{-loop graviton + ghost + scalar diagrams})\right)\,,
\end{split}
\end{equation}
where $\Delta_{\text{gh}}$, $\Delta_{\text{gr}}$, and $\Delta_{\phi}$ are the determinants of the ghost, graviton, and scalar kinetic operators, respectively, on a fixed background. Since the path integral \eqref{eq:Z-matter-def} simply produces $\Delta_{\phi}^{-1/2}$, we find
\begin{equation}\label{eq:partition_ratio}
\frac{Z_{\text{grav+matter}}[M]}{Z_{\text{grav}}[M]Z_{\text{matter}}[M,g]}=\frac{\left(1+\displaystyle\sum_{\ell=2}^{\infty}\kappa^{\ell}(\ell\text{-loop graviton + ghost + scalar diagrams})\right)}{\left(1+\displaystyle\sum_{\ell=2}^{\infty}\kappa^{\ell}(\ell\text{-loop graviton + ghost diagrams})\right)}\,.
\end{equation}
Standard combinatorial arguments show that this ratio is computed by summing over only those diagrams which contain at least one scalar propagator. At order $O(\kappa^2)$, there are five such diagrams, which we will analyse in detail in Sec.\,\ref{sec:2-loop}:
\begin{equation*}
\bigtheta\,,\quad\bigfigeight\,,\quad\bigdumbscalar\,,\quad\bigdumbgrav\,,\quad\bigdumbghost\,.
\end{equation*}
These diagrams arise from computing the free correlators that contribute to a perturbative expansion of $\Delta F$, namely
\begin{equation}\label{eq:deltaf-two-loop}
\Delta F=-\kappa^2\left(\frac{1}{2}\Braket{S^{(1)}_{\text{KG}}S^{(1)}_{\text{KG}}}_0-\Braket{S^{(2)}_{\text{KG}}}_0+\Braket{S^{(1)}_{\text{KG}}S^{(1)}_{\text{grav}}}_0+\Braket{S^{(1)}_{\text{KG}}S^{(1)}_{\text{gh}}}_0\right)+O(\kappa^4)\,,
\end{equation}
where the bracket $\braket{\cdot}_0$, which we will use throughout the remainder of this paper, is defined by the free path integral
\begin{equation}
\Braket{\mathcal{O}[h,b,c,\phi]}_0:=\frac{\int\mathcal{D}h\, \mathcal{D}\phi\,\mathcal{D}'(b,c)\,e^{-S^{(0)}_{\text{grav}}-S^{(0)}_{\text{gh}}-S^{(0)}_{\text{KG}}}\,\mathcal{O}[h,b,c,\phi]}{\int\mathcal{D}h\, \mathcal{D}\phi\,\mathcal{D}'(b,c)\,e^{-S^{(0)}_{\text{grav}}-S^{(0)}_{\text{gh}}-S^{(0)}_{\text{KG}}}}\,.
\end{equation}
As is standard in perturbative quantum field theory, these expectation values are divergent and so in order to define $\Delta F$ we will need to specify a regularisation scheme. We will address this shortly in Sec.\,\ref{sec:dim-reg}.

There are three important comments to make regarding this expansion. First, in principle, one could evaluate the path integrals in \eqref{eq:expansion-Z-grav-matter} separately, and then take the ratio in \eqref{eq:partition_ratio}. We will not do that here; our focus will be on the five diagrams contributing to $\Delta F$ at order $\kappa^2$. (Although it would be interesting to evaluate $Z_{\text{grav}}[M]$ using perturbative methods.) Second, one might worry about the repercussions that the wrong-sign kinetic term of the conformal mode \cite{gibbons1978path} might have for our perturbative expansion beyond one loop. Wick-rotating the conformal mode does not interfere with this procedure.\footnote{At one loop, this Wick rotation leads to an overall phase \cite{Polchinski:1988ua}.} In the diagrammatics above, we define the graviton propagator as the inverse of the kinetic operator, for all of its components without the Wick rotation and evaluate the appropriate diagrams. One could instead keep track of the rotated components, but it does not affect the final answer for $\Delta F$. Finally, we have so far left implicit the diffeomorphism-invariant
path integral measures for the metric and scalar \cite{Leutwyler:1964,DeWitt:1967ub,Fradkin:1973,Fujikawa:1983im}.
In dimensional regularisation, which we will discuss in Sec.\,\ref{sec:dim-reg},
the ultralocal contributions from these measures are proportional to
$\delta_g^{(D)}(x,x)$ and vanish by \eqref{eq:deltazero}.
If we proceed with a cutoff regulator such as a lattice, these terms can contribute
and must be accounted for.\footnote{See  \cite{Shushpanov:1998ms}
for an example in lattice chiral perturbation theory.}

\subsection[Propagators on \texorpdfstring{$S^D$}{Sphere}]{\boldmath Propagators on \texorpdfstring{$S^D$}{Sphere}}\label{sec:propagators}

At this point, we specialise our analysis to the $D$-sphere, i.e., $M=S^D$. For this topology, provided $\Lambda>0$, the unique maximally-symmetric solution to Einstein's equations is given by the round metric of radius $\ell^2=(D-1)(D-2)/2\Lambda$. For this background, the equations of motion for the scalar, graviton, and ghost propagators turn out to be explicitly solvable in terms of special functions. This is described in much more explicit detail in the companion paper \cite{Bourne:TBC2}. Here we will simply quote the results that we will need for computing two-loop integrals in Sec.\,\ref{sec:2-loop}.

\paragraph{Massive scalar field:}
We will start with the massive scalar field. Its propagator is defined by the tree-level two-point function
\begin{equation}\label{eq:def-scalar-G}
G(x,y):=\braket{\phi(x)\phi(y)}_0
\end{equation}
and satisfies the differential equation
\begin{equation}\label{eq:scalarGreenEOM}
     (-\nabla_x^2 + m^2)G(x,y) = \delta_g^{(D)}(x,y)~,
\end{equation}
where $\delta^{(D)}_g(x,y)$ is the curved-space delta function defined in \eqref{eq:def-delta}. This differential equation can be solved explicitly, yielding the propagator
\begin{equation}\label{eq:Green-scalar}
    G(z) = \ell^{2-D}\frac{\Gamma(\Delta)\Gamma(\bar\Delta)}{\Gamma(\frac{D}{2})(4\pi)^{\frac{D}{2}}}\,\hypgeo{\Delta}{\bar\Delta}{\frac{D}{2}}{z}~,
\end{equation}
where $z=(1+\cos(\theta/\ell))/2$, and $\theta$ is the geodesic distance between $x$ and $y$. The weights $\Delta$ and $\bar{\Delta}$ are defined to satisfy
\begin{equation}\label{eq:delta-deltabar-definition}
\Delta+\bar\Delta=D-1\,,\quad \Delta\bar\Delta=m^2\ell^2
\end{equation}
For definiteness of expressions, we will take
\beq\label{eq:Delta_bDelta_nu_def}
    \Delta=\frac{D-1}{2}+\nu~,\qquad \bar \Delta =\frac{D-1}{2}-\nu~,\qquad \nu=\sqrt{\frac{(D-1)^2}{4}-m^2\ell^2}~.
\eeq
Since it will be convenient later, we will also define
\begin{equation}\label{eq:unit-sphere-propagator}
    {\cal G}_m(z):=\frac{\Gamma(\Delta)\Gamma(\bar\Delta)}{\Gamma(\frac{D}{2})(4\pi)^{\frac{D}{2}}}\hypgeo{\Delta}{\bar\Delta}{\frac{D}{2}}{z}~,
\end{equation}
to be the massive scalar propagator on the unit sphere, i.e., with $\ell=1$.

In the coincident limit $z\to 1$, the divergence of the propagator is independent of the mass and takes the form
\begin{equation}\label{eq:div-G-positiveD}
    G(z)\sim\ell^{2-D}\frac{\Gamma(\tfrac{D}{2}-1)}{(4\pi)^{D/2}}\frac{1}{(1-z)^{D/2-1}}\,,\qquad z\to 1\,,
\end{equation}
assuming that $D>2$. Alternatively, in terms of the geodesic distance $\theta$, we have
\begin{equation}
G(\theta)\sim\frac{\Gamma(\tfrac{D}{2}-1)}{4\pi^{D/2}}\frac{1}{\theta^{D-2}}\,,\qquad\theta\to 0\,.
\end{equation}
Another sometimes useful way to write the scalar propagator is in a basis of spherical harmonics
\begin{align}\label{eq:propagatorexpansion}
    G(z)=\ell^{2-D}\sum_{L=0}^{\infty}\sum_{a=1}^{d_L(D)}\frac{Y_{La}(x)Y_{La}(y)}{\lambda_L+\Delta \bar\Delta}\,,
\end{align}
with $\lambda_L=L(L+D-1)$. We spell out our conventions for spherical harmonics in App.\,\ref{app:spherical-harmonics}.

\paragraph{Graviton:} The graviton propagator is defined by the two-point function
\begin{equation}
G^{\mu\nu\rho'\sigma'}(x,y)=\braket{h^{\mu\nu}(x)h^{\rho'\sigma'}(y)}_0\,,
\end{equation}
where unprimed indices live in the tangent space at $x$, whereas primed indices live in the tangent space at $y$. This makes the graviton propagator a bi-tensor, and the symmetries of our setup make it a maximally symmetric bi-tensor. 

The differential equation obeyed by the graviton is
\begin{equation}\label{eq:graviton-propagator-eom}
D_{\mu\nu\rho\sigma}G^{\rho\sigma\alpha'\beta'}(x,y)=\Lambda\indices{_\mu^{(\alpha'}}\Lambda\indices{_\nu^{\beta')}}\delta^{(D)}_g(x,y)\,,
\end{equation}
where $\Lambda_\mu^{\nu'}$ is the matrix that parallel transports vectors living at $x$ to $y$, and $D_{\mu\nu\rho\sigma}$ is given in \eqref{eq:graviton-ghost-diff-ops}. Although it is possible to solve this equation on $S^D$ for arbitrary choice of gauge parameters ($\varepsilon$, $\xi$), in \cite{Bourne:TBC2} we argued that a convenient choice of gauge is 
\begin{equation}\label{eq:super-gauge}
   \varepsilon= \frac{2D(D-1)}{D^2+D-4}~, \quad {\rm and} \quad    \xi=\frac{D+1}{D-1}~,
\end{equation}
which we coined the SNCT gauge (simple and no-contact-terms gauge). The solution in this gauge reads\footnote{In \eqref{eq:graviton_split} $\sigma^\mu=\nabla^\mu \sigma$ and $\sigma^{\nu'}=\nabla^{\nu'}\sigma$, with $\sigma = \cos(\theta/\ell)$, are tangent vectors to the geodesic at $x$ and $y$, respectively. As in \cite{Allen:1985wd}, one could have used the $\sigma$ basis to fully specify $G^{\rho\sigma\lambda'\tau'}(x,y)$; we have decided to use a mixed basis, favouring covariant derivatives, since it will be convenient in the loop integrals.} 
\begin{multline}\label{eq:graviton_split}
    G^{\rho\sigma\lambda'\tau'}(x,y) = \ell^4 \nabla^{(\rho|}\nabla^{(\lambda'}\left[\sigma^{\tau') | \sigma)} \mathsf{g}_1(z) \right] + \ell^4\nabla^\rho\nabla^\sigma\nabla^{\lambda'}\nabla^{\tau'}\mathsf{g}_2(z) \\+ \ell^2\left[ \nabla^\rho\nabla^\sigma g^{\lambda'\tau'} + \nabla^{\lambda'}\nabla^{\tau'}g^{\rho\sigma} \right]\mathsf{g}_3(z) 
    + \ell^4\sigma^{\rho(\lambda'} \sigma^{\tau')\sigma}\mathsf{g}_4(z) +  g^{\rho\sigma}g^{\lambda'\tau'} \mathsf{g}_5(z)~,
\end{multline}
where the functions $\mathsf{g}_i$ take the form
\begin{equation}\label{eq:gexplicit}
\begin{aligned}
  \mathsf{g}_1(z) =&  \frac{4\,\ell^{2-D}}{D-1} {\cal H}_0'(z)~, \\
    \mathsf{g}_2(z) =&   \frac{\ell^{2-D}}{(D-1)(D-2)}\Biggl[ \left(4-2D(D-3)\right){\cal H}_0(z) + D(1-2z){\cal H}_0'(z) \\
    &\hspace{4.5cm}+ \frac{(D-3)D+4}{2(D-1)^2} \left( {\cal G}_{\mathfrak{m}}(z) - {\cal H}_0''(z) \right) \Biggr]~, \\
    \mathsf{g}_3(z) =& \frac{\ell^{2-D}}{(D-1)(D-2)}\Biggl[-4(D-4)(D-1){\cal H}_0(z)+2(D-1)(1-2z){\cal H}_0'(z)\\  
    &\hspace{5.5cm}+ {\cal G}_{\mathfrak{m}}(z) - {\cal H}_0''(z) + \frac{\Gamma (D+1)}{\Gamma \left(\frac{D}{2}\right)(4\pi)^{\frac{D}{2}}}z^2 \Biggr]~, \\
    \mathsf{g}_4(z) =& \ell^{2-D} \left[\frac{(2-3 D) \Gamma (D+1)}{2 D \left(D^2-3 D+2\right) \Gamma \left(\frac{D}{2}\right)(4\pi)^{\frac{D}{2}}}+{\cal H}_0''(z) \right]~, \\
    \mathsf{g}_5(z) = & \frac{\ell^{2-D}}{(D-2)}\Biggl[ (1-2z)(2 (D-3) {\cal H}_0'(z)+(2 z-1) {\cal H}_0''(z) )+ \frac{(D z (2 z-1)+1) \Gamma (D+1)}{(D-1) D \Gamma \left(\frac{D}{2}\right)(4\pi)^{\frac{D}{2}}} \Biggr]~.
\end{aligned}
\end{equation}
Here, $\mathcal{G}_{\mathfrak{m}}$ is the scalar propagator on the unit sphere, as in \eqref{eq:unit-sphere-propagator}, evaluated at an effective mass $\mathfrak{m}$, and $\mathcal{H}_0$ is a higher hypergeometric function. Specifically,
\begin{equation}
\begin{aligned}\label{eq:Gm-H0}
    {\cal G}_{\mathfrak{m}}(z) &= \frac{\Gamma(\Delta_+)\Gamma(\Delta_-)}{\Gamma(\frac{D}{2})(4\pi)^{\frac{D}{2}}}\hypgeo{\Delta_+}{\Delta_-}{\frac{D}{2}}{z}~,\\
     {\cal H}_0(z) &= \frac{z^3}{6} \frac{\Gamma(D)}{\Gamma\left( \frac{D}{2}+1 \right)(4\pi)^{\frac{D}{2}}}\hypgeopq{3}{2}{1,1,D}{4,\frac{D}{2}+1}{z}~,
\end{aligned}
\end{equation}
with weights
\begin{equation}
        \Delta_{\pm}=\frac{D-1}{2}\left[ 1\pm\sqrt{\frac{ (D+1) (D+4)}{D(D-3)+4}} \right]~
\end{equation}
and effective mass $\mathfrak{m}^2\ell^2=\Delta_+\Delta_-$. The function $\mathcal{H}_0$ is related to an appropriately regulated massless scalar propagator $\mathcal{G}_0$ via
\begin{equation}\label{eq:G0}
    \mathcal{G}_0(z) = \mathcal{H}_0''(z) = z\frac{\Gamma(D)}{\Gamma\left( \frac{D}{2}+1 \right)(4\pi)^{\frac{D}{2}}}\hypgeopq{3}{2}{1,1,D}{2,\frac{D}{2}+1}{z}~.
\end{equation}
It will be useful in Sec.\,\ref{sec:dim-reg} to note that $\mathcal{G}_{\mathfrak{m}}$ and $\mathcal{H}_0$ satisfy the differential equations
\begin{equation}
\begin{aligned}\label{eq:fund-ode-graviton}
    z(1-z){\cal H}_0''(z) + \frac{D-4}{2}(1-2z) {\cal H}_0'(z) + 2(D-3){\cal H}_0(z)=&\, \frac{\Gamma(D)}{\Gamma\left( \frac{D}{2} \right)(4\pi)^{\frac{D}{2}}}\frac{z^2}{2}~, \\
    z(1-z) {\cal G}_{\mathfrak{m}}''(z) +  \frac{D}{2}(1-2 z){\cal G}_{\mathfrak{m}}'(z) + \frac{2 (D-1)^2 D}{D(D-3)+4} {\cal G}_{\mathfrak{m}}(z) =&\, 0~. 
\end{aligned}
\end{equation}

The appeal of this gauge is that the special functions \eqref{eq:Gm-H0} and \eqref{eq:G0} are significantly simpler relative to other gauges on $S^D$. Also, our gauge \eqref{eq:super-gauge} is compatible with a flat space limit: this makes it straightforward to promote $G^{\rho\sigma\lambda'\tau'}(x,y) $ to be the appropriate distribution without the necessity of contact terms. It is possible to construct a gauge where the massive propagator ${\cal G}_{\mathfrak{m}}$ does not contribute to $G^{\rho\sigma\lambda'\tau'}(x,y)$. This is the Moga-Skenderis gauge \cite{Moga:2025sqh}. This is an indication that the final gauge-invariant expression should be independent of ${\cal G}_{\mathfrak{m}}$, which we will highlight in the upcoming sections. A shortcoming of using the Moga-Skenderis gauge is the presence of contact terms, which need to be tracked in a perturbative analysis.  

\paragraph{Ghost fields:} Finally, we introduce the ghost propagator, defined by the two-point function
\begin{equation}
G_{\text{gh}}^{\mu\nu'}(x,y)=\braket{b^{\mu}(x)c^{\nu'}(y)}_0\,,
\end{equation}
which solves the differential equation
\begin{equation}\label{eq:greens-ghost}
    D^{\mathrm{gh}}_{\mu\nu}\, G^{\nu\rho'}_{\mathrm{gh}}(x,y)  = \Lambda^{\rho'}_{\ \mu}  \delta_g^{(D)}(x,y)- (\Pi^{\mathrm{KV}})^{\rho'}_{\ \mu}(x,y)~,
\end{equation}
where $D^{\mathrm{gh}}_{\mu\nu}$ is given in \eqref{eq:graviton-ghost-diff-ops} and $\Pi^{\text{KV}}$ is the projection operator
\begin{equation}
\left(\Pi^{\text{KV}}\right)\indices{^{\rho'}_{\mu}}(x,y)=\sum_{i}\zeta^{(i)}_{\mu}(x)\zeta^{(i)\rho'}(y)\,.
\end{equation}
Here, $\zeta^{(i)}$ are an orthonormal basis for the Killing vectors on the sphere. The inclusion of $\Pi^{\text{KV}}$ into the equations of motion is a result of the fact that the path integral over the ghosts runs over non-zero modes of the ghost operator $D_{\mu\nu}^{\text{gh}}$, and in particular $c$ lives in the space of vector fields orthogonal to the space of Killing vectors. See \cite{Bourne:TBC2} for a more complete discussion.

Just as in the case of the graviton, we can expand the ghost propagator in a basis of maximally symmetric bitensors on the sphere. A convenient choice of decomposition is
\begin{equation}
G_{\mathrm{gh}}^{\nu\rho'} = h_1(z)\ell^2\sigma^{\nu\rho'} + h_2(z)\ell^2\sigma^\nu \sigma^{\rho'} + h_c \left( \Pi^{\mathrm{KV}} \right)^{\nu\rho'}(z)~,
\end{equation}
where $h_1(z)$ and $h_2(z)$ are distributions on the sphere satisfying a complicated set of coupled ODEs, and $h_c$ is a constant fixed by requiring the orthogonality of the propagator to the Killing vectors.  
In the gauge \eqref{eq:super-gauge}, we find
\begin{equation}
\begin{aligned}
    h_1(z) &= \ell^{2-D}\Bigg[ -\frac{D-1}{2}(1-2z){\cal G}_0(z)
    -\left(\frac{1}{4(D-1)} + z(1-z)\right){\cal G}_0'(z)\\ &\qquad\qquad\quad+ \frac{1}{4(D-1)}{\cal G}_{\mathfrak{m}}'(z)\Bigg] ~, \\
    h_2(z) &= \ell^{2-D}\Bigg[ -\frac{D-1}{2}{\cal G}_0(z) + \frac{1}{4}(1-2z){\cal G}_0'(z) - \frac{1}{8(D-1)}{\cal G}_0''(z) \\&\qquad\qquad\quad+\frac{1}{8(D-1)}{\cal G}_{\mathfrak{m}}''(z) \Bigg]~,\\
    h_c &= -\frac{\ell^2}{2 (D+1)} \Bigg[\frac{2}{D-1}+\frac{2}{D+1}+2 \psi(D-1)+2 \gamma -1\Bigg]~.
\end{aligned}
\end{equation}
Here $\psi$ is the digamma function and $\gamma$ is the Euler-Mascheroni constant.

\section{Dimensional regularisation in position space}\label{sec:dim-reg}

The last ingredient needed to evaluate loop diagrams on $S^D$ is to discuss the procedure we use to tame the divergences that one unavoidably encounters. In this section, we will display how to regulate quantities appearing in the diagrams by implementing dimensional regularisation in position space. There are a few alternative ways one could have proceeded; this will turn out to be relatively simple given that the propagators in Sec.\,\ref{sec:propagators} are written in terms of special functions we can analytically continue in $D$. In short, our spatial procedure implements a point-split regularisation. This is equivalent to the approach in \cite{Dowker:1975tf}, and appropriate comparisons are discussed.

The basic idea of dimensional regularisation is to find a domain of $D$ for which the expression at hand, either an integral or operator, can be assigned a finite value. Below we will evaluate several expressions and report on the domains of the complex $D$ plane in which they converge. This is the value that we then analytically continue to the values of $D$ that are physical. For the rest of this paper we will use the notation
\eq{
    \left(\cdot\right)\Big|_\dr~,
}
to indicate this procedure. In particular, while expressions without the subscript ``$\dr$'' might only be defined for certain domains of $D$, those with a subscript ``$\dr$'' can be regarded as holding in any $D$ via analytic continuation.

Since this procedure in position space is perhaps less familiar, we include in App.\,\ref{app:dim-reg-mom-position} an analogous discussion in flat space to show that the results here are consistent with the standard use of dimensional regularisation in momentum integrals. We have also checked using Codex GPT-6 Astra that the value reported here matched those using the harmonic sum representation of the propagators. 

\paragraph{The delta function:} We will start with perhaps the simplest object: the $D$-dimensional delta function evaluated at coincident points $\delta^{(D)}_g(x,x)\big|_\dr$. This can be regulated in position space via heat kernel techniques, but it is actually simpler to regulate it by expanding in a basis of spherical harmonics:
\begin{align}
    \delta_g^{(D)}(x,y) = {\frac{1}{\ell^D}}\sum_{L=0}^\infty \sum_{a=1}^{d_L(D)} Y_{L,a}(x)Y_{L,a}(y)~.
\end{align}
At coincidence, we can perform the sum over $a$ at fixed $L$ and use the identity
\begin{equation}
\sum_{a=1}^{d_L(D)} Y_{L,a}(x)^2=\frac{d_L(D)}{V_D}\,,
\end{equation}
where $d_L(D)$ is the degeneracy of the degree $L$ harmonics, given in equation \eqref{eq:spherical-harmonics-degeneracy} and $V_D$ is the volume of the unit sphere given in \eqref{eq:VD-definition}. Thus, as an analytic function of $D$, we have
\begin{equation}
\delta^{(D)}_g(x,x)\Big|_\dr=\frac{1}{{\ell^D}V_D}\sum_{L=0}^{\infty}d_L(D)\Big|_\dr\,.
\end{equation}
This sum can be regulated by noting that
\begin{equation}
\sum_{L=0}^{\infty}d_L(D)t^L=\frac{1+t}{(1-t)^{D}}\,,
\end{equation}
which converges for $|t|<1$ for all $D$. The limit $t\to 1$ converges to zero for $\text{Re}(D)<0$, and so we assign the regularised coincident limit
\begin{equation}\label{eq:deltazero}
\delta_g^{(D)}(x,x)\Big|_{\text{DR}}=0\,.
\end{equation}

\paragraph{Scalar propagator:} The next quantity we will need is the regularised propagator of a massive scalar field in the coincident limit, that is 
\begin{equation}
     \ell^{2-D}{\cal G}_{\dr}(m):=\lim_{y\to x} G (x,y)\Big|_\dr=\ell^{2-D}\lim_{y\to x} {\cal G}_m (x,y)\Big|_\dr~,
\end{equation}
with $G(x,y)$ given by \eqref{eq:def-scalar-G}. For $\text{Re}\, D\geq 2$, this is clearly a divergent quantity as manifest from \eqref{eq:div-G-positiveD}. However, if we extend the range of $D$ to the complex plane, we can establish a domain where it has an ordinary limit.  From \eqref{eq:Green-scalar}, or \eqref{eq:unit-sphere-propagator}, we find 
\begin{align}\label{eq:scalarproplimit}
   \lim_{y\rightarrow x}G(x,y)=\ell^{2-D}\frac{\Gamma\left(1-\frac{D}{2}\right)}{(4\pi)^{D/2}}\frac{\Gamma(\Delta)\Gamma(\bar\Delta)}{\Gamma\left(\frac{D}{2}-\Delta\right)\Gamma\left(\frac{D}{2}-\bar\Delta\right)}~, \qquad \text{Re}\,D<2~.
\end{align}
This can also be shown by using the harmonic sum representation \eqref{eq:propagatorexpansion}, where the sum again converges for $\text{Re}D<2$ as we take $x\to y$. This then defines for all $D$,
\begin{align}\label{eq:mcGdr}
   \mathcal{G}_\dr(m)=\frac{\Gamma\left(1-\frac{D}{2}\right)}{(4\pi)^{D/2}}\frac{\Gamma(\Delta)\Gamma(\bar\Delta)}{\Gamma\left(\frac{D}{2}-\Delta\right)\Gamma\left(\frac{D}{2}-\bar\Delta\right)}~.
\end{align}
We recall that $\Delta$ and $\bar\Delta$ are related to $m$ through \eqref{eq:delta-deltabar-definition}. 

\paragraph{Scalar stress tensor:}
The vertices in \eqref{eq:kg-interactions} introduce derivative couplings between the scalar and graviton. For this reason, another expression that will occur repeatedly is
\begin{align}
\Braket{\left(\partial_{\mu}\phi\, \partial_{\nu}\phi\right)(x)}_{0,\rm DR}:=\lim_{y\to x} S_{\mu\nu}(x,y)\Big|_\dr\;, 
 \end{align}
where we make sense of this as the limit of the point-split version:
\begin{align}\label{eq:pointsplitGreender}
    S_{\mu\nu}(x,y):=\frac12 \left[
\Lambda_\nu{}^{\nu'}(x,y)\nabla_\mu^{(x)}\nabla_{\nu'}^{(y)}
+\Lambda_\mu{}^{\mu'}(x,y)\nabla_\nu^{(x)}\nabla_{\mu'}^{(y)}
\right]G(x,y)\,.
\end{align}
With %
primes denoting $z$-derivatives, parallel
transport gives
\begin{align}\label{eq:scalar_mixed_derivative_point_split}
    S_{\mu\nu}
    &=\frac{G'}{2\ell^2}g_{\mu\nu}
      -\frac14\left(G''+\frac{G'}{z}\right)\sigma_\mu \sigma_\nu\;,
\end{align}
where we recall that $\sigma_{\mu}=\nabla_{\mu}\sigma$. When $\text{Re}\,D<0$, one can show
\begin{align}\label{eq:scalar_directional_coefficient_limit}
    \lim_{z\to1^-}\frac{z(1-z)}{\ell^2}
    \left(G''+\frac{G'}{z}\right)=0\;,
    \qquad \text{Re}\, D<0 \;,
\end{align}
so that the second term in \eqref{eq:scalar_mixed_derivative_point_split} vanishes in the coincident limit. The coincident limit of the first term can be worked out as before, giving
\begin{align}\label{eq:scalar_mixed_derivative_ordinary_limit}
    \Braket{\partial_{\mu}\phi\, \partial_{\nu}\phi}_0
    =-\frac{m^2\ell^{2-D}}{D}{\cal G}_{{\rm DR}}(m) \, g_{\mu\nu}\,,
    \qquad \text{Re}D<0 \;,
\end{align}
with ${\cal G}_{\rm DR}$ given by \eqref{eq:scalarproplimit}. %

Next, we compute the expectation value of the scalar stress tensor \eqref{eq:stresstensor}
\begin{align}\label{eq:scalar_Tphi}
	\Braket{T_{\mu\nu}^\phi(x)}_{0,\rm DR}& := \lim_{y\to x}\mathcal T_{\mu\nu}(x,y)\Big|_\dr\;. 
\end{align}
As before, we define this as the coincident limit of the point-split version
\begin{align}
\mathcal T_{\mu\nu}(x,y)
&:=
S_{\mu\nu}(x,y)-\frac12g_{\mu\nu}(x)
\left(\Lambda^\lambda{}_{\lambda'}(x,y)
	\nabla_\lambda^{(x)}\nabla_{(y)}^{\lambda'} 
	+m^2 \right) G(x,y)\;.\label{eq:point_split_stress_tensors}
\end{align}
The first term is defined in \eqref{eq:pointsplitGreender}. We rewrite the second term in \eqref{eq:point_split_stress_tensors}, using the distributional identity\footnote{Equation \eqref{eq:point_split_sourceful_trace} can be proved noting that maximal symmetry gives
$\Lambda^\lambda{}_{\lambda'}\nabla_y^{\lambda'}\mathcal G
=-\nabla_x^\lambda\mathcal G$.  Hence
\begin{align}
    -\nabla_x^2\mathcal G=\nabla_\lambda^{(x)}
    \left(\Lambda^\lambda{}_{\lambda'}\nabla_y^{\lambda'}\mathcal G\right)
    &=
    \left(\nabla_\lambda^{(x)}\Lambda^\lambda{}_{\lambda'}\right)
    \nabla_y^{\lambda'}\mathcal G
    +\Lambda^\lambda{}_{\lambda'}
    \nabla_\lambda^{(x)}\nabla_y^{\lambda'}\mathcal G
    \;.
\end{align}
Together with \eqref{eq:scalarGreenEOM}, this proves
\eqref{eq:point_split_sourceful_trace}.}
\begin{align}\label{eq:point_split_sourceful_trace}
	\left(\Lambda^\lambda{}_{\lambda'}(x,y)
	\nabla_\lambda^{(x)}\nabla_y^{\lambda'} 
	+m^2 \right) G(x,y)
	=
	\delta_g^{(D)}(x,y)
	-\left(\nabla_\lambda^{(x)}\Lambda^\lambda{}_{\lambda'}(x,y)\right)
	\nabla_y^{\lambda'} G(x,y)
	\;.
\end{align}
 In $\text{Re}\, D<0$, both terms on the right hand side have a vanishing coincidence limit. Therefore,
  \begin{align}\label{eq:stresstensorlimit}
     \Braket{T_{\mu\nu}^\phi(x)}_{0,\rm DR}
	= \lim_{y\to x} S_{\mu\nu}(x,y)\Big|_\dr=-\frac{m^2\ell^{2-D}}{D}{\cal G}_{{\rm DR}}(m) \, g_{\mu\nu}\;.
 \end{align}
We will find it useful to define the shorthand
\eq{\label{eq:Tphidef}
\Braket{T_{\mu\nu}^\phi (x)}_{0,\rm DR}\coloneqq T_\phi\,g_{\mu\nu}(x) ~, 
}
with
\begin{equation}\label{eq:Tphi-final}
    T_\phi=-\frac{m^2\ell^{2-D}}{D}\frac{\Gamma\left(1-\frac{D}{2}\right)}{(4\pi)^{D/2}}\frac{\Gamma(\Delta)\Gamma(\bar\Delta)}{\Gamma\left(\frac{D}{2}-\Delta\right)\Gamma\left(\frac{D}{2}-\bar\Delta\right)}~.
\end{equation}

\paragraph{The ghost stress tensor:} The next quantity that we will need in computing loop diagrams is the one-point function of the ghost stress tensor \eqref{eq:ghoststresstensor},
\eq{
    \Braket{T_\text{gh}^{\mu\nu}(x)}_{0,\dr},
}
through point splitting. By maximal symmetry, this quantity is proportional to the background metric, and so we define the coefficient $T_\text{gh}$
\eq{
    \Braket{T_{\text{gh}}^{\mu\nu}(x)}_{0,\dr}=T_{\text{gh}}g^{\mu\nu}(x)~,
}
which is computed through
\begin{equation}
\begin{split}
    T_{\text{gh}}
    =\frac{g^{\mu\nu}(x)}{D}\Braket{T^{\text{gh}}_{\mu\nu}(x)}_{0,\dr}
    &=\frac{2}{D}\lim_{y\rightarrow x}\Braket{b^\mu(y) D^{\text{gh}}_{\mu\nu}c^\nu(x)}_{0,\dr} \\&=2\lim_{y\rightarrow x}\delta_g^{(D)}(y,x)\Big|_{\dr}
    -\frac{D+1}{\ell^D V_D}
    \;,
\end{split}
\end{equation}
where in the last equality, we recall the definition \eqref{eq:greens-ghost} of the ghost propagator. Using \eqref{eq:deltazero}, we then have
\begin{equation}\label{eq:tgh-finite-value}
    T_{\text{gh}}=-\frac{D+1}{\ell^DV_D}\,.
\end{equation}

\paragraph{The graviton stress tensor:} Lastly, we will also need the regularised one-point function of the graviton stress tensor, i.e.,
\eq{
\Braket{T^{\mu\nu}_h(x)}_{0,\dr}~.
}
where $T^{\mu\nu}_h$ is defined in \eqref{eq:graviton-stress-tensor}.
Just as in the previous examples, the one-point function is proportional to the background metric, and so we define 
\eq{
    \Braket{T^{\mu\nu}_h(x)}_{0,\dr}=T_h\,g^{\mu\nu}(x)~.
}
Since $T^{\mu\nu}_h$ is quadratic in the graviton, the value of $T_h$ is found by a coincident limit of the graviton propagator. Specifically, noting that
\begin{align}\label{eq:graviton-tadpole-trace}
g_{\mu\nu}(x)\Braket{T_h^{\mu\nu}(x)}_{0,\dr}
&=\lim_{y\to x}\biggl\langle
\frac{(D-1)(D-4)}{\ell^2}
\bigl[2\Lambda^{\mu\mu'}\Lambda^{\nu\nu'}h_{\mu\nu}(x)h_{\mu'\nu'}(y)-h(x)h(y)\bigr]\nn\\
&\qquad+\frac{6-D}{2}\Bigl\{
\Lambda^{\rho\rho'}\Lambda^{\mu\mu'}\Lambda^{\nu\nu'}\nabla_\rho h_{\mu\nu}(x)
\bigl[\nabla_{\rho'}h_{\mu'\nu'}(y)-2\nabla_{\nu'}h_{\mu'\rho'}(y)\bigr]\nn\\
&\hspace{23mm}+\Lambda^{\rho\rho'}\bigl[2\nabla^\mu h_{\mu\rho}(x)-\nabla_\rho h(x)\bigr]\nabla_{\rho'}h(y)
\Bigr\}\biggr\rangle_{0,\dr}\;,
\end{align}
we can express the coefficient $T_h$ in terms of the functions appearing in the graviton propagator \eqref{eq:graviton_split} and their derivatives. Carefully taking derivatives and contracting indices, we find that the correct combinations of functions before regulating are\footnote{We also used OpenAI Codex (GPT-6.2 Astra) to evaluate the graviton stress tensor from a spherical harmonic mode sum, finding agreement with the position-space result.}
\begin{equation}\label{eq:th-finite-value}
\begin{split}
    T_h={}-\frac{(D-1)(D-2)}{2\ell^2}\Bigl[&(D-2)\mathsf g_1-\frac D2\mathsf g_1'+\frac{D-2}{2}\mathsf g_2'-\frac{D+2}{4}\mathsf g_2''-(D-2)\mathsf g_3'\\
    &\hspace{1.5cm}-2(D-3)\mathsf g_4+2(D-4)\mathsf g_5+\frac{D-6}{4}\left(\mathsf g_4'-2\mathsf g_5'\right)\Bigr]_{z=1,\dr}\;.
\end{split}
\end{equation}
In order to assign a finite value to the graviton stress tensor, we must assign a finite value to the functions $\mathcal{H}_0$, $\mathcal{G}_{\mathfrak{m}}$, and their derivatives appearing in equation \eqref{eq:gexplicit}. Specifically, the quantities which appear are
\begin{equation}
\mathcal{H}_0(1)\Big|_\dr,\,\mathcal{H}_0'(1)\Big|_\dr,\,\mathcal{H}_0''(1)\Big|_\dr,\,\mathcal{H}_0'''(1)\Big|_\dr,\,\mathcal{H}^{(4)}_0(1)\Big|_\dr,\,\mathcal{G}_{\mathfrak{m}}'(1)\Big|_\dr,\,\mathcal{G}^{''}_{\mathfrak{m}}(1)\Big|_\dr\,.
\end{equation}
These can be found systematically by starting with the dimensionally regularised values $\mathcal{G}_{\mathfrak{m}}(1)|_{\rm{DR}}=\mathcal{G}_{\rm{DR}}(\mathfrak{m})$ and
\begin{equation}
\begin{split}
\mathcal{H}_0(1)\Big|_{\text{DR}}&=\frac{\Gamma(D)}{(4\pi)^{D/2}\Gamma(\frac{D}{2}+1)}\left(\frac{D}{4(D-2)}-\frac{\pi D(D-4)}{16(D-1)(D-3)}\cot\left(\frac{\pi D}{2}\right)\right)\,,\\
\end{split}
\end{equation}
with the higher derivatives derived successively using the defining differential equations \eqref{eq:fund-ode-graviton}. Despite the complexity of the intermediate steps, in the end we find the simple expression
\begin{equation}\label{eq:Th-final}
T_h=\frac{1}{2\ell^{D}}\left(\frac{4D(D-1)(D-2)\mathcal{G}_{\text{DR}}(\mathfrak{m})}{D(D-3)+4}-\frac{2D^3-5D^2-4D+9}{(D-1)V_D}\right)\,.
\end{equation}
As discussed after \eqref{eq:fund-ode-graviton}, $\mathcal{G}_\mathfrak{m}(z)$ is a massive contribution to the graviton propagator arising from our choice of gauge fixing parameters; that is, it is pure gauge. For this reason, terms controlled by $\mathcal{G}_{\text{DR}}(\mathfrak{m})$ are expected to drop out in our final expressions. Thus, we will not replace its numerical value, which will make explicit that the dependence on $\mathcal{G}_{\text{DR}}(\mathfrak{m})$ cancels at the end.

\section{Quantum matter meets quantum gravity: two-loop analysis}\label{sec:2-loop}

We are now in a position to calculate the two-loop correction to the gravitational binding energy $\Delta F$ defined in equation \eqref{eq:gravitational-binding-energy}. As discussed in Sec.\,\ref{sec:organizing-pert-theory}, the two-loop contribution is calculated by computing the free-field correlators of the interaction terms in the action; see \eqref{eq:deltaf-two-loop}. At order $O(\kappa^2)$, there are four such correlators:
\begin{equation}
\Braket{S^{(1)}_{\text{KG}}S^{(1)}_{\text{KG}}}_0\,,\quad\Braket{S^{(2)}_{\text{KG}}}_0\,,\quad\Braket{S^{(1)}_{\text{KG}}S^{(1)}_{\text{grav}}}_0\,,\quad\Braket{S^{(1)}_{\text{KG}}S^{(1)}_{\text{gh}}}_0\,.
\end{equation}
Since the free path integral is Gaussian, these correlators can be computed using Wick contractions, represented by the following Feynman diagrams:
\begin{equation}\label{eq:2loopdiags}
\begin{gathered}
\frac{1}{2}\Braket{S^{(1)}_{\text{KG}}S^{(1)}_{\text{KG}}}_{0}=\bigtheta\quad+\quad\bigdumbscalar\,,\quad\quad-\Braket{S^{(2)}_{\text{KG}}}_0=\bigfigeight\,,\\
\Braket{S^{(1)}_{\text{KG}}S^{(1)}_{\text{grav}}}_0=\bigdumbgrav\,,\quad\quad\Braket{S^{(1)}_{\text{KG}}S^{(1)}_{\text{gh}}}_0=\bigdumbghost\,.
\end{gathered}
\end{equation}
We will refer to these diagrams based on their topologies: there are three \textit{dumbbell} diagrams ($\smalldumbscalar$, $\smalldumbgrav$, and $\smalldumbghost$), one \textit{figure eight} diagram ($\smallfigeight$), and one \textit{theta} diagram ($\smalltheta$).  The remainder of this paper will be dedicated to computing the values of these diagrams explicitly in position space using the dimensional regularisation scheme established in the previous section. When writing $\Delta F$ or drawing a specific diagram, we will leave the ``$\dr$'' subscript implicit, while explicitly denoting which expectation values are regulated.

One additional rule of dimensional regularisation that we will utilise concerns regulating sub-diagrams within a Feynman diagram. We regulate \emph{each sub-diagram separately} and the full diagram is regulated by taking their product. It is important to state this up front as it might be the case that different sub-diagrams have non-overlapping regions in the complex $D$ plane in which they converge.  We will see an explicit example below. This does not immediately invalidate our results; instead we regard this rule as a non-trivial input defining our dimensional regularisation scheme. As we explain in App.\,\ref{App:flat_space}, this is special neither to the spherical background nor to graviton diagrams: the problem of incompatible convergent $D$ regions appears for flat space diagrams and even in a simple theory of scalars interacting with derivative couplings. Moreover, this ``input'' rule is implicit in performing loop integrals in momentum space using standard dimensional regularisation rules.

\subsection{The three dumbbell diagrams}

\paragraph{The scalar-scalar dumbbell:} The cubic graviton-scalar vertex, given in equation \eqref{eq:kg-interactions}, is a linear coupling of the graviton to the scalar stress tensor. The scalar-scalar dumbbell diagram comes from the Wick contraction
\begin{equation}
\frac{1}{8}\int_{x,y}\Braket{T_{\mu\nu}^\phi(x)}_{0,\dr}\Braket{h^{\mu\nu}(x)h^{\rho'\sigma'}(y)}_{0,\dr}\Braket{T_{\rho'\sigma'}^\phi(y)}_{0,\dr}\,,
\end{equation}
and as such is a response to the one-point function of the scalar stress tensor on the background. As explained in Sec.\,\ref{sec:dim-reg}, after dimensional regularisation, the one-point function of the stress tensor takes the form %
$T_{\phi}\, g_{\mu\nu}$ where the precise value of $T_{\phi}$ is computed in %
equation \eqref{eq:Tphidef}. As such, we can simplify the scalar-scalar dumbbell to a single integral of the trace of the graviton propagator:
\begin{equation}\label{eq:DBintegral}
\frac{1}{8}T_{\phi}^2\int_{x,y}g_{\mu\nu}(x)G^{\mu\nu\rho'\sigma'}(x,y)g_{\rho'\sigma'}(y)\Big|_\dr=\frac{\pi^{\frac{D+1}{2}}\ell^D}{4\Gamma(\frac{D+1}{2})}T_{\phi}^2\int_{x}g_{\mu\nu}(x)G^{\mu\nu\rho'\sigma'}(x,0)g_{\rho'\sigma'}(0)\Big|_\dr\,.
\end{equation}
Using the explicit basis in equation \eqref{eq:graviton_split}, as well as the integration identities spelled out in App.\,\ref{app:conventions}, we are left with the expression
\begin{equation}
\frac{(4\pi\ell^2)^D}{8\Gamma(D)}T_{\phi}^2\int_{0}^{1}\mathrm{d}z\,(z(1-z))^{\frac{D-2}{2}}\left((D-4z(1-z))\mathsf{g}_4(z)+D^2\mathsf{g}_5(z)\right)\Big|_\dr\,.
\end{equation}
The integral over $z$ can be evaluated explicitly for $\text{Re}\, D>2$ and we are left with the expression 
\begin{equation}\label{eq:scalarDBresult}
\bigdumbscalar=
\frac{D\,\ell^{D+2}V_D\,T_\phi^2}{8(D-1)(D-2)}\;.
\end{equation}
This diagram is gauge-invariant on its own before summing the other diagrams, and in fact corresponds to a natural gauge-invariant quantity, as we spell out in Sec.\,\ref{sec:spool-and-renormalisation}. As we will see, the remaining diagrams, on the other hand, retain dependence on the gauge-fixing parameters and it is only their sum that is gauge-invariant.

\paragraph{The scalar-ghost dumbbell:} Since the cubic ghost-graviton interaction vertex is also given by the coupling of the graviton to the ghost stress tensor, this diagram is computed completely analogously to the scalar-scalar dumbbell. It is given by the Wick contraction
\begin{equation}
\frac{1}{4}\int_{x,y}\Braket{T_{\mu\nu}^\phi(x)}_{0,\dr}\Braket{h^{\mu\nu}(x)h^{\rho'\sigma'}(y)}_{0,\dr}\Braket{T^{\text{gh}}_{\rho'\sigma'}(y)}_{0,\dr}\,.
\end{equation}
Utilising the regulated values of the scalar and ghost stress tensors, in \eqref{eq:Tphidef} and \eqref{eq:tgh-finite-value}, respectively, we have a similar expression to that in \eqref{eq:DBintegral}. Following analogous steps, we find
\begin{equation}\label{eq:ghostDBresult}
\bigdumbghost=\frac{D\,\ell^{D+2}V_D\,T_{\phi}T_{\text{gh}}}{4(D-1)(D-2)}\,.
\end{equation}

\paragraph{The scalar-graviton dumbbell:} In this case the relevant Wick contraction is
\begin{align}\label{eq:scalar-graviton-dumbbell-wick}
&\frac{1}{4}\int_{x,y}\Braket{T_{\mu\nu}^\phi(x)}_{0,\dr}\Braket{h^{\mu\nu}(x)h^{\rho'\sigma'}(y)}_{0,\dr}\Braket{T^h_{\rho'\sigma'}(y)}_{0,\dr}\;,
\end{align}
where the graviton stress tensor $T_{h,\mu\nu}$ is defined in equation \eqref{eq:graviton-stress-tensor} and %
its one-point function takes the finite value \eqref{eq:th-finite-value} in dimensional regularisation. This yields
\begin{equation}\label{eq:gravitonDBresult}
\bigdumbgrav=\frac{D\,\ell^{D+2}V_D\,T_{\phi}T_{h}}{4(D-1)(D-2)}~.
\end{equation}

Finally, adding the contributions from all three dumbbell diagrams, given by  \eqref{eq:scalarDBresult}, \eqref{eq:ghostDBresult}, and \eqref{eq:gravitonDBresult}, we have
\begin{equation}\label{eq:dumbbell-sum}
\begin{split}
\bigdumbscalar&+\bigdumbghost+\bigdumbgrav\\
&=\frac{D\,\ell^{D+2}V_D\,T_\phi\left(T_{\phi}+2T_{\text{gh}}+2T_h\right)}{8(D-1)(D-2)}\\
&=\frac{m^2\ell^{4-D}\mathcal G_\dr(m)}{8(D-1)}\Biggl[2D+3+\frac{D+1}{(D-1)(D-2)}\\
&\hspace{3.5cm}-\frac{4D(D-1)V_D\mathcal G_{\dr}(\mathfrak m)}{D(D-3)+4}+\frac{m^2\ell^2V_D\mathcal G_\dr(m)}{D(D-2)}\Biggr]\;.
\end{split}
\end{equation}
where we have substituted \eqref{eq:Tphi-final}, \eqref{eq:tgh-finite-value} and \eqref{eq:Th-final}. One can also use \eqref{eq:mcGdr} to evaluate  $\mathcal G_{\dr}(m)$ and $\mathcal G_{\dr}(\mathfrak m)$, but we have left it implicit for simplicity---and to track the gauge dependence at intermediate steps, encoded in $\mathcal G_{\dr}(\mathfrak m)$. 

\subsection{The figure-eight diagram}

The figure-eight diagram is found by evaluating the expectation value of the interaction vertex \eqref{eq:kg-interactions}. Since this involves coincident limits of propagators, we again must be careful. Proceeding formally for the moment, we can express the figure-eight as a sum of one-point functions
\begin{equation}
\begin{split}
\frac{1}{16}\int_{x}\Braket{2h_{\mu\nu}h^{\mu\nu}-h^2}_{0,\dr}\Braket{g^{\rho\sigma}\partial_{\rho}\phi\partial_{\sigma}\phi+m^2\phi^2}_{0,\dr}\\
+\frac{1}{4}\int_{x}\braket{hh^{\mu\nu}-2h\indices{^\mu_\rho}h^{\rho\nu}}_{0,\dr}\braket{\partial_{\mu}\phi\partial_{\nu}\phi}_{0,\dr}&\,.
\end{split}
\end{equation}
By homogeneity of the sphere, the integrand is constant, and so the integral over $x$ simply leaves us with a factor of the volume of the sphere. In order to evaluate the integrand, we note that the expectation value of $\partial_{\mu}\phi\partial_{\nu}\phi$ is proportional to the metric tensor by maximal symmetry, given by \eqref{eq:scalar_mixed_derivative_ordinary_limit}, which is the same as the scalar stress tensor \eqref{eq:Tphi-final}. 
In terms of this coefficient, the figure-eight diagram reduces to
\begin{equation}
\frac{\ell^D V_DT_{\phi}}{4}\braket{h^2-2h_{\mu\nu}h^{\mu\nu}}_{0,\dr}\,.
\end{equation}
The graviton contraction is obtained from the coincident limit of the graviton propagator:
\begin{equation}\label{eq:figure8limit}
\braket{h^2-2h_{\mu\nu}h^{\mu\nu}}_{0,\dr}=\lim_{x\to y}\left(g^{\mu\nu}g^{\rho'\sigma'}-2g^{\mu\rho'}g^{\nu\sigma'}\right)G_{\mu\nu\rho'\sigma'}(x,y)\Big|_\dr\,.
\end{equation}
Expressing this in the basis \eqref{eq:graviton_split}, we arrive at the expression
\begin{align}\label{eq:figure8result}
\bigfigeight={}&\frac{D\ell^D V_D T_{\phi}}{4}\Bigl[(D-2)\mathsf g_5-D\mathsf g_4+(D-2)\mathsf g_1-\frac D2\mathsf g_1'\nn\\
&\hspace{29mm}+\frac{D-2}{2}\mathsf g_2'-\frac{D+2}{4}\mathsf g_2''-(D-2)\mathsf g_3'\Bigr]_{z=1,\dr}\nn\\
={}&\frac{m^2\ell^{4-D}\mathcal G_\dr(m)}{8(D-1)}\Biggl[\frac{8D(D-1)V_D\mathcal G_{\dr}(\mathfrak m)}{D(D-3)+4}-3D-5-\frac{2(D+1)}{(D-1)(D-2)}\Biggr]\;.
\end{align}
As in \eqref{eq:dumbbell-sum}, we are not evaluating $\mathcal G_\dr(m)$ and  $\mathcal G_\dr(\mathfrak{m})$ for compactness, and to emphasise that in our renormalisation scheme, this diagram is gauge dependent. 

\subsection{The theta diagram}

The theta diagram corresponds to the Wick contraction
\begin{align}\label{eq:theta_integral}
    \bigtheta=\frac18\int_{x,y}G_{\mu\nu\rho'\sigma'}(x,y)\Braket{T^{\mu\nu}_\phi(x)T^{\rho'\sigma'}_\phi(y)}_{0,\text{conn}}\Big|_\dr\;.
\end{align}
Here ``$\text{conn}$'' retains only scalar contractions joining $x$ and $y$. Evaluating this diagram is significantly more complicated than evaluating the dumbbells and figure-eight diagrams. The strategy we adopted was to split the graviton propagator into two pieces: \emph{gradient contributions}, which are terms in $G_{\mu\nu\rho'\sigma'}$ that contain a covariant derivative, and \emph{non-gradient contributions}, which are the terms containing no derivatives in \eqref{eq:graviton_split}. Gradient contributions can be integrated by parts and more easily evaluated due to the Ward identities of the stress tensor; this is the advantage of the basis \eqref{eq:graviton_split}, relative to an algebraic basis for the bi-tensors.  The remaining non-gradient terms have to be dealt with by ``brute force,'' but fortunately the integrals are still manageable.  

\paragraph{Gradient contributions.}
The first three terms in \eqref{eq:graviton_split}, controlled by the functions $\mathsf g_1$, $\mathsf g_2$, and $\mathsf g_3$, are of the form of a gradient at each vertex. We 
denote the sum of these terms $G^{\mathsf g_1+\mathsf g_2+\mathsf g_3}_{\mu\nu\rho'\sigma'}$. Focusing on a gradient acting at $x$, the contribution in  $G^{\mathsf g_1+\mathsf g_2+\mathsf g_3}_{\mu\nu\rho'\sigma'}$ is going to be of the form
\begin{align}\label{eq:theta_gradient_form}
    \nabla_\mu X_{\nu\rho'\sigma'}(x,y)\;,\qquad X_{\nu\rho'\sigma'}=X_{\nu\sigma'\rho'}\;.
\end{align}
In \eqref{eq:theta_integral}, a term like this can be integrated by parts, leading to 
\begin{align}\label{eq:theta_gradient_form-1}
    &\int_{x,y}\nabla_\mu X_{\nu\rho'\sigma'}(x,y)\Braket{T^{\mu\nu}_\phi(x)T^{\rho'\sigma'}_\phi(y)}_{0,\text{conn}}\Big|_\dr\nn\\
    &\qquad=-\int_{x,y} X_{\nu\rho'\sigma'}(x,y)\nabla_\mu\Braket{T^{\mu\nu}_\phi(x)T^{\rho'\sigma'}_\phi(y)}_{0,\text{conn}}\Big|_\dr\;.
\end{align}
This expression can be simplified by using a Ward identity. In particular, we have
\begin{equation}
\begin{aligned}
    \nabla_\mu \langle T^{\mu\nu}(x) \mathcal{O}^{\rho'\sigma'}(y)\rangle_0 = \Lambda^{\rho'}_{\rho}\Lambda^{\sigma'}_{\sigma} \Bigl[ &-\delta^{(D)}_g \langle \nabla^\nu \mathcal{O}^{\rho\sigma}(x)\rangle_0 -2 \nabla_{\lambda}\left( \delta^{(D)}  \langle  g^{\nu(\rho} \mathcal{O}^{\sigma)\lambda}(x) \rangle_0 \right)\Bigr]  \\
    & -2 \nabla_\mu \left( \frac{1}{\sqrt{g(x)}} \left\langle \frac{\delta \mathcal{O}^{\rho'\sigma'}(y)}{\delta g_{\mu\nu}(x)} \right\rangle_0 \right) ~,
\end{aligned}
\end{equation}
where $\mathcal{O}^{\rho\sigma}(x)$ is an arbitrary operator. If $\mathcal{O}^{\rho\sigma}=T^{\rho\sigma}$, and we use the explicit form of the stress for a scalar field, we have 
\begin{equation}
\begin{aligned}
\nabla_\mu \langle T^{\mu\nu}(x) T^{\rho'\sigma'}(y) \rangle_0
=& \Lambda^\nu_{\ \nu'}\Biggl[
-\delta^D(x,y)\langle \nabla^{\nu'} T^{\rho'\sigma'}(y) \rangle_0
+ g^{\rho'\sigma'} \nabla^{\lambda'}\delta^D(x,y)
\langle \nabla_{\lambda'}\phi(y)\nabla^{\nu'}\phi(y) \rangle_0 \\
&\qquad\qquad
-2\nabla^{(\rho'}\delta^D(x,y)
\langle \nabla^{\sigma')}\phi(y)\nabla^{\nu'}\phi(y) \rangle_0
\Biggr]~.
\end{aligned}
\end{equation}
On a maximally symmetric space $\langle \nabla^{\nu'} T^{\rho'\sigma'}(y) \rangle_0 =0$, and hence \eqref{eq:theta_gradient_form-1} simplifies to
\begin{align}\label{eq:theta_integral_gauge}
    &\int_{x,y}\nabla_\mu X_{\nu\rho'\sigma'}(x,y)\Braket{T^{\mu\nu}_\phi(x)T^{\rho'\sigma'}_\phi(y)}_{0,\text{conn}}\Big|_\dr\nn\\
    &\qquad=-2T_\phi\int_x\lim_{y\rightarrow x}\left[\Lambda^{\nu\sigma'}\left(\nabla^{\rho'}X_{\nu\rho'\sigma'}-\frac12\nabla_{\sigma'}\bigl(g^{\rho'\lambda'}X_{\nu\rho'\lambda'}\bigr)\right)\right]_\dr\;,
\end{align}
where we used \eqref{eq:scalar_mixed_derivative_point_split} and \eqref{eq:Tphidef}. The $y$-derivatives act at fixed $x$ before coincidence. The $y$-gradient terms follow by exchanging $x$ and $y$. We can apply this formula to each term $G^{\mathsf g_1+\mathsf g_2+\mathsf g_3}_{\mu\nu\rho'\sigma'}$; this then gives 
\begin{align}\label{eq:theta_gradient_result}
    &\frac18\int_{x,y}G^{\mathsf g_1+\mathsf g_2+\mathsf g_3}_{\mu\nu\rho'\sigma'}(x,y)\Braket{T^{\mu\nu}_\phi(x)T^{\rho'\sigma'}_\phi(y)}_{0,\text{conn}}\Big|_\dr\nn\\
    &\qquad=-\frac{D\ell^DV_DT_\phi}{8}\Bigl[(D-2)\mathsf g_1-\frac D2\mathsf g_1'+\frac{D-2}{2}\mathsf g_2'-\frac{D+2}{4}\mathsf g_2''-(D-2)\mathsf g_3'\Bigr]_{z=1,\dr}\;.
\end{align}
Here the primes denote $z$-derivatives.

\paragraph{Non-gradient contributions.}
We now turn to the last two terms in \eqref{eq:graviton_split}, which we denote by $G^{\mathsf g_4+\mathsf g_5}_{\mu\nu\rho'\sigma'}$, and the integrand we have to evaluate is
\begin{equation}\label{eq:non-grad-contr}
    G^{\mathsf g_4+\mathsf g_5}_{\mu\nu\rho'\sigma'}(x,y)\Braket{T^{\mu\nu}_\phi(x)T^{\rho'\sigma'}_\phi(y)}_{0,\text{conn}} 
\end{equation}
From the explicit dependence of  $T^{\mu\nu}_\phi$ on the massive propagator of the scalar, we expect that the integrand can be decomposed in terms of 
\begin{equation}
G^2\,,~ G G'\,, ~G'^2 \,, ~  \delta_g^{(D)}\,,~ \left(\delta_g^{(D)}\right)^2 ~,
\end{equation}
and, hence, \eqref{eq:non-grad-contr} is the sum of each of these terms multiplied by non-trivial functions of $z$. (Contact terms appear since we can integrate by parts and use \eqref{eq:scalarGreenEOM}.)
Integrating an expression of this form would be exceptionally challenging, and we will not attempt this. 
Actually, to our surprise, there is a simpler way to package \eqref{eq:non-grad-contr}.

We first of all note that there is sufficient freedom to rewrite \eqref{eq:non-grad-contr} in the form 
\begin{equation}\label{eq:theta_full_identity}
    G^{\mathsf g_4+\mathsf g_5}_{\mu\nu\rho'\sigma'}(x,y)\Braket{T^{\mu\nu}_\phi(x)T^{\rho'\sigma'}_\phi(y)}_{0,\text{conn}}=\mathcal A\, G^2+\nabla^{\mu'}\mathcal B_{\mu'}+\mathcal C\, \delta_g^{(D)}+  \mathcal{C}_1 \left(\delta_g^{(D)}\right)^2  ~,
\end{equation}
with $\mathcal A$, $\mathcal B_\mu$, $\cal C$ and $\mathcal{C}_1$ appropriate functions of $z$. There are ambiguities in writing \eqref{eq:theta_full_identity} since we can use  \eqref{eq:scalarGreenEOM} and integrate by parts. Therefore, the task is to find as simple a form as possible for $\mathcal A$, since we would like to integrate $G^2$ against something simple.  

To find $\mathcal A$, $\mathcal B_\mu$, $\cal C$ and $\mathcal{C}_1$, one starts by writing a general ansatz for $\mathcal B_{\mu'}$. Due to maximal symmetry this takes the form
\begin{equation}
    \mathcal{B}_{\mu'} = \frac{1}{2} \mathcal{B}\sigma_{\mu'} ~, \qquad \mathcal B = \mathcal W\,G^2+\mathcal V\,GG'+\mathcal U\,G'^2~.
\end{equation}
We first consider non-coincident points, which gives us three ODEs for $\mathcal A, \mathcal W, \mathcal V, \mathcal U$ needed to match the left-hand side of \eqref{eq:theta_full_identity}. Although this is underdetermined, we also require that our expressions be written in terms of the simple hypergeometric function $\mathcal{H}_0$. Remarkably, it turns out that a solution exists with\footnote{We used OpenAI Codex (GPT-6.2 Astra) to search for a $\mathcal B$ that gives a constant $\mathcal A$.} 
\begin{equation}\label{eq:theta_A}
    \mathcal A=\frac{m^2[(D-1)^2-4m^2\ell^2]}{2(D-1)V_D\ell^D}~,
\end{equation}
a constant. We have yet to identify a physical mechanism for this simplification. This renders the integral over $\mathcal{A}\, G^2$ achievable with standard methods. The corresponding functions inside the total derivative are
\begin{align}\label{eq:theta_current_coefficients}
    \mathcal W&=m^4\ell^2\Bigl[-\mathsf g_5'-4(2z-1)\mathsf g_4+\frac{1-2(2z-1)^2}{D-2}\mathsf g_4'-\frac{4\ell^{2-D}(2z-1)}{(D-2)V_D}\Bigr]\,,\\
    \mathcal V&=\frac{(D-1)(2z-1)}{2m^2\ell^2} \mathcal W + m^2(D-1)\bigl[\mathsf g_4+(D-1)\mathsf g_5\bigr]+\frac{2m^2\ell^2-(D-1)^2}{2(D-1)V_D\ell^D}\;,\\
    \mathcal U&=-\frac{z(1-z)[(D-1)^2+2m^2\ell^2]}{2m^4\ell^4} \mathcal W + \frac{(D-1)^2(2z-1)}{4\ell^2}\bigl[(D-1)\mathsf g_5-\mathsf g_4\bigr]\nn\\*
    &\quad-\frac{(D-1)(2D-3)}{8\ell^2}\Bigl[\mathsf g_5'+\frac{(2z-1)^2}{D-2}\mathsf g_4'+\frac{2D\ell^{2-D}(2z-1)}{(D-1)(D-2)V_D}\Bigr]\;.
\end{align}

Next, we need to fix the contact term $\mathcal C$. This arises from integration-by-parts terms containing terms proportional to $G'$ from the scalar and $\mathcal{G}_0'$ from the graviton (see \cite{Bourne:TBC2} for a more rigorous discussion of the distributional nature of these functions). Overall we find that 
\begin{equation}
    \mathcal{C} = \mathcal{C}_0 + \frac{\partial \mathcal{B}}{\partial G'} + \frac{\partial \mathcal{B}}{\partial \mathcal{G}_0'} \ell^{D-2}~,
\end{equation}
where
\begin{align}\label{eq:theta_delta_coefficients1}
    \mathcal{C}_0 =& -\bigl[(D-4z(1-z))\mathsf g_4+(D-2)^2\mathsf g_5\bigr]\Bigl[m^2G+\frac{(D-1)(2z-1)}{2\ell^2}\,G'\Bigr]\nonumber\\
    &\quad+\frac{(D-1)(2z-1)}{\ell^2}\,\mathsf g_4\,G'\;, \\
    \frac{\partial \mathcal{B}}{\partial G'} =& \mathcal{V} G + 2 \mathcal{U} G'~,
\end{align}
and decomposing $\mathsf g_i$ in terms of $\mathcal{G}_0$ gives
\begin{align}\label{eq:theta_delta_coefficients2}
    \frac{\partial \mathcal{B}}{\partial \mathcal{G}_0'} =& \frac{4\ell^{4-D}z(1-z)}{D-2} \left[ m^4G^2+\frac{m^2(D-1)(2z-1)}{2\ell^2}\,GG'-\frac{z(1-z)[(D-1)^2+2m^2\ell^2]}{2\ell^4}\,(G')^2 \right]~.
\end{align}
This is most easily seen as a consequence of the fact that $\mathcal{G}_0$ enters $\mathcal{V},\mathcal{U}$ only through $\mathcal{W}$. 

We can now use the decomposition \eqref{eq:theta_full_identity} to evaluate the remainder of the theta diagram in dimensional regularisation. Note that this decomposition is a substantial reduction in that there is no need to compute a difficult integral of a product of three propagators, as one is faced with in a pure scalar theory; see, for example,  \cite{Cacciatori:2024zrv,Lochab:2026zpv,Bassett:2026gym}.
The integral of the first term in \eqref{eq:theta_full_identity} converges for $\operatorname{Re}D<4$ and evaluates to
\begin{align}\label{eq:theta_scalar_bubble}
    \int_{x,y}G(x,y)^2\Big|_\dr&=-\ell^2V_D\partial_{m^2}{\cal G}_\dr(m)\nn\\
    &=\frac{\ell^4V_D{\cal G}_\dr(m)}{\Delta-\bar\Delta}\Bigl[\psi(\Delta)-\psi(\bar\Delta)+\psi\left(\frac D2-\Delta\right)-\psi\left(\frac D2-\bar\Delta\right)\Bigr]\;,
\end{align}
while the second term integrates to 0 in dimensional regularisation by the divergence theorem, %
\begin{align}
    \int_{x,y} \nabla_y^{\mu'}\mathcal B_{\mu'}|_\dr =0 \;.
\end{align}
This is an analytic continuation from the region $D<0$ where $\mathcal{B}_{\mu'}$ is a regular function on the sphere. %

The delta function in the third term localises the integrals, and we make sense of the coincident limit in dimensional regularisation, so that
\begin{align}\label{eq:theta_contact_integral}
    \int_{x,y}\delta_g^{(D)}\mathcal C\Big|_\dr=\frac{\ell^{2-D}{\cal G}_\dr(m)}{2(D-1)}\Biggl\{-(D-1)^2+m^2\ell^2\left[4\pi(D-1)\cot\left(\frac{\pi D}{2}\right)+18-D+\frac{12}{D-2}\right]\Biggr\}\;.
\end{align}
Finally we note that the square of the delta function in the last term gives a factor of $\delta_g^{(D)}(x,x)$ which vanishes under dimensional regularisation according to \eqref{eq:deltazero}.
Combining \eqref{eq:theta_gradient_result}, \eqref{eq:theta_contact_integral} and substituting \eqref{eq:gexplicit}, we obtain the final expression for the theta diagram in terms of $\nu$ (see \eqref{eq:Delta_bDelta_nu_def}):
\begin{align}\label{eq:theta_result}
\bigtheta={}&\frac{m^2\ell^{4-D}\mathcal G_\dr(m)}{16(D-1)}
\Biggl\{D+5+\frac{2(D+1)}{(D-1)(D-2)}
-\frac{8D(D-1)V_D\mathcal G_\dr(\mathfrak m)}{D(D-3)+4}\nn\\
&\hspace{3cm}+2\nu\Biggl[
\psi\!\left(\frac{D+1}{2}+\nu\right)
-\psi\!\left(\frac{D+1}{2}-\nu\right)
-\pi\tan(\pi\nu)
\Biggr]\Biggr\}\;.
\end{align}

\subsection{Summing all diagrams}

Putting \eqref{eq:scalarDBresult}, \eqref{eq:ghostDBresult}, \eqref{eq:gravitonDBresult}, \eqref{eq:figure8result}, \eqref{eq:theta_gradient_result}, \eqref{eq:theta_contact_integral} and substituting \eqref{eq:scalarproplimit}, \eqref{eq:stresstensorlimit}, and \eqref{eq:gexplicit}, we obtain the full two-loop free energy
\begin{equation}\label{eq:2loopanswer}
\begin{split}
    \Delta F={}&2\ell^{2-D}\cos(\pi\nu)\frac{\Gamma\left(1-\frac D2\right)\Gamma\left(\frac{D+1}{2}+\nu\right)\Gamma\left(\frac{D+1}{2}-\nu\right)}{(D-1)(4\pi)^{\frac D2}}\Biggl\{D-1\\
    &\hspace{1.7cm}-2\nu\Biggl(\psi\left(\frac{D+1}{2}+\nu\right)-\psi\left(\frac{D+1}{2}-\nu\right)-\pi\tan(\pi\nu)\Biggr)\\
    &\hspace{2cm}-\frac{2^{2-D}\Gamma\left(1-\frac D2\right)\Gamma\left(\frac{D+1}{2}+\nu\right)\Gamma\left(\frac{D+1}{2}-\nu\right)}{\sqrt{\pi}\,D(D-2)\Gamma\left(\frac{D+1}{2}\right)}\cos(\pi\nu)\Biggr\}G_N+\mathcal O(G_N^2)\;.
\end{split}
\end{equation}
Observe that the gauge-dependent $\mathcal G_\dr(\mathfrak{m})$ contributions in the graviton propagator \eqref{eq:gexplicit} dropped out between the graviton dumbbell, the figure eight, and the theta diagram, as expected.

In even dimensions, the regularised two-loop free energy \eqref{eq:2loopanswer} is divergent. Specifically, letting $D=d-2\epsilon$ for $d\geq4$ and even, the expansion of $\Delta F$ has a pole of order two as $\epsilon\to 0$, while for $D=2$ this is worsened to a third-order pole. For $D\geq 4$, these divergences can be completely attributed to the factors of $\Gamma(1-D/2)$ appearing in \eqref{eq:2loopanswer}, which all have their origin in the regularised coincident scalar propagator $\mathcal{G}_{\rm{DR}}(m)$. This factor appears once in all but the scalar dumbbell, in which it appears twice, so that the quadratic divergence can be entirely attributed to it.

We can study in more detail the divergences in $\Delta F$ by considering an $\epsilon$ expansion. As is standard in dimensional regularisation, we can define in an expansion around $D=d-2\epsilon$ a coupling $G_d$ of mass dimension $[G_d]=2-d$, which we can relate to $G_N$ by the introduction of a mass scale $\mu$:
\begin{align}
    G_{N}=G_d \,\mu^{2\epsilon} \;, \qquad  
\end{align}
For example, expanding around $d=4$, we find
\begin{equation}
\begin{split}
    \Delta F\big|_{D=4}
    &= -\frac{G_4}{48\pi\ell^2}\Biggl\{
        \frac{(\nu^2-\tfrac14)^2(\nu^2-\tfrac94)^2}{12\epsilon^2}
        -\frac{1}{\epsilon}\biggl[
        \Bigl(\nu^2+\tfrac34\Bigr)
        \Bigl[\Bigl(\nu^2+\tfrac{11}{4}\Bigr)^2-13\Bigr]\\
    &\qquad\qquad\qquad 
        +\frac{(\nu^2-\tfrac14)^2(\nu^2-\tfrac94)^2}{12}
        \Bigl(2\psi\Bigl(\tfrac52+\nu\Bigr)
             +2\psi\Bigl(\tfrac52-\nu\Bigr)\\
    &\hspace{42mm}
        -3\psi(1)-\log(4\pi\mu^2\ell^2)-\frac{41}{6}\Bigr)
        \biggr]
         +\mathcal O(\epsilon^0)\Biggr\}
        +\mathcal O\left(G_4^2\right)\;.
\end{split}
\end{equation}
where $\nu=\sqrt{9/4-m^2\ell^2}$. In order to extract physically meaningful observables, these divergences must be dealt with in renormalisation, which we will briefly touch on in Sec.\,\ref{sec:discussion}.

Interestingly, there are certain values of the mass for which the leading divergence vanishes. Specifically, this occurs when $\cos(\pi\nu)=0$, cancelling the poles in the factors of $\Gamma(1-D/2)$, while reintroducing a new pole coming from the term $\tan(\pi\nu)$. The masses for which this happens take the form\footnote{The coefficient of the double pole also tends to zero as $m\to0$. The exactly massless scalar has a constant zero mode on the sphere and requires a separate treatment \cite{Folacci:1992xc}.}
\begin{equation}
m^2\ell^2=n(d-1-n)\,,\quad n=1,\ldots,\frac{d-2}{2}\,.
\end{equation}
For these particular masses, the leading-order divergence has the particularly simple form
\begin{equation}
\begin{split}
\Delta F=G_d\left(\frac{(-1)^n\ell^{2-d}n!(d-n-1)!(d-2n-1)}{2(4\pi)^{d/2-1}(\frac{d-2}{2})!(d-1)\epsilon}+\mathcal{O}(\epsilon^0)\right)+\mathcal{O}(G_d^2)\,.
\end{split}
\end{equation}
Whether these special masses have any physical significance is unclear.

\begin{figure}[t!]
    \centering
    \includegraphics[width=0.45\linewidth]{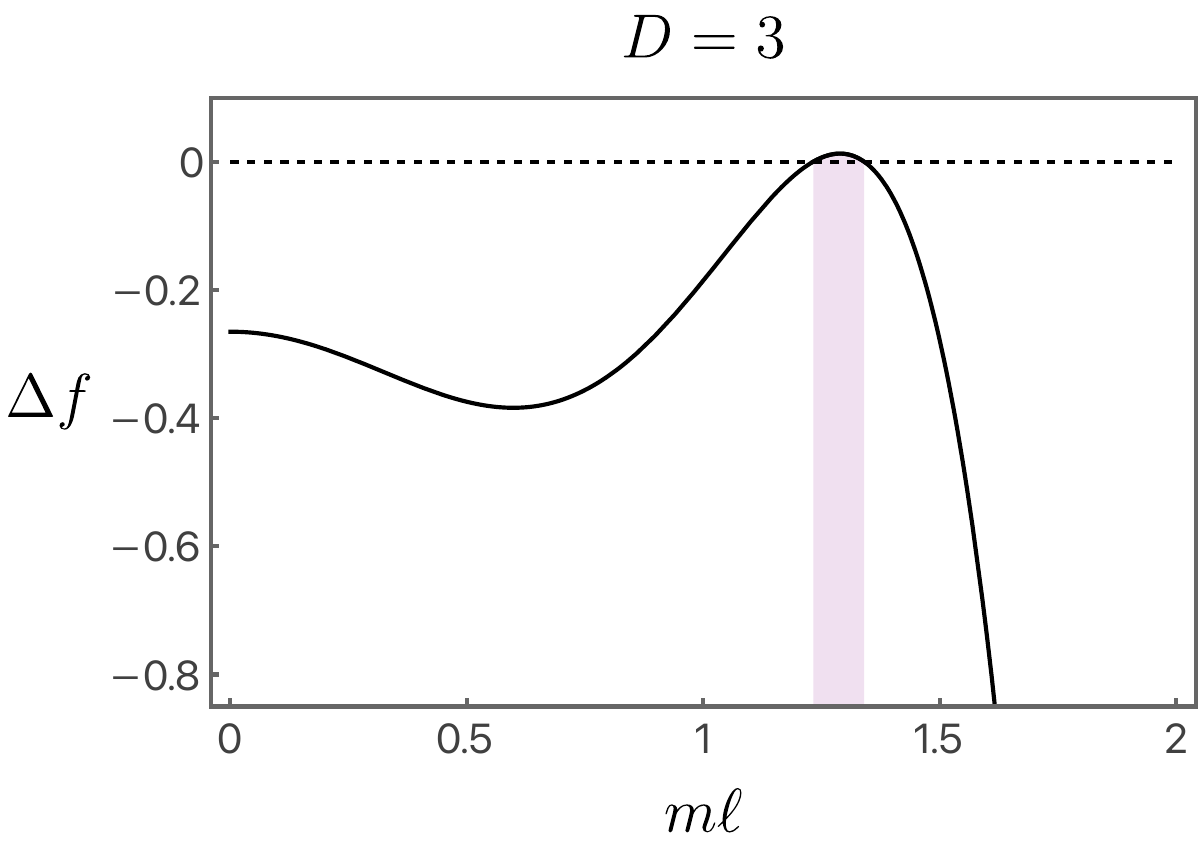}\hspace{0.05\linewidth}
    \includegraphics[width=0.45\linewidth]{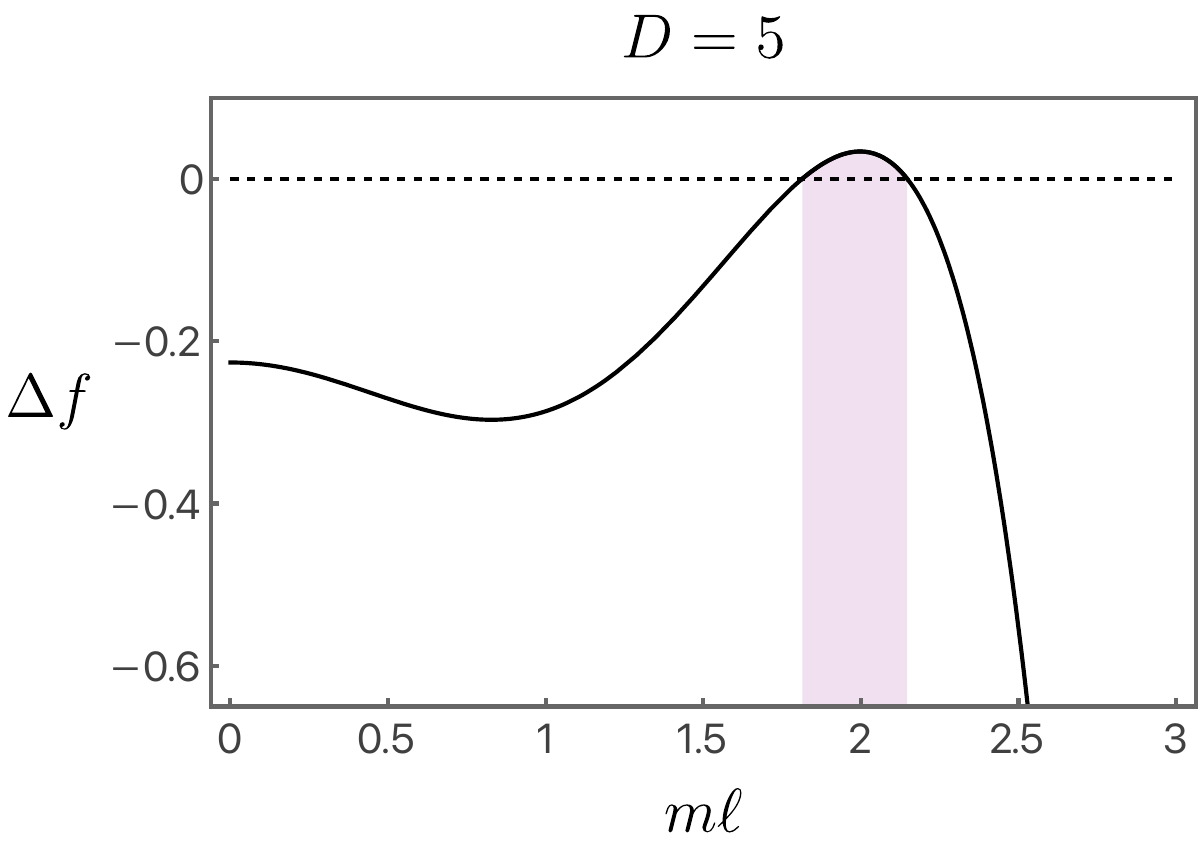}
    \includegraphics[width=0.45\linewidth]{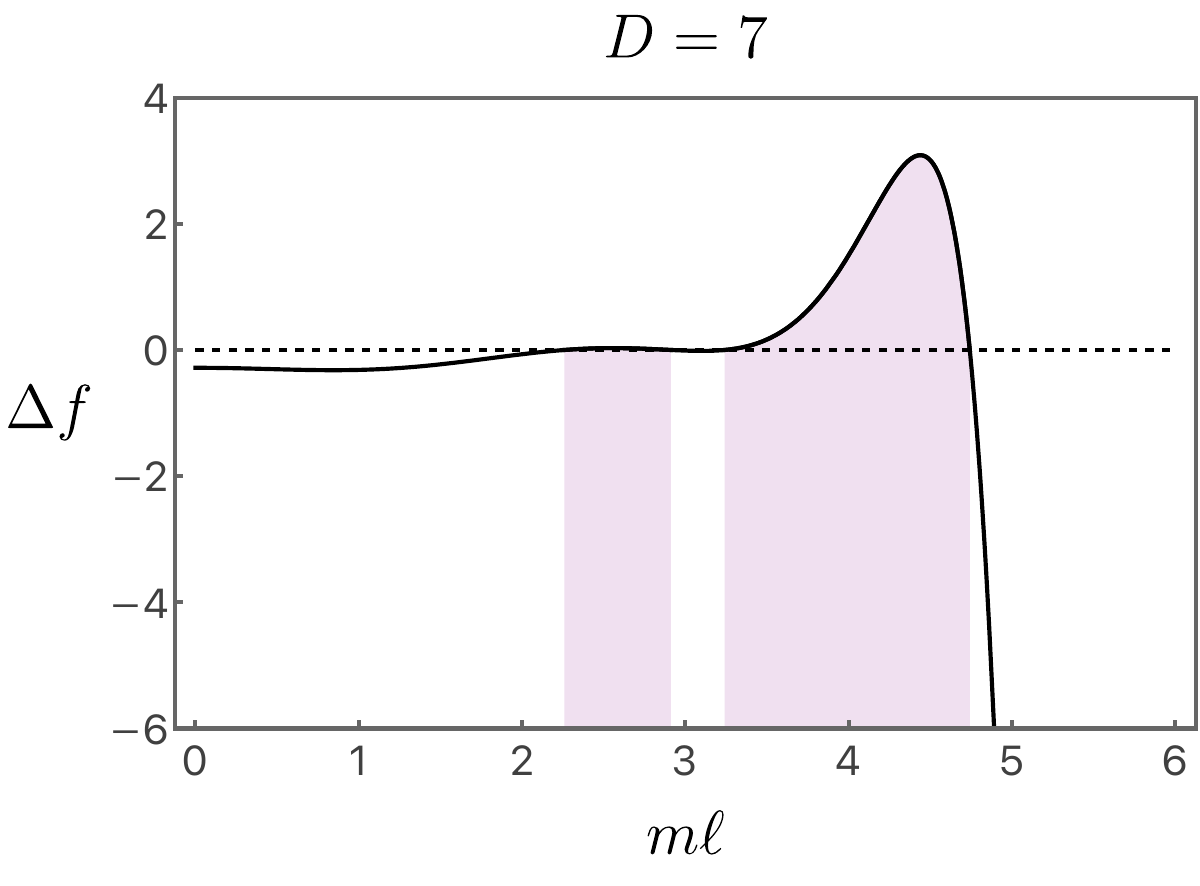}\hspace{0.05\linewidth}
    \includegraphics[width=0.45\linewidth]{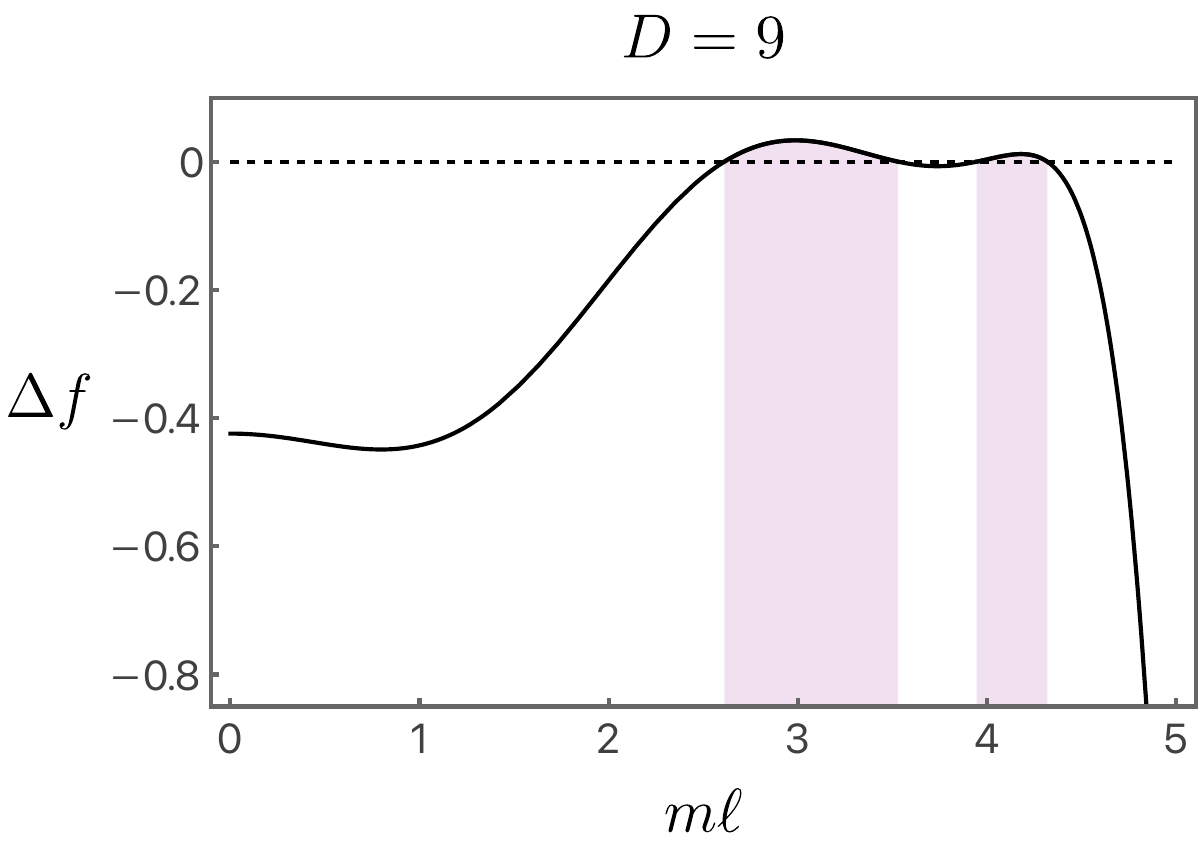}
    \caption{The dimensionless free energy $\Delta f$ plotted against the dimensionless mass $m\ell$ for $D=3$, $5$, $7$, and $9$. The regions of $m\ell$ for which $\Delta f>0$ are shaded.}
    \label{fig:deltaf-plots}
\end{figure}

For odd $D\geq 3$, the regularised two-loop free energy \eqref{eq:2loopanswer} is finite, since the factors of $\Gamma(1-D/2)$ do not have poles at these dimensions. 
For example, when $D=3$, the two-loop free energy has the remarkably simple form
\begin{align}
    \Delta F|_{D=3}=-\frac{G_N\nu^2}{\ell}\Biggl\{\nu\cot(\pi\nu)+\frac{\pi}{12}(1-\nu^2)\Bigl[6+(7-\nu^2)\cot^2(\pi\nu)\Bigr]\Biggr\}+\mathcal O(G_N^2)\;,
\end{align}
with $\nu=\sqrt{1-m^2\ell^2}$.
Given that $\Delta F$ is finite in odd dimensions, we can try to extract physics directly by seeing how it behaves as a function of the mass $m$. We can define the dimensionless quantity
\begin{equation}
\Delta f=\frac{\ell^{D-2}}{G_N}\Delta F\,,
\end{equation}
which depends only on the dimensionless combination $m\ell$. Plotting $\Delta f$ against $m\ell$ in various odd dimensions gives us Fig.\,\ref{fig:deltaf-plots}. For each (odd) $D\geq 3$, the behaviour of $\Delta f$ is qualitatively the same. For large mass, it grows as $\Delta f\sim-C(m\ell)^{2D}$ for some $D$-dependent constant $C$ that we will work out in Sec.\,\ref{sec:sphere-to-flat}, whereas for $m\ell\sim O(1)$, it oscillates between being positive and negative. For example, in $D=3$ dimensions, $\Delta F$ is positive in the approximate range $1.233\lessapprox m\ell\lessapprox 1.340$.

How can we interpret this behaviour physically? As mentioned in Sec.\,\ref{sec:organizing-pert-theory}, we think of $\Delta F$ in analogy with a thermal path integral as the difference in the free energy of the gravity and matter system before and after the coupling is turned on. That is to say, $\Delta F$ might be interpreted as a binding energy for the scalar field $\phi$ under the influence of gravity. Since gravity is always attractive, we might expect $\Delta F<0$, since particle-like excitations of $\phi$ will attract each other, decreasing the overall energy of the system. For masses $m\gg 1/\ell$, this is indeed the case: the scalar–scalar dumbbell dominates and the free energy is negative with $|\Delta F|\sim O(G_N\ell^{D+2}m^{2D})$. More puzzling are the regions in $m\ell$ for which $\Delta F$ is positive, which are shaded in Fig.\,\ref{fig:deltaf-plots}. These have a less obvious interpretation, but in all dimensions we have checked, the regimes for which $\Delta F$ is positive occur when $m\ell\lesssim O(D)$. We can interpret this region as when the Compton wavelength of the particle excitations of $\phi$ is of order $\ell$. In Lorentzian de Sitter spacetime, this would occur whenever the Compton wavelength of a particle is of the same order as the radius of the cosmological horizon. At this scale, the point-particle interpretation of the excitations of $\phi$ fails to hold, and the reasoning that told us $\Delta F<0$ is no longer valid. The discussion of the physical interpretation of $\Delta F$ will also depend on possible renormalisation conditions, which we have not yet imposed. We will briefly discuss renormalisation in Sec.\,\ref{sec:renorm}.

\subsection{Flat space limit and comparison}\label{sec:sphere-to-flat}

In this section we compare the results of the previous section to the corresponding loop diagrams calculated in Euclidean $\mathbb R^D$. This gives us a sanity check on our results. The flat space diagrams are calculated in detail in App. \ref{App:flat_space}, the results of which we summarise here. Implementing dimensional regularisation, every diagram individually vanishes (in every dimension) except for the scalar dumbbell diagram which possesses an IR divergence:
\eq{
\frac{1}{V_{\mathbb R^D}}\bigdumbghost_{\mathbb R^D}=\frac{1}{V_{\mathbb R^D}}\bigdumbgrav_{\mathbb R^D}=\frac{1}{V_{\mathbb R^D}}\bigfigeight_{\mathbb R^D}=\frac{1}{V_{\mathbb R^D}}\bigtheta_{\mathbb R^D}=0~,}
\eq{
\qquad \frac{1}{V_{\mathbb R^D}}\bigdumbscalar_{\mathbb R^D}\sim L_{\text{IR}}^2\,m^{2D}~,
}
where $V_{\mathbb R^D}$ is the Euclidean volume of $\mathbb R^D$ (divided out to make the limit of the diagrams well defined) and $L_{\text{IR}}$ is a divergent IR length scale. This can be calculated, for instance, by giving the graviton a small fictitious mass, $m_\text{graviton}=L_\text{IR}^{-1}$ (a convenient option for momentum space), or by imposing a hard wall cutoff in position space. Both of the options are described in App. \ref{App:flat_space}, which, however, for separate and obvious reasons, break gauge invariance. A proper gauge-invariant IR regulator is placing the theory on a compact space of large radius. In this sense, we regard our sphere calculation (and its flat space limit to be described shortly) of the scalar dumbbell --which, as we saw above, was individually gauge invariant-- as the regulated definition of its flat space counterpart. This obviously precludes it from providing a check of our results. However, the vanishing of the other diagrams does provide non-trivial independent targets for a flat space limit.

Let us describe the flat space limit carefully. The sphere has an associated length scale which is its radius, $\ell$. Flat space physics should emerge as $\ell\rightarrow\infty$, however, since flat space has no intrinsic scale, we must state in which units we take this limit. To this end we will take $\mu^{-1}$ (the arbitrary scale to isolate the divergences in $\Delta F$ in the previous section) to be a fixed length scale with respect to which we will measure flat space distances. To be specific, let $\bar r(x,y)\coloneqq \mu\,\theta(x,y)$ be the unitless arclength measured with the $\mu^{-1}$ meterstick. Holding this fixed as $\mu\ell\rightarrow\infty$, we see that the invariant distance on the sphere limits to
\beq
    \dd s^2=\dd\theta^2+\ell^2\sin^2\frac{\theta}{\ell}\dd\Omega_{D-1}^2=\mu^{-2}\left(\dd\bar r^2+\bar r^2\dd\Omega_{D-1}^2\right)+O(\mu^{-2}\ell^{-2})~,
\eeq
i.e. in this limit $\bar r$ becomes a flat radial distance measured with the $\mu^{-1}$ meter stick, taking values in $(0,\infty)$. We can regard $\mu^{-1}$ as the scale at which the renormalisation conditions are imposed\footnote{We will describe several possible conditions in the Discussion, Sec.\,\ref{sec:discussion}.} and with respect to which we make other unitful measurements (such as the mass of the scalar field). More precisely, the flat-space limit is one in which 
\beq
    \mu\ell\rightarrow\infty~,\qquad \bar r~,
    \text{ and }m^2/\mu^2\text{ fixed}~.
\eeq
Fixing the north pole of $S^D$ as the origin, coordinates on $\mathbb R^D$ with length units can be defined as
\beq
    \vec x=\mu^{-1}\,\left(\lim_{\mu\ell\rightarrow\infty}\bar r(\text{NP},x)\hat{\bar r}\right)~,
\eeq
where $\hat{\bar r}$ is the unit vector in the tangent space of the north pole pointing along $\bar r(\text{NP},x)$.

Having established this, we can now explore the flat space limits of the two-loop diagrams contributing to the binding energy on $S^D$. However, we need to address one additional subtlety which is that every position space diagram is proportional to the Euclidean spacetime volume which diverges as $\mu\ell\rightarrow\infty$. That is, only binding energy {\it densities} are meaningful in flat space. Then, given a diagram $\mathsf{D}_{S^D,\mathbb R^D}$ on either the sphere or in flat space (respectively), the comparison we will make is
\beq
    \lim_{\mu\ell\rightarrow\infty}\frac{\mathsf D_{S^D}}{\ell^DV_{D}}\overset{?}{=}\frac{\mathsf D_{\mathbb R^D}}{\mathbb V_D}~.
\eeq
To facilitate this comparison, it is useful to look separately at the various pieces that appear in each diagram. Let us start with the stress tensor one-point function coefficients $T_{\phi,\text{gh},h}$. Starting from \eqref{eq:Tphidef}, we make use of the definition of $\Delta$, \eqref{eq:Delta_bDelta_nu_def}, to see that
\beq
    \lim_{\mu\ell\rightarrow\infty}\Delta=\frac{D-1}{2}+ i\left(\mu\ell\right)\left|\frac{m}{\mu}\right|~.
\eeq
Using the asymptotic expansion of the Gamma functions at $\pm i\infty$, we see
\beq
    \lim_{\mu\ell\rightarrow\infty}\left(T_\phi\right)_{S^D}=-\frac{m^2\ell^{2-D}}{D}\frac{\Gamma\left(1-\frac{D}{2}\right)}{(4\pi)^{D/2}}\left(\mu\ell\left|\frac{m}{\mu}\right|\right)^{D-2}=-\frac{(m^2)^{D/2}}{D}\frac{\Gamma\left(1-\frac{D}{2}\right)}{(4\pi)^{D/2}}~,
\eeq
which matches the flat space expression dimensionally regulated; see \eqref{eq:scalarTreg}. For $T_\text{gh}$, from \eqref{eq:tgh-finite-value} we easily see that it approaches zero for $D>0$, as fast as $(\mu\ell)^{-D}$:
\beq
    \lim_{\mu\ell\rightarrow\infty}T_\text{gh}=-\lim_{\mu\ell\rightarrow\infty}\frac{1}{(\mu\ell)^D}\frac{D+1}{\mu^{-D}V_D}=0~,\qquad (D>0)~.
\eeq
Lastly, for the graviton stress tensor we utilise \eqref{eq:th-finite-value} along with the explicit expressions for the graviton propagator coefficient functions, \eqref{eq:gexplicit}. Importantly each of these functions behaves as
\beq
    \lim_{\mu\ell\rightarrow\infty}\mathsf{g}_{1-5}(z)=\lim_{\mu\ell\rightarrow\infty}\frac{1}{(\mu\ell)^{D-2}}\mathsf{g}_{1-5}^{(\text{reg})}(z)~,
\eeq
with $\mathsf g_{1-5}^{(\text{reg})}(z)$ regular in the limit, being a product of $\mu^{2-D}$ and either hypergeometric functions or polynomials of $z$. Thus we have
\beq
    \lim_{\mu\ell\rightarrow\infty}T_h=\lim_{\mu\ell\rightarrow\infty}\frac{1}{(\mu\ell)^D}T_h^{(\text{reg})}=0~,\qquad (D>0)~.
\eeq
Note that these vanishing values are consistent with the vanishing of their flat space counterparts dimensionally regulated in the standard fashion in momentum space; see \eqref{eq:appflat-ghost-grav-dumbbell-heads}.\footnote{More specifically, these quantities vanish in flat space dimensional regularisation due to `scaleless-ness' of their momentum integrals. Technically, this argument requires splitting the momentum integral into pieces, one regular in $D>0$ and the other regular in $D<0$; upon analytic continuation these contributions cancel (see App.\,\ref{App:flat_space} for details). The latter integral regulates an IR divergence which is not present on the sphere and so the graviton and ghost stress tensors are regular (and zero) with $D>0$ as the only requirement.}

As we saw earlier, the double-contracted graviton propagator integrated over its two positions takes the value
\beq
    \int_{x,y}g_{\mu\nu}(x)G^{\mu\nu\rho'\sigma'}(x,y)g_{\rho'\sigma'}(y)=\left(\ell^DV_D\right)\frac{D\ell^2}{(D-1)(D-2)}~.
\eeq
This is sufficient to show that limits of the scalar-ghost and scalar-graviton dumbbell contributions to the binding energy density vanish
\eq{
\lim_{\mu\ell\rightarrow\infty}\frac{1}{(\ell^DV_D)}~\bigdumbghost~=\lim_{\mu\ell\rightarrow\infty}\frac{1}{(\ell^DV_D)}~\bigdumbgrav~=0~,\qquad (D>2)~.
}
Very similarly, from the expression for the figure-eight diagram, \eqref{eq:figure8result} we see that
\eq{
\lim_{\mu\ell\rightarrow\infty}\frac{1}{(\ell^DV_D)}~\bigfigeight =& \lim_{\mu\ell\rightarrow\infty}\frac{1}{(\mu\ell)^{D-2}}\frac{DT_\phi}{4}\Bigl[(D-2)\mathsf g^{(\text{reg})}_5-D\mathsf g^{(\text{reg})}_4+(D-2)\mathsf g^{(\text{reg})}_1-\frac D2\mathsf g^{(\text{reg})\prime}_1\nn\\
&\hspace{29mm}+\frac{D-2}{2}\mathsf g^{(\text{reg})\prime}_2-\frac{D+2}{4}\mathsf g^{(\text{reg})\prime\prime}_2-(D-2)\mathsf g^{(\text{reg})\prime}_3\Bigr]_{z=1}\nonumber\\
=&0~,
}
for $D>2$. Lastly we compare the flat space limit of the theta diagram, given by the expression \eqref{eq:theta_result}:
\eq{
\lim_{\mu\ell\rightarrow\infty}&\frac{1}{(\ell^DV_D)}~\bigtheta\nonumber\\
=&-\frac{m^2\mu^{-2}\Gamma\left(1-\frac{D}{2}\right)}{16(4\pi)^{D/2}(D-1)}\frac{1}{(\mu\ell)^{D-2}}\Bigl[\frac{(D+5)(D-1)(D-2)+2(D+1)}{\mu^{-D}V_D(D-1)(D-2)}-\frac{8D(D-1)\mathcal G_{\dr}(\mathfrak m)}{\mu^{-D}(D(D-3)+4)}\nonumber\\
&\qquad+\frac{1}{\mu\ell}\frac{2i|m/\mu|}{\mu^{-D}V_D}\,\left\lbrace\psi\left(\frac{D+1}{2}+i\mu\ell\,\left|\frac{m}{\mu}\right|\right)-\psi\left(\frac{D+1}{2}-i\mu\ell\,\left|\frac{m}{\mu}\right|\right)-\pi\tan\left(i\pi\mu\ell\,\left|\frac{m}{\mu}\right|\right)\right\rbrace\Bigr]~.
}
While the terms on the first line vanish for $D>2$, we must take care of the terms on the second line which na\"ively vanish only for $D>3$, excluding a key regime of interest for us. However, assigning the branch,\footnote{The cancellation of the diagram is not contingent on this arbitrary assignment, only that the assignment is consistent.} 
\eq{
    \lim_{\mu\ell\rightarrow\infty}\nu=e^{i\pi/2}\,\mu\ell\left|\frac{m}{\mu}\right|\,,
}
and carefully treating the asymptotic expansions of the digamma functions, we see that the leading terms of the second line cancel, leaving only a subleading piece,
\beq
    \lim_{\mu\ell\rightarrow\infty}\mu\ell\left\lbrace\psi\left(\frac{D+1}{2}+\nu\right)-\psi\left(\frac{D+1}{2}-\nu\right)-\pi\tan(\pi\nu)\right\rbrace = 2i\left|\frac{\mu}{m}\right|~,
\eeq
so that the entire theta diagram vanishes for $D>2$:
\beq
    \lim_{\mu\ell\rightarrow\infty}\frac{1}{(\ell^DV_D)}~\bigtheta~=0~,\qquad (D>2)~.
\eeq
We see that in the flat space limit, the entirety of the binding energy density comes from the scalar-scalar dumbbell diagram which we remind the reader is gauge-invariant by itself:
\beq
\begin{split}
    \lim_{\mu\ell\rightarrow\infty}\frac{\Delta F}{(\ell^DV_D)}&=\lim_{\mu\ell\rightarrow\infty} \frac{-32\pi G_N}{(\ell^D V_D)}~\bigdumbscalar+O(G_N^2)\\
    &=-\frac{G_N\ell^2m^{2D}}{D(D-1)(D-2)}\frac{\Gamma\left(1-\frac{D}{2}\right)^2}{(4\pi)^{D-1}}+O(G_N^2)~.
\end{split}
\eeq
We also note that this diagram is IR divergent as $\mu\ell\rightarrow\infty$, with its contribution to the binding energy density growing as $\ell^2\sim L_\text{IR}^2$.

\section{Discussion}\label{sec:discussion}

\subsection{Renormalisation}\label{sec:renorm}

So far in our computations in Sec.\,\ref{sec:2-loop} we have employed a dimensional regularisation scheme to compute $\Delta F$. This has removed some divergences, but the remaining divergences, appearing in even dimensions, should be dealt with by renormalising the couplings in the theory. We point out that even in cases where $\Delta F$ has been rendered UV-finite, e.g., when $D$ is odd, renormalisation remains an important procedure since the remaining finite portions have been determined implicitly through the regularisation scheme as opposed to explicitly with a set of physical conditions. The positivity windows of $\Delta F$ in odd dimensions already give us an indication that a physically motivated renormalisation of its finite quantities may be necessary. We will not undertake a full analysis of renormalisation in this paper, instead leaving it for future work; however let us briefly discuss some of its ingredients.

\paragraph{Renormalisation counterterms:}

A systematic discussion of renormalisation begins with stating which quantities get renormalised and writing bare quantities in terms of the renormalised ones. This will introduce counterterms whose precise values are established by imposing a set of renormalisation conditions.

In the scalar sector it is natural to allow for both wavefunction and mass renormalisation
\beq
    \phi(x)=Z_R^{1/2}\phi_R(x)~,\qquad Z_R=1+\delta_Z~,\qquad m^2Z_R=m_R^2+\delta_{m^2}~,
\eeq
which induce counterterm vertices
\beq
    S_\text{KG}[\phi]=S_{\text{KG},R}[\phi_R]+S_{\text{KG},\text{ct}}[\phi_R]~,\qquad S_{\text{KG},\text{c.t.}}[\phi_R]=\int\dd^Dx\sqrt{\bar g}\left(\frac{\delta_Z}{2}(\pa\phi_R)^2+\frac{\delta_{m^2}}{2}\phi_R^2\right)~.
\eeq
Within the gravitational sector, we can consider renormalisation of the gravitational constant and the cosmological constant which we can choose to write as:
\beq
    \kappa^{-2}=\kappa_R^{-2}+\delta_{\kappa^2}~,\qquad \frac{\Lambda}{\kappa^2}=\frac{\Lambda_R}{\kappa_R^2}+\delta_\Lambda~.
\eeq
This induces a gravitational counterterm action
\eq{
    S_\text{grav}=S_{\text{grav},R}+S_\text{grav,c.t.}~,\qquad S_\text{grav,c.t.}=-2\int\dd^Dx\sqrt{\bar g}\left(\delta_{\kappa^2}R(\bar g)-2\delta_\Lambda\right)
}
We have written this in terms of the dynamical metric, $\bar g$. In renormalised perturbation theory, it is useful to expand this upon a fixed background, $g$, as
\beq\label{eq:renorm_graviton}
    \bar g_{\mu\nu}(x)=g_{\mu\nu}(x)+\kappa_R\left(h_{\mu\nu}^R(x)+\delta h_{\mu\nu}(x)\right)
\eeq
where $h^R_{\mu\nu}(x)$ is the dynamical graviton renormalised by both a wavefunction renormalisation and a one-point shift by a background value, $\delta h_{\mu\nu}(x)$. %
As we will explain shortly, this shift can be utilised to remove certain diagrams from the calculation of $\Delta F$ and can be thought of as performing perturbation theory about a backreacted background. 

These counterterms are not isolated. For instance, the graviton renormalisation mixes with scalar wavefunction renormalisation in their interaction vertex:
\begin{align}
    \kappa\int_xh_{\mu\nu}(x)T^{\mu\nu}_\phi(x)=&\kappa_R\int_xh^R_{\mu\nu}T^{\mu\nu}_{\phi_R}(x)\nn\\
    &+\kappa_R\int_x \Bigl(\delta_Z h^R_{\mu\nu}(x)T^{\mu\nu}_{\phi_R}(x)+\delta h_{\mu\nu}(x)T^{\mu\nu}_{\phi_R}(x)+\frac{1}{2}h^R(x)(\delta_Zm_R^2-\delta_{m^2})\phi_R^2\nn\\
    &\qquad\qquad\quad {}+\delta_Z\delta h_{\mu\nu}(x)T^{\mu\nu}_{\phi_R}(x)+\frac{1}{2}\delta h(\delta_Zm_R^2-\delta_{m^2})\phi_R^2\Bigr)\;.
\end{align}
where $h^R=g^{\mu\nu}h^R_{\mu\nu}$ and $\delta h=g^{\mu\nu}\delta h_{\mu\nu}$. To leading order the terms in the final line may be ignored,\footnote{Assuming all counterterms have vanishing $O(\kappa^0_R)$ coefficients, depending on renormalisation conditions.} but will contribute at higher orders in $\kappa_R$ perturbation theory. A similar effect applies to the ghost stress tensor interaction vertex.

Finally we may also consider new counterterms which explicitly mix the graviton and matter sectors beyond minimal coupling, for instance terms of the form
\beq
    S_{\text{NMC,c.t.}}=\int\dd^Dx\sqrt{\bar g}\mathcal F(\phi_R)R(\bar g)~,
\eeq
where $\mathcal F$ is an even polynomial of $\phi_R$ and its derivatives. The leading term of this is the familiar non-minimal coupling 
\beq
    \delta_\xi\,\int\dd^Dx\,\sqrt{\bar g}\;\phi_R(x)^2R(\bar g)~,
\eeq
however, for a given $D$ there will be a finite number of operators in $\mathcal F$ that contribute at a fixed order in an EFT expansion. Focussing on renormalisable -- i.e. {relevant} or marginal -- interactions, it is hard to write $\mathcal F$ more concretely without also specifying a dimension $D$ of interest.

\paragraph{Renormalisation conditions:}

Once we have written renormalised couplings and their associated counterterms, we need to specify physical conditions to determine the values of the counterterms at each order in renormalised perturbation theory. Two factors in our present set-up complicate stating suitable counterterms: (i) we are working exclusively in Euclidean signature and (ii) we are working on a compact spacetime.

Recall that in flat space, a common renormalisation condition for determining scalar wavefunction and mass renormalisation is the ``pole-mass prescription" -- the scalar propagator is forced to have a momentum pole at the renormalised mass with unit residue. This renormalisation condition is explored in more detail in App.\,\ref{App:flat_space}. While this condition can be stated in Euclidean space, its physical interpretation is Lorentzian: retarded, advanced, and time-ordered correlators at zero momentum have poles in their frequency plane at physical masses which feed into physical scattering measurements and response functions.

For quantum gravity on a sphere our options are more limited. Scalar two-point functions at fixed positions are not diffeomorphism invariant and compactness of the spacetime precludes the ability to dress them to a boundary. Moreover, conditions on the spectral representation of the Green's function do not directly translate from flat space due to discreteness of the spectrum. Lastly, Lorentzian interpretations of possible renormalisation conditions are ambiguous as the sphere can be obtained from Euclidean rotation of either the de Sitter static patch, inflationary patch, or global patch.

When working directly in Euclidean signature, it may additionally be the case that some counterterms do not contribute, depending on the computation at hand and the choice of regularisation scheme. For instance, consider the contribution of $S_\text{KG,c.t.}$ to the scalar free energy. At order $\kappa^2$ it is given by:
\beq\label{eq:scalarFEkappa2}
    F^{(2)}_{\phi_R}=\frac{\kappa^2}{2}\delta^{(2)}_Z\,\int_x\delta^D_g(x,x)+\kappa^2 \left(\delta_{m^2}^{(2)}-m_R^2\delta_Z^{(2)}\right)\frac{\partial F_{\phi_R}^{(0)}}{\partial(m_R^2)}+O(\kappa^4)~,
\eeq
where $\delta^{(2)}_{Z,m^2}$ is the $O(\kappa^2)$ coefficient of the wavefunction and mass counterterms, respectively. In dimensional regularisation the first term is assigned zero. This is completely analogous to flat space renormalisation in dimensional regularisation where the wavefunction counterterm does not contribute to the free energy due to the vanishing of scaleless integrals, as explained in App.\,\ref{App:flat_space}. We may fix $m_R^2$ by imposing the following renormalisation condition
\footnote{Although to be careful, if $\Delta F$ is non-zero, \eqref{eq:massrenormalization} only serves as a suitable renormalisation condition for $m_R^2$ if $\frac{\partial F_{\phi_R}^{(0)}}{\partial(m_R^2)}\neq 0$.}
\eq{\label{eq:massrenormalization}
    \braket{Z_\text{matter}[M,\bar g]\Big|_{m^2}}_\text{grav}\overset{!}{=}Z_\text{matter}[M,g]\Big|_{m_R^2}~.
}
On the gravitational side we may choose to fix the graviton shift, $\delta h_{\mu\nu}$, by enforcing that the renormalised graviton one-point function vanishes:
\beq\label{eq:naivehRrenorm}
    \braket{h_{\mu\nu}^R(x)}\overset{!}{=}0~,
\eeq
which in a typical quantum field theory is standard procedure for removing tadpole diagrams. This has the dual effect of shifting all the ``single-particle reducible diagrams'' (such as the dumbbells) when rewritten in terms of $h_{\mu\nu}^R$ propagators in a new choice of background metric.
The shifted metric $g_{\mu\nu}(x)+\kappa_R\delta h_{\mu\nu}(x)$ satisfies the semi-classical Einstein equation
\beq
    G_{\mu\nu}[g+\kappa_R\delta h]+\Lambda_R\left(g_{\mu\nu}+\kappa_R\delta h_{\mu\nu}\right)=\frac{\kappa_R^2}{4}T^\text{loop}_{\mu\nu}~,
\eeq
to order $\kappa^2_R$. Above $T^\text{loop}$ is the stress tensor obtained by varying the one-loop effective action, including the counterterms, with respect to the mean metric at fixed background in the chosen gauge.

That is to say, $h_{\mu\nu}^R(x)$ is the perturbative expansion about the quantum backreacted background metric. This is explained further and shown explicitly for flat space in App.\,\ref{App:flat_space}. However, as stated above, \eqref{eq:naivehRrenorm} is not gauge invariant and so does not correspond to a physical renormalisation condition. One possible gauge-invariant alternative to \eqref{eq:naivehRrenorm} is to look at the quantum-corrected spacetime volume:
\beq\label{eq:quantvol}
    \Big\langle\int\dd^Dx\sqrt{\bar g}\Big\rangle=V_D\ell^D+\frac{\kappa_R}{2}\int_x\left(\braket{h^R(x)}+\delta h
    (x)\right)+\frac{\kappa^2_R}{8}\int_x\braket{{h^R(x)}^2-2h^R_{\mu\nu}(x)h^{R,\mu\nu}(x)}_0+O(\kappa^4)~,
\eeq
where $\delta h(x)=g^{\mu\nu}(x)\delta h_{\mu\nu}(x)$. From here the integral $\int_x\delta h(x)$ can be fixed by several possible renormalisation conditions: for instance demanding that the above expectation value defines a renormalised radius,
\beq
    \Big\langle\int\dd^Dx\sqrt{\bar g}\Big\rangle\overset{!}{=}V_D\ell_R^D~,
\eeq
{\it or} demanding that the integrated trace graviton one-point function vanishes
\beq
    \int\dd^Dx\sqrt{g}\,\braket{h^R(x)}\overset{!}{=}0~,
\eeq
in which case the spacetime volume of the shifted background metric, $g_{\mu\nu}+\kappa_R\delta h_{\mu\nu}$, is corrected entirely by quadratic graviton fluctuations, %
{\it or} by requiring that the radius is not corrected at all
\beq
    \Big\langle\int\dd^Dx\sqrt{\bar g}\Big\rangle\overset{!}{=}V_D\ell^D~.
\eeq

Another possible avenue for fixing counterterms directly in Euclidean signature follows from the close relation between Euclidean path-integrals and entropic quantities in quantum field theory. A famous example of this is given by Susskind and Uglum \cite{Susskind:1994sm}, who showed that both the tree-level gravitational entropy and the leading divergence of the entanglement entropy of quantum fields on a Rindler background are controlled by an area law. This therefore allows a set of renormalisation conditions in which this divergence is naturally absorbed into a renormalisation of $G_N^{-1}$. As a result, the quantity
\beq
    S_\text{gen}=\frac{A}{4G_{N,R}}+S_{\text{out},R}~,
\eeq
is famously conjectured to be independent of the renormalisation scheme. Although the relation between the sphere path integral and a thermal entropy is much more tenuous than the Rindler background, taking the interpretation of Gibbons and Hawking \cite{GibbonsHawking:1977PartitionFunctions} for granted, interpreting the sphere path integral as an entropy might provide a sensible Euclidean starting point for renormalising $\kappa_R^2\sim G_{N,R}$.%

Lastly, the interpretation of $\Delta F$ as a binding energy suggests that a physically sensible renormalisation scheme might render it negative for all masses. It would be highly interesting if the positive windows in Fig.~\ref{fig:deltaf-plots} persist once renormalisation conditions have been independently fixed; such a situation would suggest a strongly different physical interpretation of quantum gravitational effects on $S^3$ as opposed to flat space (where the scalar--scalar dumbbell dominates and the shift is negative).
 Of course, a strong consistency check would be provided by a three-loop analysis.

\subsection{Comparison to the Wilson spool}\label{sec:spool-and-renormalisation}

In \cite{Castro:2023dxp,Castro:2023PRL,Bourne:2024ded} an alternative prescription was proposed for computing graviton loop effects on the scalar one-loop partition function on the Euclidean three-sphere through the expectation value of an integrated line operator known as the {\it Wilson spool}. To summarise the prescription of \cite{Castro:2023dxp,Castro:2023PRL,Bourne:2024ded}, the logarithm of the scalar one-loop partition function coupled to a (potentially off-shell) metric, $\bar g$, on the three-sphere topology is conjectured to take the form
\eq{\label{eq:spoolsummexp}
\log Z_\text{matter}[S^3,\bar g]=\frac{i}{4}\int_{\mathcal C_\alpha}\frac{\dd\alpha}{\alpha}\frac{\cos\alpha/2}{\sin\alpha/2}\Tr_{\mathsf R_L}\left(\mathcal Pe^{\frac{\alpha}{2\pi}\oint A_L}\right)\Tr_{\mathsf R_R}\left(\mathcal Pe^{-\frac{\alpha}{2\pi}\oint A_R}\right)\equiv \frac{1}{4}\mathbb W~,
}
where $A_{L/R}$ are connections in the Chern-Simons formulation of 3D gravity, valued in the left and right copies of the $\mathfrak{su}(2)_L\oplus\mathfrak{su}(2)_R$ local isometry algebra. Classically, these connections determine the background metric through
\beq
    \bar g_{\mu\nu}=-\frac{\ell^2}{2}\Tr_\text{fund.}\left[\left(A_L-A_R\right)_\mu\left(A_L-A_R\right)_\nu\right]~.
\eeq
The mass of the scalar field is encoded in the representations, $\mathsf R_{L/R}$, of the isometry algebras and the contour, $\mathcal C_\alpha$, of the auxiliary integral enforces that \eqref{eq:spoolsummexp} takes the form of a line operator wrapping Hopf-linked flux singularities in $A_{L/R}$ arbitrarily many times due to the pole structure of the integrand; see \cite{Castro:2023dxp,Castro:2023PRL,Bourne:2024ded} for details.

Taken `on-shell' (that is, with $\bar g= g$ set to the round $S^3$ metric), \eqref{eq:spoolsummexp} was shown to reproduce well-known expressions for $\log Z_\text{matter}[S^3,g]$. Conjecturing \eqref{eq:spoolsummexp} to hold off-shell, the expectation value
\begin{align}
    \braket{\log Z_{\text{matter}}[S^3]}_\text{grav}\equiv\frac{1}{Z_\text{grav}[S^3]} \int\frac{\mathcal{D}\bar{g}}{|\text{Diff}(S^3)|}e^{-S_{\text{EH}}[\bar{g}]}\left(\log Z_{\text{matter}}[S^3,\bar g]\right)
\end{align}
was shown to be computable to all orders in $G_N$ perturbation theory using suitably adapted Abelianisation techniques of Chern-Simons theory on $S^3$ \cite{Castro:2023dxp,Castro:2023PRL,Bourne:2024ded}. There it was found that $\braket{\log Z_\text{matter}}$ receives no contribution at order $\kappa^2\sim G_N$; in fact the perturbative expansion only receives contributions in even powers of $G_N$:
\eq{\label{eq:spool_lZ_exp}
\braket{\log Z_{\text{matter}}[S^3]}_\text{grav}=\log Z_\text{matter}[S^3,g]+\sum_{m=1}^\infty \kappa^{4m}\,\Big[\log Z_\text{matter}\Big]_{(4m)}~,
}
where $\log Z_\text{matter}[S^3,g]$ is the logarithm of the scalar partition function on a rigid, round $S^3$ background and $\Big[\log Z_\text{matter}[S^3]\Big]$ are UV-finite expansion coefficients depending on $m\ell$. Given the vanishing of the two-loop contribution to \eqref{eq:spool_lZ_exp}, we ask how we should compare the results of this paper to those predicted by the Wilson spool.

In this comparison, the first subtlety with which we should contend is that $\mathbb W$ computes $\log Z_\text{matter}$ as opposed to $Z_\text{matter}$ itself. For notational brevity, let us denote the matter partition function coupled to an off-shell metric, $Z_{\text{matter}}[S^3,\bar g]$, as $\bar Z$ and the partition function on the fixed classical background as $Z$. One can show by a formal power series that
\beq\label{eq:logZ_minus_logZ}
    \log\braket{\bar Z}_\text{grav}-\braket{\log \bar Z}_\text{grav}=\frac{1}{2}\left(\braket{(\log\bar Z)^2}_\text{grav}-\braket{\log {\bar Z}}_\text{grav}^2\right)+\ldots~.
\eeq
where the $\ldots$ are terms with higher powers of $\log\bar Z$. For the minimally coupled scalar theory considered in this paper
\begin{equation}
\begin{split}
    \log \bar Z={}\log Z-\kappa\braket{S^{(1)}_\text{KG}[h]}_\text{matter}-\kappa^2\braket{S^{(2)}_\text{KG}[h]}_\text{matter}+\frac{\kappa^2}{2}\braket{S^{(1)}_\text{KG}[h]S^{(1)}_\text{KG}[h]}_\text{matter,conn.}\\+O(\kappa^3)\;.
\end{split}
\end{equation}
In the above expressions, the expectation values have only been taken in the matter sector and as such are functionals of the graviton, $h_{\mu\nu}$, to be evaluated in the gravitational path integral. For instance, $\frac{1}{2}\braket{S^{(1)}_\text{KG}[h]S^{(1)}_\text{KG}[h]}_\text{matter,conn.}$ can be represented pictorially as a scalar loop with two open graviton legs attached. As a result, the difference \eqref{eq:logZ_minus_logZ} reduces to the scalar-scalar dumbbell diagram:
\beq
    \log\braket{\bar Z}_\text{grav}-\braket{\log\bar Z}_\text{grav}=\frac{\kappa^2}{2}\Big\langle\braket{S^{(1)}_\text{KG}}_\text{matter}^2\Big\rangle_\text{grav}+O(\kappa^4)=\kappa^2\;\bigdumbscalar+O(\kappa^4)~.
\eeq
Thus the point of comparison to the spool is given by the diagrams excluding this dumbbell:
\begin{align}
    \braket{\log \bar Z}_\text{grav}-\log Z_\text{matter}=&\kappa^2\left(\smalltheta+\smalldumbgrav+\smalldumbghost+\smallfigeight\right)+O(\kappa^4)\nn\\
    =&-\frac{2G_N\ell^{2-D}\Gamma\left(1-\frac{D}{2}\right)\Gamma\left(\frac{D+1}{2}+\nu\right)\Gamma\left(\frac{D+1}{2}-\nu\right)\cos(\pi\nu)}{(D-1)(4\pi)^{D/2}}\nn\\
    &\times\left[D-1-2\nu\left(\psi\left(\frac{D+1}{2}+\nu\right)-\psi\left(\frac{D+1}{2}-\nu\right)-\pi\tan(\pi\nu)\right)\right]\nn\\
    &\qquad+O(\kappa^4)\nn\\
    \underset{D=3}{=}&\frac{G_N\nu^2}{\ell}\Biggl\{\nu\cot(\pi\nu)+\frac{\pi}{2}(1-\nu^2)\Bigl[1+\cot^2(\pi\nu)\Bigr]\Biggr\}+\mathcal O(G_N^2)\;.
\end{align}

This is obviously non-zero, and so we now ask if the perturbative calculation has invalidated the Wilson spool proposal. Unfortunately, we do not have an answer at this stage: there remains a possibility that these answers differ in their renormalisation scheme. This may seem counterintuitive as both $\Delta F_{D=3}$ (computed above) and $\mathbb W$ (computed in \cite{Castro:2023dxp}) are UV-finite at this order. However, as we have emphasised above in Sec.\,\ref{sec:renorm}, strictly speaking these should be regarded as regularised answers to formally divergent quantities, even in $D=3$.\footnote{For instance, before dimensional regularisation, contact divergences exist for all positive $D$.} As we explained above, renormalisation conditions on $S^3$ are more subtle in character than in flat space, and there are multiple options; without explicitly stating renormalisation conditions, the manners in which both dimensional regularisation and $\mathbb W$ remove divergences remain implicit, and there is no {\it a priori} reason they should agree. A proper detailed comparison thus requires a more systematic approach which we leave to future work.

An interesting, and perhaps more basic, question that is begged by our results is if the perturbative expansion of {\it pure gravity} on $S^3$ is consistent with the Chern-Simons description. While it is known that these quantities match at the one-loop level \cite{Castro:2011xb,Anninos:2020hfj}, to our knowledge a two-loop comparison has not been made. (This is to be contrasted with the status of pure gravity about 3D thermal flat space, which has been computed perturbatively to three loops \cite{Leston:2023ugd}.) If the $S^3$ pure gravity calculation also displays a non-vanishing two-loop contribution, we potentially find ourselves at the same crossroads. On a speculative note, it would be very interesting if there were a set of renormalisation conditions that ensured compatibility of both the Chern-Simons description of pure gravity and the Wilson spool description of quantum matter with quantum gravity treated as a perturbative theory.

\subsection{Future Directions}

The results presented here provide a starting point for studying the interplay between quantum gravity and quantum matter on gravitational path integrals beyond the Gaussian (one-loop) approximation. In the following, we present several extensions that would help clarify both the perturbative structure of the Euclidean gravitational path integral and its interpretation. 

The most pressing issue is to develop a systematic renormalisation prescription, as we discussed in the first part of this section. This would be necessary to resolve the largest interpretational questions raised by this work related to the positivity of binding energy and comparisons to the Wilson spool. %

The sphere free energy raises questions about the static patch interpretation of the gravitational path integral. At one loop, the sphere path integral admits a description in terms of a thermal gas in the static patch \cite{Anninos:2020hfj}. It is natural to ask how this extends when higher-loop effects are included.\footnote{For interacting massive scalars on fixed de Sitter space, correlators continued from the sphere are thermal in the static patch \cite{Higuchi:2010xt}.} Such an interpretation will require settling issues related to the renormalisation prescription. We hope to pursue this in future work. 

In this work we have focussed on the simplest matter theory of minimally coupled scalar fields. It would be interesting to consider extending this framework. The simplest extension to consider is a massive Dirac field coupled minimally to gravity: one may ask how it contributes to the binding energy, i.e., does it make the positivity issue better or worse behaved? Beyond this we could consider interacting theories such as simple $\lambda\phi^4$ \cite{Giombi:2024zrt,Fraser-Taliente:2025udk} or Yukawa interactions, or additional gravitational interactions such as non-minimal coupling \cite{Bounakis:2017fkv}.

Beyond path integrals, the techniques developed here could be applied to correlation functions on the sphere. Their continuation to Lorentzian signature \cite{Beneke:2026nkd,Katsevich:2026kgc} could provide access to the imprint of quantum gravity for observables in de Sitter, including quantities relevant to cosmological collider physics; see, for example, \cite{Chakraborty:2023qbp,Bassett:2026fpk}. This requires care: the analytic continuation has to be accompanied by a choice of state and the gravitational dressing of the operator insertions, among other things. A quantitative comparison with computations done directly in Lorentzian signature, such as \cite{Glavan:2026lzt,Glavan:2026bfw}, would also test how different regularisation procedures are related. 

It would be useful to determine how much of our computational framework extends to other curved manifolds. Maximal symmetry simplifies the tensor structure of propagators, while compactness controls the infrared behaviour and affects integrals containing total derivatives. Backgrounds with boundaries, such as AdS$_D$, would provide useful counterparts to determine which features are robust and which are sensitive to the manifold. For example, topological techniques applied to AdS$_3$ gravity coupled to matter \cite{Bourne:2026jbx} have shown that $\Delta F$ does receive a two-loop correction, while the counterpart on $S^3$ \cite{Castro:2023dxp} does not.   It would be interesting to understand from a perturbative perspective what gives rise to this difference; this would give a non-trivial insight that could apply to higher-dimensional manifolds. 

Finally, the perturbative results invite a broader question: how does including quantum matter change the behaviour of the gravitational path integral? A UV completion of quantum gravity is expected to include matter, and should be one of the ingredients that modify the coarse-grained answers of pure gravity. It is clear that integrating out matter modifies the weight assigned to geometries, but whether this improves convergence or introduces further difficulties remains open and puzzling.  We hope that these preliminary computations illustrate that there is a path forward in addressing this question.

\section*{Acknowledgements}
We thank Dionysios Anninos, Priyesh Chakraborty, Frederik Denef, Gaston Giribet, Varun Lochab, Julio Parra-Martinez, and  Kamran Salehi Vaziri for helpful discussions. %
This work has been partially supported by STFC consolidated grant ST/X000664/1. The work of BK is supported by the European Union under the Marie-Skłodowska-Curie Action SS3DG (grant number 101277998). AL was supported in part by the Stanford Science Fellowship, NSF grant PHY-2310429, U.S. Department of Energy grant DE-SC0026143, and Simons Foundation grants (926198, DS, 507021 ES). JRF is supported by FNRS MISU grant 40024018 ``Pushing horizons in Black Hole Physics.''

\paragraph{Statement of AI usage:}  We used OpenAI Codex and Anthropic Claude Code to assist with derivations and symbolic and numerical checks throughout this work, and literature searches. All computations performed using AI have been thoroughly checked by the authors. The writing and presentation of all results belong to the authors. %

\appendix

\section{Conventions}\label{app:conventions}

In this appendix we will record the conventions we use for the round sphere.

\subsection{Riemannian geometry on the sphere}

\paragraph{Curvature tensors:} We will work with the round metric $g_{\mu\nu}$ on the sphere $S^D$. The radius $\ell$ of the sphere enters in the curvature tensors
\begin{equation}
    R_{\mu\nu\rho\sigma} = \frac{g_{\mu\rho}g_{\nu\sigma} - g_{\mu\sigma}g_{\nu\rho} }{\ell^2}~,\qquad R_{\mu\nu} = \frac{D-1}{\ell^2}g_{\mu\nu}~, \qquad R = \frac{D(D-1)}{\ell^2}~.
\end{equation}
The round metric is a solution to Einstein's equation with cosmological constant
\begin{equation}
     \Lambda = \frac{(D-1)(D-2)}{2\ell^2}~.
\end{equation}
The maximal symmetry of the sphere allows us to swap the order of covariant derivatives acting on tensors easily. Explicitly
\begin{equation}
    \nabla_\mu \nabla_\nu T_{\rho_1 \ldots \rho_n} = \nabla_\nu \nabla_\mu T_{\rho_1 \ldots \rho_n} + \sum_i\frac{1}{\ell^2}\left[g_{\rho_i \mu}T_{\rho_1 \ldots \nu \ldots \rho_n}-g_{\rho_i \nu}T_{\rho_1 \ldots \mu \ldots \rho_n}\right]~.
\end{equation}

\paragraph{Invariant distances:} Given points $x,y$, the geodesic distance $\theta(x,y)$ between them is invariant under the isometries of the sphere. We also find it useful to define the combinations
\begin{equation}\label{eq:geodesic-sigma-z}
\sigma(x,y) := \cos \frac{\theta(x,y)}{\ell}\,,\quad z(x,y):=\frac{1+\sigma(x,y)}{2}\,,
\end{equation}
which take values $-1\leq\sigma\leq 1$ and $0\leq z\leq 1$.

\paragraph{Integration:} When integrating over the sphere, we will frequently make use of the shorthand notation
\begin{equation}
    \int_x:=\int_{S^D}\dd^Dx\,\sqrt{g(x)} ~, \qquad \int_{x,y}:=\int_x\int_y~.
\end{equation}
We will also denote the volume of the unit $D$-sphere by $V_D$ such that
\begin{equation}\label{eq:VD-definition}
    \int_x 1 = \ell^D V_D~, \qquad\qquad V_D=\frac{2\pi^{\frac{D+1}{2}}}{\Gamma\left(\frac{D+1}{2}\right)}\;. 
\end{equation}
The $D$-dimensional delta function $\delta^{(D)}_g(x,y)$ is the distribution defined implicitly through the integration law
\begin{equation}
     \int_y \delta_g^{(D)}(x,y)F(y)=F(x)~.
\end{equation}
In an explicit coordinate patch, this is related to the standard flat-space delta function by
\begin{equation} \label{eq:def-delta}
    \delta_g^{(D)}(x,y) = \frac{1}{\sqrt{g(x)}}\,\delta^{(D)}(x-y)~.
\end{equation}

When computing two-loop amplitudes, we frequently use the following integration identity. Let $f(x,y)$ be a scalar function depending only on the geodesic distance between $x$ and $y$. We can write
\begin{equation}
\begin{split}
\int_{x,y}f(x,y)&=\ell^D\frac{2\pi^{\frac{D+1}{2}}}{\Gamma\left(\frac{D+1}{2}\right)}\int_{x}f(x,0)\\
&=\ell^{2D-1}\frac{2^{D+1}\pi^{D}}{\Gamma(D)}\int_{0}^{\pi\ell}\mathrm{d}\theta\,\sin^{D-1}\left(\frac{\theta}{\ell}\right)f(\theta)\,,
\end{split}
\end{equation}
where we integrated over $y$ and the azimuthal angles of the $x$ integral, picking up the volumes of the $D$-sphere and $(D-1)$-sphere. We also used the Legendre duplication formula $\Gamma(\tfrac{D}{2})\Gamma(\tfrac{D+1}{2})=2^{1-D}\sqrt{\pi}\Gamma(D)$. For convenience, we list the integration measure in both the $\sigma$ and $z$ coordinates introduced in equation \eqref{eq:geodesic-sigma-z}:
\begin{equation}
\begin{split}
\int_{x,y}f(x,y)&=\ell^{2D}\frac{2^{D+1}\pi^{D}}{\Gamma(D)}\int_{-1}^{1}\mathrm{d}\sigma\,(1-\sigma^2)^{\frac{D-2}{2}}\,f(\sigma)\\
&=\frac{(4\pi\ell^2)^{D}}{\Gamma(D)}\int_{0}^{1}\mathrm{d}z\,(z(1-z))^{\frac{D-2}{2}}f(z)\,.
\end{split}
\end{equation}

\paragraph{Symmetrisation:} Our convention for symmetrising the indices of tensor fields is that we symmetrise each pair of indices independently and include compensating factors of $1/2$ per symmetrised pair. For example,
\begin{align}
    A_{(\mu\nu)(\rho'\sigma')}
    =
    \frac14\left(
    A_{\mu\nu\rho'\sigma'}
    +A_{\nu\mu\rho'\sigma'}
    +A_{\mu\nu\sigma'\rho'}
    +A_{\nu\mu\sigma'\rho'}
    \right)~.
\end{align}

\subsection{Spherical harmonics}\label{app:spherical-harmonics}

Here we will collect useful facts about spherical harmonics on $S^D$. These are the eigenfunctions of the Laplacian on the sphere with eigenvalues
\begin{equation}
\nabla^2Y_{La}=-\frac{L(L+D-1)}{\ell^2}Y_{La}\,.
\end{equation}
The labels $L=0,1,\ldots$ carry the information about the eigenvalues of $Y_{La}(x)$, while the label $a$ runs over different spherical harmonics with the same eigenvalue. For a given $L$, the degeneracy of the corresponding eigenvalue is
\begin{equation}\label{eq:spherical-harmonics-degeneracy}
d_L(D)=\frac{(2L+D-1)\Gamma(L+D-1)}{\Gamma(D)\Gamma(L+1)}\,.
\end{equation}
The spherical harmonics are normalised to be orthonormal with respect to the $L^2$ norm on $S^D$:
\begin{equation}\label{eq:spherical-harmonics-orthonormal}
\int_{x}Y_{La}(x)Y_{Mb}(x)=\ell^D\delta_{LM}\delta_{ab}\,.
\end{equation}
An identity which will be useful in the main text is
\begin{equation}
\sum_{a=1}^{d_L(D)}Y_{La}(x)^2=\frac{d_L(D)}{V_D}\,.
\end{equation}
This is proven by noting that the sum must be constant since it is invariant under $\text{SO}(D+1)$, and the normalisation is worked out using \eqref{eq:spherical-harmonics-orthonormal}.

\section{Free energy in flat space}\label{App:flat_space}

In this appendix, we evaluate the free energy $\Delta F$ in flat space. This will serve two purposes: to verify certain aspects of dimensional regularisation in position space, together with the point-splitting procedure; and to contrast with $\Delta F$ evaluated on $S^D$, which we discuss in Sec.\,\ref{sec:sphere-to-flat}. 

We start with a summary of standard results: graviton and ghost propagators on $\mathbb{R}^D$, both in position and momentum space, and the vertices in momentum space. We then discuss dimensional regularisation in momentum versus position space, working out all details for the scalar dumbbell diagram. In the last portion, we evaluate the remaining four diagrams in momentum space and discuss how to physically interpret $\Delta F$ by understanding possible renormalisation conditions one could impose.  

\subsection{Propagators on \texorpdfstring{$\mathbb{R}^D$}{RD}}

The construction of bitensors on $\mathbb{R}^D$ is very natural, and much simpler than on  $S^D$; still, here we will present it following the same principles as we did for the sphere in \cite{Bourne:TBC2} for ease of comparison. We consider two points $x,y \in \mathbb{R}^D$, with associated tangent spaces $T_x \mathbb{R}^D, T_y\mathbb{R}^D$. In flat space, these tangent spaces can of course be easily identified with each other under parallel transport along any curve between the points. Nonetheless we will denote the indices at $T_x\mathbb{R}^D$ by $\mu,\nu,\ldots$ and the indices at $T_y\mathbb{R}^D$ by $\mu',\nu',\ldots$ to distinguish them. As a further consequence of this notation, derivatives at $T_x \mathbb{R}^D$ notated by $\partial^\mu$ will implicitly be with respect to $x$, and those at $T_y \mathbb{R}^D$ notated $\partial^{\mu'}$ will be with respect to $y$.

We then seek a solution to the Green's function problem
\begin{equation}\label{eq:appFlatGEQ}
    D_{\mu\nu\rho\sigma}G^{\rho\sigma\lambda'\tau'}(x,y) = \Lambda_{\mu}^{\ (\lambda'}\Lambda_{\nu}^{\ \tau')}\delta^D(x-y)~,
\end{equation}
where all differential operators are implicitly acting on the $x$ coordinate. $\Lambda_{\nu}^{\ \sigma'}$ is the parallel propagator (the metric between $T_x\mathbb R^D$ and $T_y\mathbb R^D$ when the two tangent spaces are identified under parallel transport along the geodesic, in this case a flat metric).

Given the covariant nature of the Green's function problem, we expect to be able to write our answer in terms of only invariant bitensors, objects dependent on the two points $x,y$ which transform as tensors in the tangent spaces to those points. We can construct a very limited set of these:
\begin{itemize}
    \item $r=|x-y|$ is the invariant distance between the two points,
    \item $\hat r^\mu \equiv \partial^\mu r$ and $\hat r^{\mu'}\equiv \partial^{\mu'}r$ are the unit outward pointing vectors,
    \item $\delta^{\mu\nu}$ and $\delta^{\mu'\nu'}$ are the metric at $x$ and $y$ respectively,
    \item $\Lambda^{\mu\nu'}$ as defined above.
\end{itemize}
Note that on $\mathbb{R}^D$, effectively $\Lambda^{\mu\nu'}= \delta^{\mu\nu'}$. However, with these definitions, we have $\Lambda^{\mu\nu'}\hat r_{\nu'} = -\hat r^{\mu}$.
With these ingredients, we posit the generic ansatz for the graviton propagator as
\begin{multline}\label{eq:flat grav ansatz}
    G^{\rho\sigma\lambda'\tau'}(x,y) = G_0(r)\Lambda^{\rho(\lambda'}\Lambda^{\tau')\sigma}+ G_1(r)\hat{r}^{(\rho} \Lambda^{\sigma)(\lambda'} \hat{r}^{\tau')} \\+ G_2(r)\hat{r}^{\rho}\hat{r}^{\sigma}\hat{r}^{\lambda'}\hat{r}^{\tau'} + G_3(r)\delta^{\rho\sigma}\delta^{\lambda'\tau'}+ G_4(r)\left[\delta^{\rho\sigma} \hat{r}^{\lambda'}\hat{r}^{\tau'} + \hat{r}^{\rho}\hat{r}^{\sigma} \delta^{\lambda'\tau'} \right]~,
\end{multline}
with $G_{i}(r)$, $i=0,\ldots,4$, to be determined by solving \eqref{eq:appFlatGEQ}. In flat space we have the luxury of solving this through Fourier transform of the differential operator $D_{\mu\nu\rho\sigma}$,
\begin{multline}\label{eq:flat graviton operator}
    \tilde D_{\mu\nu\rho\sigma} = \Biggl[ \delta_{\mu(\rho}\delta_{\sigma)\nu} k^2 - \delta_{\mu\nu}\delta_{\rho\sigma} \left( 1-\frac{2}{\varepsilon^2\xi}\right) k^2 \\
    -2\left( 1-\frac{1}{\xi} \right) k_{(\sigma}\delta_{\rho)(\mu}k_{\nu)}  + \left( 1 - \frac{2}{\varepsilon\xi} \right) \left\{ \delta_{\mu\nu}k_{\rho} k_{\sigma} + \delta_{\rho\sigma}k_{\mu}k_{\nu} \right\} \Biggr]~,
\end{multline}
for which \eqref{eq:appFlatGEQ} admits the solution
\begin{multline}\label{eq:flat space coefficients-fourier}
    \tilde G^{\rho\sigma\lambda'\tau'} = \left( \Lambda^{\rho(\lambda'}\Lambda^{\tau')\sigma} - \frac{1}{D-2} \delta^{\rho\sigma}\delta^{\lambda'\tau'} \right)\frac{1}{k^2} + 2(\xi-1)\, k_{(\rho}\Lambda_{\sigma)(\lambda'}k_{\tau')}\frac{1}{k^4}\\
    +\frac{\varepsilon -2}{(D-2) (\varepsilon -1)}\left\{ \delta_{\lambda'\tau'}k_{\rho} k_{\sigma} + \delta_{\rho\sigma}k_{\lambda'}k_{\tau'} \right\} \frac{1}{k^4} \\+ \frac{(\varepsilon -2) (2 (D-3) \varepsilon +4-(D-2) (3 \varepsilon -2) \xi)}{2 (D-2) (\varepsilon -1)^2}\,k^{\rho}k^{\sigma}k^{\lambda'}k^{\tau'}\frac{1}{k^6}~.
\end{multline}
Inverting the Fourier transform, we infer the coefficients of the position space propagator:
\begin{equation}\label{eq:flat space coefficients}
\begin{aligned}
    G_0(r) =& \frac{1}{r^{D-2}} \frac{\Gamma \left(\frac{D}{2}-1\right)}{64\pi ^{\frac{D}{2}} (\varepsilon -1)^2}\frac{2 ((D-2) \xi  (\varepsilon  (5 \varepsilon -8)+4)+2 (\varepsilon -2) ((D-3) \varepsilon +2))}{D-2} ~,\\
    G_1(r) =& \frac{1}{r^{D-2}} \frac{\Gamma \left(\frac{D}{2}-1\right)}{64\pi ^{\frac{D}{2}} (\varepsilon -1)^2} 4 \left(D (\varepsilon  ((\xi -2) \varepsilon +4)-4)-2 (\xi -1) \varepsilon ^2\right)~, \\
    G_2(r) =& \frac{1}{r^{D-2}} \frac{\Gamma \left(\frac{D}{2}-1\right)}{64\pi ^{\frac{D}{2}} (\varepsilon -1)^2} (-D) (\varepsilon -2) ((D-2) \xi  (3 \varepsilon -2)-2 (D-3) \varepsilon -4) ~,\\
    G_3(r) =& \frac{1}{r^{D-2}} \frac{\Gamma \left(\frac{D}{2}-1\right)}{64\pi ^{\frac{D}{2}} (\varepsilon -1)^2} \frac{-(D-2) \xi  (\varepsilon -2) (3 \varepsilon -2)+2 D (\varepsilon -2) \varepsilon -6 \varepsilon ^2+8}{D-2} ~,\\
    G_4(r) =& \frac{1}{r^{D-2}} \frac{\Gamma \left(\frac{D}{2}-1\right)}{64\pi ^{\frac{D}{2}} (\varepsilon -1)^2} (\varepsilon -2) ((D-2) \xi  (3 \varepsilon -2)-2 (D+1) \varepsilon +4)~.
\end{aligned}
\end{equation}
By similar methods, we solve the ghost propagator's Green's function problem
\begin{equation}\label{eq:appFlatGhEQ}
    \left[ -\delta_{\mu\nu} \nabla^2 - \left(1-\frac{2}{\varepsilon}\right) \partial_\mu\partial_\nu \right]G^{\nu\rho'}(x,y) = \Lambda_\mu^{\ \rho'}\delta^D(x-y)~.
\end{equation}
In Fourier space we have
\begin{equation}\label{eq:appFlatghFourier}
    \tilde G^{\nu\rho'} = \frac{1}{k^2}\Lambda^{\nu\rho'} - \frac{\varepsilon-2}{\varepsilon-1}\frac{1}{2k^4}k^\nu k^{\rho'}~,
\end{equation}
and subsequently in position space,
\begin{equation}\label{eq:appflat_ghost}
    G^{\nu\rho'}(r) = \frac{\Gamma\left(\frac{D}{2}-1\right)}{16\pi^{\frac{D}{2}}}\left[ \frac{3\varepsilon-2}{\varepsilon-1}\Lambda^{\nu\rho'} - (D-2)\frac{\varepsilon-2}{\varepsilon-1}r^\nu r^{\rho'} \right]\frac{1}{r^{D-2}}~.
\end{equation}
Lastly, the scalar Green's function problem 
\begin{equation}\label{eq:appFlatSEQ}
    \left(-\nabla^2+m^2\right)G(x,y)=\delta^D(x-y)
\end{equation}
admits the well-known solutions in momentum space
\begin{equation}
    \tilde  G(k)=\frac{1}{k^2+m^2}~,
\end{equation}
and in position space
\begin{equation}\label{eq:appFlatPSscalarG}
    G(r)=\frac{1}{(2\pi)^{D/2}}\left(\frac{m}{r}\right)^{\frac D2-1}K_{\frac D2-1}(mr)~.
\end{equation}

\subsection{Interaction vertices on \texorpdfstring{$\mathbb{R}^D$}{RD}}
The interaction vertices on $\bbR^D$ mirror the discussion found in Sec.\,\ref{sec:QGasEFT}, namely \eqref{eq:ghost-int}, \eqref{eq:grav-int}, and \eqref{eq:kg-interactions}, with suitable replacements of $\nabla_\mu\rightarrow \pa_\mu$ and $g_{\mu\nu}\rightarrow\delta_{\mu\nu}$. 
It will be useful in what follows to express these interaction vertices in momentum space as
\begin{equation}
\begin{split}
    S^{(1)}_\text{KG}=&\int_{k_1,k_2}\tilde \phi(k_1)\tilde\phi(k_2)\tilde h_{\mu\nu}(-k_1-k_2)\left(\tilde V_\text{KG}^{(1)}\right)^{\mu\nu}(k_1,k_2)~,\\
    S^{(1)}_\text{gh}=&\int_{k_1,k_2}\tilde b^{\alpha}(k_1)\tilde c^{\beta}(k_2)\tilde h_{\mu\nu}(-k_1-k_2)\left(\tilde V_\text{gh}^{(1)}\right)^{\mu\nu}_{\alpha\beta}(k_1,k_2)~,\\
    S^{(1)}_\text{grav}=&\int_{k_1,k_2}\tilde h_{\mu_1\nu_1}(k_1)\tilde h_{\mu_2\nu_2}(k_2)\tilde h_{\mu_3\nu_3}(-k_1-k_2)\left(\tilde V_\text{grav}^{(1)}\right)^{\mu_1\nu_1,\mu_2\nu_2,\mu_3\nu_3}(k_1,k_2)~,\\
    S^{(2)}_\text{KG}=&\int_{k_1,k_2,k_3}\tilde\phi(k_1)\tilde\phi(k_2)\tilde h_{\mu_1\nu_1}(k_3)\tilde h_{\mu_2\nu_2}(-k_1-k_2-k_3)\left(\tilde V_\text{KG}^{(2)}\right)^{\mu_1\nu_1,\mu_2\nu_2}(k_1,k_2,k_3)~,
\end{split}
\end{equation}
where we introduced the shorthand $\int_{k_1,\ldots, k_n}=\int\prod_{i=1}^n\frac{\dd^Dk_i}{(2\pi)^D}$ and the explicit interaction vertices are given by 
\begingroup\allowdisplaybreaks
\begin{align}\label{eq:FSMvertices}
    \Vssg:&\;\left(\tilde V_\text{KG}^{(1)}\right)^{\mu\nu}(k_1,k_2)=-\frac{1}{4}\Bigl[\delta^{\mu\nu}\left(k_1\cdot k_2-m^2\right)-2k_1^{(\mu}k_2^{\nu)}\Bigr]~,\nn\\
    \Vghghg:&\;\left(\tilde V_\text{gh}^{(1)}\right)^{\mu\nu}_{\alpha\beta}(k_1,k_2)=-\Bigl[\delta^{(\mu}_\alpha k_1^{\nu)}(k_1+k_2)_\beta-\delta^{(\mu}_\beta \delta^{\nu)}_\alpha(k_1\cdot k_2)-\delta^{(\mu}_\beta k_1^{\nu)} k_{2\alpha}\nn\\*
    &\qquad\qquad\qquad\qquad\qquad-\frac{1}{\varepsilon}\delta^{\mu\nu}k_{1\alpha}(k_1+k_2)_\beta+\frac{2}{\varepsilon}\delta^{(\mu}_\beta k_2^
    {\nu)}k_{1\alpha} \Bigr]~,\nn\\
    \Vggg:&\;\left(\tilde V_\text{grav}^{(1)}\right)^{\mu_1\nu_1,\mu_2\nu_2,\mu_3\nu_3}(k_1,k_2)=\frac{1}{6}(2\delta^{\mu_1\gamma}\delta^{\nu_1\delta}-\delta^{\mu_1\nu_1}\delta^{\gamma\delta})\left(\frac{\delta\tilde C^{\alpha}_{\beta\gamma}}{\delta\tilde h_{\mu_2\nu_2}}\frac{\delta\tilde C^{\beta}_{\alpha\delta}}{\delta\tilde h_{\mu_3\nu_3}}-\frac{\delta\tilde C^{\alpha}_{\delta\gamma}}{\delta\tilde h_{\mu_2\nu_2}}\frac{\delta\tilde C^{\beta}_{\alpha\beta}}{\delta\tilde h_{\mu_3\nu_3}}\right)\nn\\*
    &\qquad\qquad\qquad\qquad\qquad+\frac{1}{3}\delta^{\gamma\delta}\left(\delta^{\mu_1\alpha}\frac{\delta\tilde C^{\nu_1}_{\gamma\beta}}{\delta\tilde h_{\mu_2\nu_2}}\frac{\delta\tilde C^{\beta}_{\alpha\delta}}{\delta\tilde h_{\mu_3\nu_3}}+\delta^{\mu_1\beta}\frac{\delta\tilde C^{\alpha}_{\gamma\beta}}{\delta\tilde h_{\mu_2\nu_2}}\frac{\delta\tilde C^{\nu_1}_{\alpha\delta}}{\delta\tilde h_{\mu_3\nu_3}}\right.\nn\\*
    &\qquad\qquad\qquad\qquad\qquad\qquad\qquad\qquad \left.-\delta^{\mu_1\alpha}\frac{\delta\tilde C^{\nu_1}_{\gamma\delta}}{\delta\tilde h_{\mu_2\nu_2}}\frac{\delta\tilde C^{\beta}{\alpha\beta}}{\delta\tilde h_{\mu_3\nu_3}}-\delta^{\mu_1\beta}\frac{\delta\tilde C^{\alpha}_{\gamma\delta}}{\delta\tilde h_{\mu_2\nu_2}}\frac{\delta\tilde C^{\nu_1}_{\alpha\beta}}{\delta\tilde h_{\mu_3\nu_3}}\right)\nn\\*
    &\qquad\qquad\qquad\qquad\qquad+\text{perms.  of }(\mu_i,\nu_i)~,\nn\\
    \Vssgg:&\;\left(\tilde V_\text{KG}^{(2)}\right)^{\mu_1\nu_1,\mu_2\nu_2}(k_1,k_2,k_3)=\frac{1}{16}\Bigl[\left(\delta^{\mu_1\nu_1}\delta^{\mu_2\nu_2}-\delta^{\mu_1\mu_2}\delta^{\nu_1\nu_2}-\delta^{\mu_1\nu_2}\delta^{\mu_2\nu_1}\right)(m^2-k_1\cdot k_2)\nn\\*
    &\qquad\qquad\qquad\qquad\qquad+2\delta^{\mu_1\nu_1}k_1^{(\mu_2}k_2^{\nu_2)}+2\delta^{\mu_2\nu_2}k_1^{(\mu_1}k_2^{\nu_1)}-2\delta^{\mu_1\mu_2}k_1^{(\nu_1}k_2^{\nu_2)}\nn\\*
    &\qquad\qquad\qquad\qquad\qquad-2\delta^{\nu_1\nu_2}k_1^{(\mu_1}k_2^{\mu_2)}-2\delta^{\mu_1\nu_2}k_1^{(\nu_1}k_2^{\mu_2)}-2\delta^{\nu_1\mu_2}k_1^{(\mu_1}k_2^{\nu_2)}\Bigr]~,
\end{align}\endgroup
and 
\begin{equation}
    \frac{\delta\tilde C^{\alpha}_{\beta\gamma}}{\delta \tilde h_{\mu\nu}(k)}=\frac{i}{2}\left(k_\gamma\delta^\mu_{\beta}\delta^{\alpha \nu}+k_\beta\delta^\mu_{\gamma}\delta^{\alpha\nu}-k^\alpha\delta^\mu_{\gamma}\delta^\nu_{\beta}\right)~.
\end{equation}

\subsection{Two-loop diagrams}
The diagrams contributing to the two-loop binding energy are the same diagrams depicted in \eqref{eq:2loopdiags}. As position space expressions, they are
\begingroup\allowdisplaybreaks
\begin{align}
    \bigtheta=&\frac{1}{16}
    \int_{x,y}G_{\mu\nu\rho'\sigma'}(x,y)\left\lbrack\left(4\pa^\mu\pa^{\rho'}G(x,y)\pa^\nu\pa^{\sigma'}G(x,y)-2\delta^{\mu\nu}\pa_\alpha\pa^{\rho'}G(x,y)\pa^{\alpha}\pa^{\sigma'}G(x,y)\right.\right.\nonumber\\*
    &\qquad\qquad\left.- 2\delta^{\rho'\sigma'}\pa^{\mu}\pa_{\alpha'}G(x,y)\pa^{\nu}\pa^{\alpha'}G(x,y)+\delta^{\mu\nu}\delta^{\rho'\sigma'}\pa_\alpha\pa_{\beta'}G(x,y)\pa^{\alpha}\pa^{\beta'}G(x,y)\right)\nonumber\\*
    &\qquad\qquad +m^2\left(\delta^{\mu\nu}\delta^{\rho'\sigma'}\pa_\alpha G(x,y)\pa^\alpha G(x,y)+\delta^{\mu\nu}\delta^{\rho'\sigma'}\pa_{\alpha'}G(x,y)\pa^{\alpha'}G(x,y)\right.\nonumber\\*
    &\qquad\qquad\qquad\qquad\left.- 2\delta^{\mu\nu}\pa^{\rho'}G(x,y)\pa^{\sigma'}G(x,y)-2\delta^{\rho'\sigma'}\pa^\mu G(x,y)\pa^\nu G(x,y)\right)\nonumber\\*
    &\qquad\qquad\left.+ m^4\delta^{\mu\nu}\delta^{\rho'\sigma'}G(x,y)^2\right\rbrack_\dr~,\label{eq:thetaFPS}\\
    \bigfigeight=&\-\frac{1}{16}\int_x\left(2{G_{\mu\nu}}^{\mu\nu}(x,x)-{{{G^\mu}_\mu}^\nu}_\nu(x,x)\right)\left((\pa_\rho\pa^\rho G) (x,x)-m^2 G(x,x)\right)\Big|_\dr\nonumber\\*
    &\qquad-\frac{1}{4}\int_x\left({{G^\alpha}_\alpha}^{\mu\nu}(x,x)-2{{G^\mu}_\rho}^{\rho\nu}(x,x)\right)(\pa_\mu\pa_\nu G)(x,x)\Big|_\dr~,\label{eq:figeightFPS}\\
    \bigdumbscalar =&\frac{1}{8}\int_{x,y}\Braket{T^\phi_{\mu\nu}(x)}_{0,\dr}G^{\mu\nu\rho'\sigma'}(x,y)\Braket{T^\phi_{\rho'\sigma'}(y)}_{0,\dr}~,\label{eq:dumbscalarFPS}\\
    \bigdumbghost =&\frac{1}{4}\int_{x,y}\Braket{T^\phi_{\mu\nu}(x)}_{0,\dr}G^{\mu\nu\rho'\sigma'}(x,y)\Braket{T^\text{gh}_{\rho'\sigma'}(y)}_{0,\dr}\label{eq:dumbghostFPS}\\
    \bigdumbgrav =&\frac{1}{4}\int_{x,y}\Braket{T^\phi_{\mu\nu}(x)}_{0,\dr}G^{\mu\nu\rho'\sigma'}(x,y)\Braket{T^h_{\rho'\sigma'}(y)}_{0,\dr}\label{eq:dumbgravFPS}\\
\end{align}\endgroup
where we recall
\begin{align}
    T^\phi_{\mu\nu}(x)=-2\frac{\delta S^{(1)}_\text{KG}}{\delta h^{\mu\nu}(x)}~,\qquad
    T^h_{\mu\nu}(x)=-2\frac{\delta S^{(1)}_\text{grav}}{\delta h^{\mu\nu}(x)}~,\qquad
    T^\text{gh}_{\mu\nu}(x)=-2\frac{\delta S^{(1)}_\text{gh}}{\delta h^{\mu\nu}(x)}~.
\end{align}
are stress tensors of the scalar, linearised graviton, and the ghosts, respectively. The subscript ``$\dr$'' in the above expressions indicates that they have been regulated through a combination of point splitting and dimensional regularisation as discussed in Sec.\,\ref{sec:dim-reg}. For the flat background, we can directly regulate these divergences in momentum space. Let us take a moment to highlight and contrast some of the important features in both approaches.\footnote{It is worth mentioning that the majority of highlights and contrasts of the implementation of these rules are not specific to gravity. A simple toy model that illustrates many aspects of the subsequent discussion is a theory with two massive scalars $\phi_{1,2}$, with $m_{1,2}^2>0$, coupled via a derivative interaction, such as $g \phi_1 (\partial \phi_2)^2$.}

\subsection{Dimensional regularisation in momentum vs. position space}\label{app:dim-reg-mom-position}

The two key simplifying aspects of dimensional regularisation in momentum space are (i) the analytic continuation of spacetime dimension into a region where momentum integrals converge, and (ii) the vanishing of scaleless integrals (that is, integrals over a momentum variable with no other scale included). The first aspect is implied by the name, but let us take a moment to discuss the second aspect and compare to a similar statement in position space. Consider the following integral
\begin{equation}
    I^{\mu_1\ldots \mu_s}=\int\frac{\dd^Dk}{(2\pi)^D}k^pk^{\mu_1}\ldots k^{\mu_s}=\Sigma^{\mu_1\ldots\mu_s}\frac{V_{D-1}}{(2\pi)^D}\int_0^\infty \dd k\,k^{D-1+p+s}~,
\end{equation}
where due to rotational symmetry $\Sigma^{\mu_1\ldots\mu_s}$ is proportional to the completely symmetric tensor constructed out of $\delta^{\mu\nu}$. This integral is either UV or IR divergent depending on $D$. Its regions of convergence do not overlap: it converges in the IR for ${\rm Re}(D)>-p-s$, and it converges in the UV for ${\rm Re}(D)<-p-s$. However, by splitting the integral at a shared cutoff, $\mathsf{K}$, each piece of the integral can be evaluated in its respective convergence region and then analytically continued. The result is a cancellation:
\begin{align}\label{eq:scalelesssplit}
     I^{\mu_1\ldots \mu_s}\Big|_\dr\coloneqq&\Sigma^{\mu_1\ldots\mu_s}\frac{V_{D-1}}{(2\pi)^D}\left\lbrack\int_0^\mathsf{K} \dd k\,k^{D-1+p+s}\Big|_{{\rm Re}(D)>-p-s}+\int_\mathsf{K}^\infty \dd k\,k^{D-1+p+s}\Big|_{{\rm Re}(D)<-p-s}\right\rbrack_\dr\nonumber\\
     =&\Sigma^{\mu_1\ldots\mu_s}\frac{V_{D-1}}{(2\pi)^D}\left\lbrack\frac{\mathsf{K}^{d+p+s}}{d+p+s}-\frac{\mathsf{K}^{d+p+s}}{d+p+s}\right\rbrack=0~.
\end{align}
The vanishing of scaleless integrals is a central facet of simplifying loop integrals in dimensional regularisation, so much so that many loop algebra programs, such as FeynCalc \cite{Mertig:1990an,Shtabovenko:2023idz} (utilised in this paper), implement it automatically. Here we illustrate it explicitly to highlight implicit `rules' of dimensional regularisation that are part of the definition of how we regulate the theory. First is the separate regulation of multiplicative subdiagrams: while the splitting of $I^{\mu_1\ldots\mu_s}$ might seem natural for analytic continuation in $D$, $I^{\mu_1\ldots\mu_s}$ might arise as a subdiagram multiplying another loop integral with its own convergence region in $D$:
\eq{
    I_\text{total}^{\mu_1\ldots\mu_s}=I_\text{external}I^{\mu_1\ldots \mu_s}~.
}
Because $I^{\mu_1\ldots \mu_s}$ is split into mutually exclusive regions of convergence, there is a possibility that there will be a cross-term where the product has no shared convergence region in $D$. By setting $I^{\mu_1\ldots\mu_s}\coloneqq0$, dimensional regularisation dictates that subdiagrams are regulated separately. The second implicit rule is that of rotational symmetry: this is obvious in momentum space but becomes a genuine assumption in position space. 

We can illustrate the implementation of both of these implicit `rules' in the evaluation of the scalar-scalar dumbbell diagram, \eqref{eq:dumbscalarFPS}:
\eq{
    \bigdumbscalar =&\frac{1}{8}\int_{x,y}T_{\phi;\mu\nu}(x)G^{\mu\nu\rho'\sigma'}(x,y)T_{\phi;\rho'\sigma'}(y)\nonumber\\
    =&\frac{\mathbb V_D}{8}\left(\int\frac{\dd ^Dk}{(2\pi)^D}\frac{k_\mu k_\nu-\frac{1}{2}\delta_{\mu\nu}\left(k^2+m^2\right)}{k^2+m^2}\right)\tilde G^{\mu\nu\rho'\sigma'}(0)\nonumber\\
    &\qquad\qquad\times\left(\int\frac{\dd ^Dk}{(2\pi)^D}\frac{k_{\rho'} k_{\sigma'}-\frac{1}{2}\delta_{\rho'\sigma'}\left(k^2+m^2\right)}{k^2+m^2}\right)~,
}
where in the second line we used the momentum space Feynman rules directly and $\mathbb V_D$ is the spacetime volume of $\mathbb R_D$. We see that the integrals in the parentheses (the stress-tensor one-point functions) can be simplified by spherical symmetry and dropping scaleless integrals:
\beq\label{eq:flatSTintegral}
    \int\frac{\dd ^Dk}{(2\pi)^D}\frac{k_\mu k_\nu-\frac{1}{2}\delta_{\mu\nu}\left(k^2+m^2\right)}{k^2+m^2}\Big|_\dr\!=\!\delta_{\mu\nu}\int\frac{\dd^D k}{(2\pi)^D}\frac{\left(\frac{2-D}{2D}\right)(k^2+m^2)-\frac{m^2}{D}}{k^2+m^2}\Big|_\dr\!\coloneqq\!-\frac{m^2}{D}\delta_{\mu\nu}A_0(m^2)~,
\eeq
where
\beq\label{eq:appA0int}
    A_0(m^2)=\int\frac{\dd^Dk}{(2\pi)^D}\frac{1}{k^2+m^2}\Big|_\dr=\frac{1}{(4\pi)^{D/2}}\Gamma\left(\frac{2-D}{2}\right)(m^2)^{\frac{D-2}{2}}
\eeq
is evaluated for ${\rm Re}(D)<2$ and analytically continued. Dropping a scaleless integral formally requires the splitting \eqref{eq:scalelesssplit} and so in the multiplication of the two dumbbell heads there are cross terms with non-overlapping regions of convergence. Nevertheless, we will take as part of the definition of our regularisation scheme that \eqref{eq:flatSTintegral} defines the stress-tensor one-point function:
\beq
    \Braket{T^\phi_{\mu\nu}(x)}_{0,\dr}=-\frac{(m^2)^{D/2}}{D(4\pi)^{D/2}}\Gamma\left(1-\frac{D}{2}\right)\delta_{\mu\nu}~.
\eeq
This subtlety sits on top of the additional subtlety that the graviton propagator at zero momentum is IR divergent. One method to handle this IR divergence is to give the graviton propagator a fictitious ``mass,'' inversely proportional to an IR length scale, $L_\text{IR}$:
\begin{multline}\label{eq:Ggrav fict-fourier}
    \tilde G^{\rho\sigma\lambda'\tau'}_\text{IR}(k) = \left( \Lambda^{\rho(\lambda'}\Lambda^{\tau')\sigma} - \frac{1}{D-2} \delta^{\rho\sigma}\delta^{\lambda'\tau'} \right)\frac{1}{k^2+L^{-2}_\text{IR}} + 2(\xi-1)\, k_{(\rho}\Lambda_{\sigma)(\lambda'}k_{\tau')}\frac{1}{(k^2+L^{-2}_\text{IR})^2}\\
    +\frac{\varepsilon -2}{(D-2) (\varepsilon -1)}\left\{ \delta_{\lambda'\tau'}k_{\rho} k_{\sigma} + \delta_{\rho\sigma}k_{\lambda'}k_{\tau'} \right\} \frac{1}{(k^2+L^{-2}_\text{IR})^2} \\+ \frac{(\varepsilon -2) (2 (D-3) \varepsilon +4-(D-2) (3 \varepsilon -2) \xi)}{2 (D-2) (\varepsilon -1)^2}\,k^{\rho}k^{\sigma}k^{\lambda'}k^{\tau'}\frac{1}{(k^2+L^{-2}_\text{IR})^3}~.
\end{multline}
Note that this explicitly breaks the gauge invariance of the diagram under diffeomorphisms. Thus, the subsequent diagram is not guaranteed to be independent of gauge-fixing parameters. Nevertheless, we find that the result for the scalar-scalar dumbbell evaluated using momentum space dimensional regularisation is independent of gauge-fixing and given by
\eq{
    \bigdumbscalar =\frac{\mathbb V_D(D-1)L_\text{IR}^2m^{2D}}{8D(D-2)}\frac{\Gamma\left(1-\frac{D}{2}\right)^2}{(4\pi)^D}~.
}
We will return to the question of regulating the IR divergence and gauge-invariance shortly when we try to regulate this diagram in position space. 

We can now repeat this computation in position space directly to see how the different elements (contact and IR divergences, conflicts in regions of convergence) arise in the dimensional regularisation in this setting. We consider first the scalar stress tensor one-point functions which we regularise using a point-splitting procedure as in Sec.\,\ref{sec:dim-reg}:
\eq{
    \Braket{T^\phi_{\mu\nu}(x)}_{0,\dr}=\lim_{y\rightarrow x}\left[\Braket{\pa_\mu\phi(x)\pa_\nu\phi(y)}_0-\frac{1}{2}\delta_{\mu\nu}\left(\Braket{\pa\phi(x)\cdot\pa\phi(y)}_0+m^2\Braket{\phi(x)\phi(y)}_0\right)\right]_\dr~.
}
We note that the scalar Green's function only depends on the invariant distance $r=|x-y|$ and satisfies
\beq
    -G''(r)-\frac{D-1}{r}G'(r)+m^2 G(r)=\delta^D(r)~.
\eeq
Using this fact, we see that $T_{\phi;\mu\nu}(x)$ can be simplified to 
\beq
    \Braket{T^\phi_{\mu\nu}(x)}_{0,\dr}=\lim_{r\rightarrow 0}\left\lbrack\frac{1}{r}\left(D\,\hat r_\mu \hat r_\nu-\delta_{\mu\nu}\right)G'(r)-\hat r_\mu\hat r_\nu\,m^2\,G(r)+\left(\hat r_\mu\hat r_\nu-\frac{1}{2}\delta_{\mu\nu}\right)\delta^D(r)\right\rbrack_\dr~.
\eeq
 We notice three immediate features of this coincident limit. Firstly, it is independent of the position, $x$. This will be the source of the IR divergence in the dumbbell diagram coming from the unrestricted integration over the graviton propagator: $\int_{x,y}G_{\mu\nu;\rho'\sigma'}(x,y)$. Secondly, it depends on the angle of approach, $\hat r_\mu$. Thus, the assumption of rotational symmetry, automatically incorporated into dimensional regularisation in momentum space, cannot be taken for granted in position space. Thirdly, there is a contact singularity of the form $\delta^D(0)$.

\begin{figure}[t]
\center
\begin{tikzpicture}
    \draw[very thick,black] (0,0) circle (2);
    \draw[thick,black,dashed] (0,0) circle (1);
    \draw[very thick,black,fill=black] (0,0) circle (.05);
    \node[black,above] at (0,0) {$\mc O(x)$};
    \node[black,right] at (2,0) {$\int\frac{\dd^{D-1}\Omega}{V_{D-1}}\mc O(r,\Omega)$};
    \draw[very thick, blue,-stealth] (-1.9,0) -> (-1.1,0);
    \draw[very thick, blue,-stealth] (1.9,0) -> (1.1,0);
    \draw[very thick, blue,-stealth] (0,-1.9) -> (0,-1.1);
    \draw[very thick, blue,-stealth] (0,1.9) -> (0,1.1);
\end{tikzpicture}
\caption{A symmetric point-splitting where the location of the second operator is smeared over an $S^{D-1}$ surrounding the first and whose radius is shrunk to zero.}\label{fig:appsymmPS}
\end{figure}
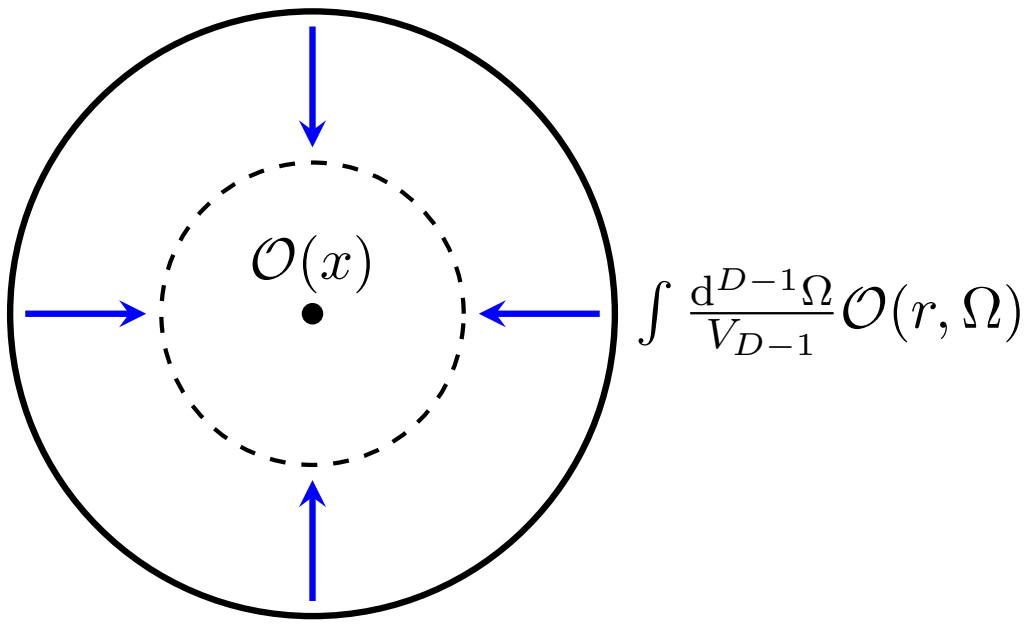

We can address the second issue by redefining our point-splitting procedure to a symmetric splitting, as depicted in Fig.\,\ref{fig:appsymmPS}, namely:
\beq
    \Braket{\mc O^2(x)}_{0,\dr}\coloneqq\lim_{|y-x|\rightarrow 0}\int_{S^{D-1}}\frac{\dd^{D-1}\Omega_{y-x}}{V_{D-1}}\Braket{\mc O(x)\mc O(y)}_0\Big|_{\dr}~,
\eeq
where $\dd^{D-1}\Omega$ is the angular integration over the direction of $\hat r$. 
This restores spherical symmetry to the point-split stress tensor:
\beq
    \Braket{T^\phi_{\mu\nu}(x)}_{0,\dr}=\lim_{r\rightarrow 0}\left\lbrack -\frac{m^2}{D}G(r)-\frac{D-2}{2D}\delta^D(r)\right\rbrack_\dr\,\delta_{\mu\nu}~.
\eeq
We now recognise the contact divergence, $\delta^D(0)$, as precisely the scale-less integral, with the same coefficient, that was dropped from \eqref{eq:flatSTintegral}. Thus momentum space dimensional regularisation is equivalent to regularising contact divergences to zero in position space:
\beq
    \delta^D(0)\Big|_\dr=0~.
\eeq
Again, this regularisation scheme utilises both domains of ${\rm Re}(D)>0$ and ${\rm Re}(D)<0$ before analytically continuing. Lastly, we need to regularise and evaluate $G(0)$, which is also formally divergent. Using the short-distance expansion of the Bessel function, 
\beq
    G(r)=\frac{(m^2)^{D/2-1}}{(4\pi)^{D/2}}\Gamma\left(1-\frac{D}{2}\right)\left(1+O(mr)\right)+\frac{2r^{2-D}}{(4\pi)^{D/2}}\Gamma\left(\frac{D}{2}-1\right)\left(1+O(mr)\right)
\eeq
we see that $G(0)$ has a well-defined finite value in ${\rm Re}(D)<2$:
\beq
    G(0)\Big|_\dr=\frac{(m^2)^{D/2-1}}{(4\pi)^{D/2}}\Gamma\left(1-\frac{D}{2}\right)~,\qquad\qquad {\rm Re}(D)<2~.
\eeq
Note that this was precisely the same region of convergence for the momentum space integral $A_0(m^2)$, \eqref{eq:appA0int}. As a result we can assign $\Braket{T^\phi_{\mu\nu}(x)}_{0,\dr}$ the regularised value
\beq\label{eq:scalarTreg}
    \Braket{T^\phi_{\mu\nu}(x)}_\text{0,\dr}=-\frac{1}{D}\frac{(m^2)^{D/2}}{(4\pi)^{D/2}}\Gamma\left(\frac{2-D}{2}\right)\delta_{\mu\nu}~.
\eeq

We now address the IR divergence in the graviton exchange and ask whether it can be regulated while preserving gauge independence. For instance, we could proceed by imposing a hardwall radial cutoff:
\eq{\label{eq:G-int-flat}
    \int_{x,y}\delta_{\mu\nu}G^{\mu\nu\rho'\sigma'}(x,y)\delta_{\rho'\sigma'}=\mathbb{V}_DV_{D-1}\int_0^{L_{IR}}\dd r\,r^{D-1}\delta_{\mu\nu}G^{\mu\nu\rho'\sigma'}(r)\delta_{\rho'\sigma'}~.
}
However, using the explicit tensor structures \eqref{eq:flat grav ansatz} with coefficient functions \eqref{eq:flat space coefficients}, this is easily evaluated as
\eq{
\int_{x,y}^{L_{IR}}\delta_{\mu\nu}G^{\mu\nu\rho'\sigma'}(x,y)\delta_{\rho'\sigma'}=\frac{\mathbb{V}_D V_{D-1}L_{IR}^2\Gamma\left(\frac{D}{2}-1\right)}{64\pi^{D/2}(\varepsilon-1)^2}\Big[&D^3\left(4\xi+\varepsilon(\xi(5\varepsilon-8)+\varepsilon-2)\right)+8\varepsilon^2(\xi-1)\nonumber\\&+4D\left(12+\varepsilon(7\varepsilon-16)\right)+6D(\varepsilon-2)(3\varepsilon-2)\xi\nonumber\\
&-D^2\left(20(\xi+1)-8\varepsilon(5\xi+4)+3\varepsilon^2(7\xi+5)\right)\Big]~.
}
This gauge dependence is not surprising: a hardwall radial cutoff explicitly breaks diffeomorphism invariance due to long-wavelength gauge transformations which act on this boundary. Presumably one needs to include the contribution from long-wavelength, external gravitons anchored to this hardwall to restore gauge invariance to the dumbbell. However, in this paper we can take a much more practical approach: an intrinsically IR-finite gauge-invariant prescription for evaluating \eqref{eq:G-int-flat} is to put the theory on a compact space and investigate it at large radius. In fact, we have already performed this calculation in Sec.\,\ref{sec:2-loop}, directly in position space, by putting the theory on a sphere. There it was found that the dumbbell diagram is gauge-invariant by itself (as opposed to the remaining two-loop diagrams which need to be summed to restore gauge invariance). Thus the large radius limit, $\ell\rightarrow L_{IR}\gg 1$, of \eqref{eq:scalarDBresult} gives us a gauge-invariant position space regularisation of the flat-space IR divergence:
\eq{\label{eq:dumbbell-non-zero}
\bigdumbscalar=\frac{\mathbb V_D\,L_{IR}^2m^{2D}}{8 D(D-1)(D-2)}\frac{\Gamma\left(1-\frac{D}{2}\right)^2}{(4\pi)^D}~.
}
Here we have regarded $\ell^DV_D\rightarrow \mathbb{V}_D$ in the large radius limit. In Sec.\,\ref{sec:sphere-to-flat}, we discuss the flat space limit of our $S^D$ results and contrast with the results here.

\subsection{Evaluating the remaining diagrams}
Above we evaluated the scalar-scalar dumbbell diagram explicitly in both position space and momentum space for the sake of comparing and clarifying dimensional regularisation schemes. For the remaining diagrams, we will evaluate them directly in momentum space. In this case, it is easy to see that both the scalar-ghost and the scalar-graviton dumbbells vanish in our dimensional regularisation scheme:
\eq{
\bigdumbghost
=&0\nonumber\\
\bigdumbgrav
=&0~,
}
precisely because the graviton and ghost dumbbell heads involve scaleless integrals which are regularised to vanish according to our rules of dimensional regularisation:
\eq{\label{eq:appflat-ghost-grav-dumbbell-heads}
&\int_{k_2}\left(\tilde V^{(1)}_\text{ghost}\right)^{\rho'\sigma'}_{\alpha\beta}(k_2,-k_2)\tilde G^{\alpha\beta}(k_2)\Big|_\dr=0\nonumber\\
&\int_{k_2}\left(\tilde V^{(1)}_\text{grav}\right)^{\rho'\sigma'\alpha\beta\gamma\delta}(k_2,-k_2)\tilde G_{\alpha\beta\gamma\delta}(k_2)\Big|_\dr=0~,
}
as can be checked from the explicit expressions for the vertices, \eqref{eq:FSMvertices}, and the propagators, \eqref{eq:appFlatghFourier} and \eqref{eq:flat space coefficients-fourier}.

Similarly, the figure-eight diagram also vanishes in our dimensional regularisation scheme
\eq{
\bigfigeight=&\int_{k_1,k_2}\tilde G(k_1)\left(\tilde V^{(2)}_\text{KG}\right)^{\mu_1\nu_1,\mu_2\nu_2}(k_1,-k_1,k_2)\tilde G_{\mu_1\nu_1\mu_2\nu_2}(k_2)\Big|_\dr=0~,
}
because, despite the vertex involving a scale, $m^2$, it is independent of the outgoing graviton momentum, resulting in the scaleless integral
\beq\label{eq:FSFourierintgravpropiszero}
    \int_{k_2}\tilde G_{\mu_1\nu_1\mu_2\nu_2}(k_2)\Big|_\dr=0~.
\eeq
As a result, the only non-trivial integral to evaluate, apart from the scalar-scalar dumbbell, is the theta diagram:
\eq{
\bigtheta=&\int_{k_1,k_2}\tilde G(k_1)\tilde G(k_2)\left(\tilde V^{(1)}_\text{KG}\right)^{\mu_1\nu_1}(k_1,k_2)\left(\tilde V^{(1)}_\text{KG}\right)^{\mu_2\nu_2}(-k_1,-k_2)\tilde G_{\mu_1\nu_1\mu_2\nu_2}(k_1+k_2)\Big|_\dr~.
}
Performing all of the tensor contractions and reducing the momentum space integrals\footnote{This can be efficiently done in a computer algebra system. For this paper we utilised FeynCalc \cite{Mertig:1990an,Shtabovenko:2023idz}.} first upon $k_2$ we can express this diagram as
\eq{\label{eq:appFSThetaMomSimp}
\bigtheta=-\frac{1}{128(D-2)(\varepsilon-1)^2}\int_{k_1}\frac{1}{k_1^2+m^2}\Big[&\mathsf{a}(k_1)\,A_0(m^2)+\mathsf{b}(k_1^2)\,B_0(k^2_1,m^2)\nonumber\\
&\qquad+\mathsf{c}(k_1^2)\,C_0(k_1^2,m^2)+\mathsf{d}(k_1^2)\,D_0(k_1^2,m^2)\Big]~,
}
where in addition to the $A_0(m^2)$ we encountered before, \eqref{eq:appA0int}, we define a set of basis integrals
\begin{align}\label{eq:appB0C0D0ints}
    B_{0}(p^2,m^2)=&\int\frac{\dd^Dq}{(2\pi)^D}\frac{1}{(q-p)^2}\frac{1}{q^2+m^2}~,\nonumber\\
    C_0(p^2,m^2)=&\int\frac{\dd^Dq}{(2\pi)^D}\frac{1}{(q-p)^4}\frac{1}{q^2+m^2}~,\nonumber\\
    D_0(p^2,m^2)=&\int\frac{\dd^Dq}{(2\pi)^D}\frac{1}{(q-p)^6}\frac{1}{q^2+m^2}~.
\end{align}
and the coefficient functions are given by
\eq{\label{eq:appFSThetaMomSimpcoeffs}
    \mathsf{a}(k_1^2)=&-4(D-2)(\varepsilon-1)\left(m^2(3\varepsilon-2)-k_1^2(\varepsilon-2)\right)\nonumber\\
    \mathsf{b}(k_1^2)=&\left(m^4\left(D(\varepsilon-2)(-2\xi+(3\xi-10)\varepsilon+8)-8(\xi-5)\right.\right.\left.\left.-6(\xi-6)\varepsilon^2+4(4\xi-19)\varepsilon\right)\right.\nonumber\\
    &\left.\qquad+2m^2k_1^2\left(4(D-2)\xi+\varepsilon^2(3D(\xi+2)-6\xi-20)\right.\right.\left.\left.-4\varepsilon(2D\xi+D-4\xi-7)-8\right)\right.\nonumber\\
    &\left.\qquad+k_1^4(\varepsilon-2)\left(D(-2\xi+(3\xi-10)\varepsilon+8)+4(\xi-5)\right.\right.\left.\left.+(20-6\xi)\varepsilon\right)\right)\nonumber\\
    \mathsf{c}(k_1^2)=&2(k_1^2+m^2)^2\left(m^2\left(\varepsilon^2((D-2)\xi+8)-2(D+8)\varepsilon+8\right)\right.\nonumber\\
    &\qquad\qquad\qquad\left.-k_1^2(\varepsilon-2)\left((D-2)\xi(3\varepsilon-2)-2D(2\varepsilon-1)+8(\varepsilon-1)\right)\right)\nonumber\\
    \mathsf{d}(k_1^2)=&(k_1^2+m^2)^4(\varepsilon-2)\left(-2(D-2)\xi+(D-2)(3\xi-2)\varepsilon-4\right)~.
}
All of the integrals encountered above in \eqref{eq:appFSThetaMomSimp} are instances of two types of master integrals
\beq
    {\bf I}_{(r,s)}:=\int\frac{\dd^Dp}{(2\pi)^D}\frac{\dd^Dq}{(2\pi)^D}\frac{1}{(q^2+m^2)}\frac{1}{(p^2+m^2)}\frac{(p^2)^r}{(p-q)^{2s}}~,
\eeq
\beq
    {\bf J}_{(r,s)}:=\int\frac{\dd^Dp}{(2\pi)^D}\frac{\dd^Dq}{(2\pi)^D}\frac{1}{(q^2+m^2)}\frac{(p^2)^r}{(p-q)^{2s}}~.
\eeq
which satisfy the following recursion relation
\beq\label{eq:appIJrecursion}
    {\bf I}_{(r,s)}={\bf J}_{(r-1,s)}-m^2\,{\bf I}_{(r-1,s)}~.
\eeq
We can actually argue that all of the ${\bf J}_{(r,s)}$ are zero by shifting the $p$ integral:
\beq
    {\bf J}_{(r,s)}=\int_{p,q}\frac{(p+q)^{2r}}{(q^2+m^2)}\frac{1}{p^{2s}}~.
\eeq
Expanding out the numerator, we will encounter integrals of the form 
\beq
    {\bf J}_{(r,s)}\supset \int_{q}\frac{|q|^{2\alpha+\gamma}(\cos\theta)^\gamma}{(q^2+m^2)}\int_p|p|^{2\beta+\gamma-2s}
\eeq
where $\theta$ is the relative angle between $p$ and $q$. Doing the $p$ integral first, we see it is scaleless and therefore all such terms vanish in dimensional regularisation:
\beq
    {\bf J}_{(r,s)}=0~.
\eeq
Subjecting the recursion relation \eqref{eq:appIJrecursion} to the initial condition \cite{Anastasiou:2006hc}
\beq
    {\bf I}_{(0,s)}=\frac{(m)^{2(D-s-2)}}{(4\pi)^D}\frac{\Gamma(s+2-D)\Gamma(s+1-\frac{D}{2})^2\Gamma(\frac{D}{2}-s)}{\Gamma(\frac{D}{2})\Gamma(2+2s-D)}~,
\eeq
we can solve for the master integral as
\beq\label{eq:appFSmasterint}
    {\bf I}_{(r,s)}=\frac{(-1)^{r}(m^2)^{D-s-2+r}}{(4\pi)^D}\frac{\Gamma(s+2-D)\Gamma(s+1-\frac{D}{2})^2\Gamma(\frac{D}{2}-s)}{\Gamma(\frac{D}{2})\Gamma(2+2s-D)}~.
\eeq
Surprisingly, upon massaging Gamma function identities and simplifying coefficients, we find that all of the integrals conspire to cancel:
\eq{
\bigtheta = 0~.
}
\emph{This result is independent of dimension and gauge fixing parameters.}  As a result, the sole contribution to the binding energy in flat space comes from the scalar-scalar dumbbell diagram:
\beq
    \Delta F=-\kappa^2\times\bigdumbscalar+O(G_N^2)=-G_N\frac{\mathbb V_D\,L_{IR}^2m^{2D}}{D(D-1)(D-2)}\frac{\Gamma\left(1-\frac{D}{2}\right)^2}{(4\pi)^{D-1}}+O(G_N^2)~.
\eeq
Even after dividing the above by the spacetime volume, $\mathbb V_D$, the binding energy density is IR divergent. We have regulated this IR divergence above by modifying the graviton propagator (in momentum space) or putting a hardwall cutoff (in position space). Alternatively, we can regulate this IR divergence by putting the theory on a compact space, and to this end, we can regard the large $\ell$ limit of the results of Sec.\,\ref{sec:2-loop} as another regulation scheme of the flat space calculation. 

The natural interpretation of this IR divergence in flat space is the following. The scalar stress-tensor contributes a divergent one-point function that dimensional regularisation sets to a finite value, \eqref{eq:scalarTreg}, which is independent of position. In quantum field theory only energy differences are observable, and we would normally subtract off this value as part of a normal ordering prescription. However, when coupling to gravity, absolute energies are meaningful and this finite one-point function sources backreaction which is homogeneous over all space. This is the source of the IR divergence. This also suggests that this divergence can be removed by an appropriate renormalisation scheme: namely, by performing perturbation theory over the backreacted geometry, there is no further renormalisation of the scalar mass to this order in $G_N$ perturbation theory. We will show this explicitly in the next section.

\subsection{Renormalisation}

Let us now associate a physical interpretation to the above calculations by specifying renormalisation conditions. About the flat background we have the additional benefit that in the scalar sector, at least to order $\kappa^2$, we can specify renormalisation conditions in standard fashion for quantum field theory: we add counterterms for possible renormalised couplings, specify physical renormalisation conditions that determine the values of these counterterms at each order of perturbation theory and therefore the finite, renormalised, value of the physical coupling. These conditions are more subtle on the curved background; however, this section will lend us intuition towards the more general problem. 

\paragraph{One-point subtraction and backreaction:}

We first address the non-zero dumbbell diagram \eqref{eq:dumbbell-non-zero}. This diagram is not one-particle irreducible (1PI) and thus the standard prescription is that it can be removed by shifting the background we choose to perform perturbation theory in. In this case, this corresponds to a shift of the metric which is a consequence of backreaction. To see this, let us consider the expectation value of the Einstein equation, demanding that it vanishes in perturbation theory:
\beq\label{eq:EinEqEV}
    \Braket{G_{\mu\nu}-\frac{\kappa^2}{4}T^\text{eff}_{\mu\nu}}\overset{!}{=}0~.
\eeq
Here $T^\text{eff}_{\mu\nu}$ is the effective stress tensor of both the scalar and the ghost sectors:
\beq
    T^\text{eff}_{\mu\nu}[\bar g]=2\frac{\delta S_\text{KG}[\bar g]}{\delta g^{\mu\nu}}+2\frac{\delta S_\text{ghost}[\bar g]}{\delta g^{\mu\nu}}~.
\eeq
It does not include the graviton contribution because varying $S_\text{grav}$ with respect to $g$ is responsible for the Einstein tensor in \eqref{eq:EinEqEV}. We will impose \eqref{eq:EinEqEV} at each order in a $\kappa$ expansion. To order $\kappa^0$:
\beq
    O(\kappa^0):\qquad G_{\mu\nu}[g(x)]=0~,
\eeq
i.e. $g$ satisfies the vacuum Einstein equation. To order $\kappa$:
\beq
    O(\kappa^1):\qquad\int_y\frac{\delta G_{\mu\nu}[\bar g]}{\delta h_{\alpha\beta}(y)}\Big|_{\bar g=g(x)}\Braket{ h_{\alpha\beta}(y)}_0=0~.
\eeq
This is also satisfied since at order $\kappa^0$, the graviton theory is quadratic and so has a vanishing one-point function. However at the next order in $\kappa$ we access the interaction vertices for $h$:
\eq{
    O(\kappa^2):\qquad \frac{1}{2}\int_{y_1,y_2}&\frac{\delta^2 G_{\mu\nu}[\bar g]}{\delta h_{\alpha_1\beta_1}(y_1)\delta h_{\alpha_2\beta_2}(y_2)}\Big|_{\bar g=g(x)}\Braket{h_{\alpha_1\beta_1}(y_1)h_{\alpha_2\beta_2}(y_2)}_0\nonumber\\
    &\qquad\qquad+\int_{y}\frac{\delta G_{\mu\nu}[\bar g]}{\delta h_{\alpha\beta}(y)}\Big|_{\bar g=g(x)}\Braket{h_{\alpha\beta}(y)}_1-\frac14\Braket{T^\text{eff}_{\mu\nu}(x)}_0=0~.\label{eq:app-einstein-order-two}
}
Recalling that $G_{\mu\nu}$ arises from the Einstein--Hilbert variation at $\Lambda=0$
\beq
    \delta S_\text{EH}[\bar g]=-\frac{2}{\kappa^2}\int\dd^Dx\,\sqrt{\bar g}\,G_{\mu\nu}[\bar g(x)]\,\delta\bar g^{\mu\nu}(x)~,
\eeq
we {obtain the fully symmetrised position-space} cubic vertex and the graviton differential operator {by varying the gauge-fixed action}:
\eq{
    {\frac{\delta^3 S_\text{grav}^{(1)}}{\delta h^{\mu\nu}(x)\,\delta h_{\alpha_1\beta_1}(y_1)\,\delta h_{\alpha_2\beta_2}(y_2)}\Big|_{h=0}}&={ 6}{\left(V^{(1)}_\text{grav}\right)_{\mu\nu}}^{\alpha_1\beta_1,\alpha_2\beta_2}{(x,y_1,y_2)}~,\nonumber\\
    {\frac{\delta^2 S_\text{grav}^{(0)}}{\delta h^{\mu\nu}(x)\,\delta h_{\alpha\beta}(y)}\Big|_{h=0}}&={D_{\mu\nu}}^{\alpha\beta}(x)\delta^D(x,y)~.
}
Inverting {the quadratic operator in the gauge-fixed one-point equation gives}
\eq{\label{eq:app_h1point}
    \Braket{h_{\alpha\beta}(x)}_1=&-{3\int_{y,y_1,y_2}}{G_{\alpha\beta\mu\nu}}(x,y)\left(V^{(1)}_\text{grav}\right)^{\mu\nu\gamma_1\delta_1\gamma_2\delta_2}{(y,y_1,y_2)}G_{\gamma_1\delta_1,\gamma_2\delta_2}{(y_1,y_2)}\nonumber\\
    &+{\frac12}\int_y{G_{\alpha\beta}}^{\mu\nu}(x,y)\Braket{T^\text{eff}_{\mu\nu}(y)}_0~.
}
We recognise the terms on the right-hand side as the tadpole diagrams consisting of graviton, scalar, and ghost bubbles attached to a graviton propagator; this is precisely the set of diagrams that graviton perturbation theory would predict as the $O(\kappa)$ contribution to the graviton one-point function. Thus we can interpret $\Braket{h_{\mu\nu}}$ acquiring an expectation value at $O(\kappa)$ as a consequence of backreaction.

Let us then define
\beq
    h_{\mu\nu}^R(x)=h_{\mu\nu}(x)+\delta h_{\mu\nu}~.
\eeq
Here $\delta h_{\mu\nu}=\displaystyle{\sum_{n=1}^\infty}\kappa^n\,\delta h_{\mu\nu}^{(n)}$ is a one-point counterterm to the graviton. We can impose the renormalisation condition
\beq
    \braket{h_{\mu\nu}^R}\overset{!}{=}0~,\qquad\Rightarrow\qquad\delta h_{\mu\nu}^{(1)}=-\braket{h_{\mu\nu}}_1~.
\eeq
Performing perturbation theory with respect to $h^R_{\mu\nu}$ is equivalent to perturbing about 
\beq
    \hat g_{\mu\nu}(x)=g_{\mu\nu}(x)+\kappa^2\Braket{h_{\mu\nu}(x)}_1~,
\eeq
which satisfies the Einstein equation including the $O(\kappa^2)$ backreaction:
\beq
    G_{\mu\nu}[\hat g_{\mu\nu}(x)]=\frac{\kappa^2}{4}\Braket{T^\text{loop}_{\mu\nu}(x)}_0~,
\eeq
where $\Braket{T^\text{loop}_{\mu\nu}}_0=\Braket{T^\text{eff}_{\mu\nu}}_0-4Q_{\mu\nu}$ and $Q_{\mu\nu}$ is the quadratic graviton contraction in the first term of \eqref{eq:app-einstein-order-two}. In flat-space dimensional regularisation, $Q_{\mu\nu}$ vanishes because the graviton loop is scaleless. One can easily check that performing perturbation theory with respect to $h^R_{\mu\nu}$ removes all of the non-1PI dumbbell diagrams without affecting the 1PI Theta and figure-eight diagrams (to this order in $\kappa$).

\paragraph{Scalar renormalisation:} In the scalar sector, the two most relevant counterterms correspond to wavefunction renormalisation and mass renormalisation, which we write as 
\eq{
\phi=Z_R^{1/2}\phi_R~,\qquad Z_R=1+\delta_Z~,\qquad m^2Z_R=m_R^2+\delta_{m^2}~.
}
The bare scalar action, written in terms of renormalised couplings, takes the form
\eq{
    S_\text{KG}=\int\dd^Dx\sqrt{\bar g}\left(\frac{1}{2}(\pa \phi_R)^2+\frac{m_R^2}{2}\phi_R^2+\frac{1}{2}\delta_Z\left(\pa\phi_R\right)^2+\frac{\delta_m^2}{2}\phi_R^2\right)
}
which induce the counterterm vertex
\begin{equation}\label{eq:appscalarCT}
\begin{aligned}
\KGct =& \delta_Z k^2+\delta_{m^2}
\end{aligned}
\end{equation}
Writing
\eq{
    \delta_Z=\sum_{n=2}^\infty \kappa^n\,\delta^{(n)}_Z~,\qquad \delta_{m^2}=\sum_{n=2}^\infty\kappa^n\,\delta^{(n)}_{m^2}~,
}
we determine the values of the first non-zero counterterms, i.e. $\delta^{(2)}_Z$ and $\delta^{(2)}_{m^2}$, from a reasonable set of renormalisation conditions. In flat space it is standard to utilise the ``pole-mass'' prescription, which in words states that physical on-shell states are resonances in correlators, i.e. the physical mass lies at the pole of the renormalised two-point function and the residue about this pole is unity \cite{Peskin:1995ev}. This requires us to ``open up'' the diagrams considered above and compute the contribution to the scalar self-energy, $\Sigma(k^2)$, which is the resummation of all 1PI diagrams (including counterterm diagrams) correcting the scalar two-point function:
\beq
    \Sigma\left(k^2=-m_R^2\right)\overset{!}{=}0~,\qquad \frac{\dd}{\dd (k^2)}\Sigma\left(k^2=-m_R^2\right)\overset{!}{=}0~.
\eeq
At $O(\kappa^2)$, $\Sigma(k^2)$ consists of the sunset diagram, the ``golden hour'' diagram (which are the Theta and figure-eight diagrams, opened up, respectively) as well as the $O(\kappa^2)$ contribution to the counterterms:
\eq{
\Sigma(k^2)=\bigsunset+\bigkiss+\delta_Z^{(2)}k^2+\delta_{m^2}^{(2)}~.
}
The sunset diagram is easily read off from \eqref{eq:appFSThetaMomSimp} by replacing $m^2\rightarrow m_R^2$ and stripping off the $(k_1^2+m_R^2)^{-1}$ prefactor:
\eq{\label{eq:appFSSunMomSimp}
\bigsunset=-\frac{1}{128(D-2)(\varepsilon-1)^2}\Big[&\mathsf{a}(k)\,A_0(m_R^2)+\mathsf{b}(k)\,B_0(k^2,m_R^2)\nonumber\\
&\qquad\qquad+\mathsf{c}(k)\,C_0(k^2,m_R^2)+\mathsf{d}(k)\,D_0(k^2,m_R^2)\Big]~.
}
It is easy to see that the golden hour diagram vanishes in dimensional regularisation for the same reason as the figure-eight as a consequence of the integration over the scaleless integral, \eqref{eq:FSFourierintgravpropiszero}. Our pole-mass prescription is then
\beq\label{eq:appPMcondonsunset}
    \bigsunset\Big|_{k^2=-m_R^2}\overset{!}{=}\delta_Z^{(2)}m_R^2-\delta_{m^2}^{(2)}~,\qquad\qquad\frac{\dd}{\dd (k^2)}\Big[\bigsunset\Big]_{k^2=-m_R^2}\overset{!}{=}-\delta_Z^{(2)}~.
\eeq
Evaluating the first condition we find
\eq{
\bigsunset\Big|_{k^2=-m_R^2}=\frac{m_R^2}{2}A_0(m_R^2)+\frac{(D-3)m^4}{(D-2)}B_0(-m_R^2,m_R^2)~.
}
The $B_0$ integral can be evaluated using Feynman parameters as
\eq{\label{eq:appB0int}
B_0(k^2,m_R^2)=\frac{1}{(4\pi)^{D/2}}\Gamma\left(\frac{4-D}{2}\right)\int_0^1\dd x\,\Delta(x)^{\frac{D-4}{2}}~,\qquad \Delta(x)=x(1-x)k^2+(1-x)m_R^2
}
which is sufficient to show that the sunset diagram exactly vanishes on-shell (again in all dimensions and independent of gauge parameters):
\eq{
\bigsunset\Big|_{k^2=-m_R^2}=0~.
}
We then conclude that with the pole-mass renormalisation condition, {\it the mass is not renormalised at order} $\kappa^2:$
\beq\label{eq:appmR2=m02}
    m_R^2=m^2+\delta^{(2)}_Zm^2-\delta_{m^2}^{(2)}+O(\kappa^3)=m^2+O(\kappa^3)~.
\eeq
For completeness let us also evaluate the wavefunction renormalisation using the second condition of \eqref{eq:appPMcondonsunset}. Since the coefficients $\mathsf{c}(k)$ and $\mathsf{d}(k)$ involve prefactors of $(k^2+m_R^2)^2$ and $(k^2+m_R^2)^4$, respectively, they also do not contribute to this condition:
\eq{
\delta^{(2)}_Z=\frac{1
}{128(D-2)(\varepsilon-1)^2}\left[\frac{\dd \mathsf a(k)}{\dd(k^2)}\,A_0(m_R^2)+\frac{\dd \mathsf{b}(k)}{\dd(k^2)}\,B_0(k^2,m_R^2)+\mathsf{b}(k)\frac{\dd B_0(k^2,m_R^2)}{\dd(k^2)}\right]_{k^2=-m_R^2}~.
}
Using the explicit expressions for the coefficients, \eqref{eq:appFSThetaMomSimpcoeffs} and the integral expressions, \eqref{eq:appA0int} and \eqref{eq:appB0int}, the wavefunction renormalisation in the pole-mass prescription is
\eq{
\delta^{(2)}_Z=\left(\frac{\varepsilon}{\varepsilon-1}\right)\frac{(D-1)}{16(D-2)(D-3)}\frac{(m^2)^{D/2-1}}{(4\pi)^{D/2}}\Gamma\left(\frac{4-D}{2}\right)~.
}
This is a gauge-dependent counterterm. However, this is not a source of stress: the wavefunction renormalisation is an off-shell quantity.\footnote{Indeed a similar gauge dependence appears for the QED electron self-energy calculated in the generalised Feynman gauges \cite{Itzykson:1980rh}.} All on-shell quantities must be gauge independent: as we saw, the mass counterterm calculated from the on-shell self-energy is gauge-independent, namely zero. Additionally, in $D=3$, $\delta^{(2)}_Z$ subtracts a UV divergence from the self-energy. Writing $D=3-\epsilon$ this divergence is
\beq
    \delta^{(2)}_Z=-\left(\frac{\varepsilon}{\varepsilon-1}\right)\frac{|m|}{64\pi\,\epsilon}~.
\eeq
It is easy to argue that in flat space the wavefunction renormalisation does not affect the scalar bubble diagrams. Explicitly the scalar counterterm adds the following contribution at $O(\kappa^2)$ to the binding energy:
\eq{
\KGctbubble=\int\frac{\dd^Dk}{(2\pi)^D}\frac{\delta_Z^{(2)}k^2+\delta_{m^2}^{(2)}}{k^2+m_R^2}=\delta_Z^{(2)}\int\frac{\dd^Dk}{(2\pi)^D}+\left(\delta_{m^2}^{(2)}-m^2\delta_Z^{(2)}\right)\int\frac{\dd^Dk}{(2\pi)^D}\frac{1}{(k^2+m_R^2)}=0~,
}
where the first integral vanishes in dimensional regularisation due to scaleless-ness and the second integral vanishes due to the vanishing of the mass counterterm, \eqref{eq:appmR2=m02}.

More generally we can argue that this counterterm does not contribute to the flat space bubble diagrams because it corresponds to a path-integral change of variables:
\eq{
Z_\text{matter}[\mathbb R^D,\bar g]=\int \mc D\phi e^{-S_
\text{KG}[\phi;\bar g]}=\int \mc D\phi_R\,J\left[Z_R^{1/2}\right]\,e^{-S_\text{KG}[Z_R^{1/2}\phi_R;\delta_{\mu\nu}]-S_\text{int.}[\phi_R;\kappa h]}
}
where $J\left[Z_R^{1/2}\right]$ is the Jacobian from the change of the path-integral measure. To leading order in $\kappa$ we can define this measure with respect to the quadratic action on a flat background such that
\beq
    \log J\left[Z_R^{1/2}\right]=\frac{1}{2}\text{tr}\log\left[Z_R\left(-\nabla^2+m^2\right)\right]-\frac{1}{2}\text{tr}\log\left[-\nabla^2+m^2\right]=\frac{\log Z_R}{2}\int\frac{\dd^Dk}{(2\pi)^D}=0~,
\eeq
again due to scaleless integrals vanishing in dimensional regularisation.\footnote{As an alternative argument, this Jacobian can be calculated as $J=Z_R^{\frac{\zeta_\text{KG}(0)}{2}}$ where
\eq{
\zeta_\text{KG}(s)=\int\frac{\dd^Dk}{(2\pi)^D}\frac{1}{(k^2+m^2)^s}=\frac{\Gamma(s-D/2)}{\Gamma(s)}\frac{(m^2)^{D/2-s}}{(4\pi)^{D/2}}
}
is the zeta function of the Gaussian action. Note that $\zeta_\text{KG}(0)=0$.} As a result the wavefunction counterterm itself cannot contribute to $\log Z_\text{matter}$ to $O(\kappa^2)$.

\bibliographystyle{ytphys}
\bibliography{references}

\end{document}